\pdfoutput=1
\documentclass[]{mfm3_preprint}

\usepackage[utf8]{inputenc}
\usepackage[T1]{fontenc}
\usepackage{hyperref}
\usepackage{url}
\usepackage{booktabs}
\usepackage{amsfonts}
\usepackage{amsmath}
\usepackage{tikz}
\usepackage{xcolor}
\usepackage{amssymb}
\usepackage{nicefrac}
\usepackage{microtype}
\usepackage{xcolor}
\usepackage{graphicx}
\usepackage{algorithm}
\usepackage{algorithmic}
\usepackage{subcaption}
\usepackage{multirow}
\usepackage{enumitem}
\usepackage{adjustbox}
\usepackage{placeins}
\usepackage{float}
\usepackage{todonotes}
\usepackage{amsthm}
\usepackage{yhmath}
\usepackage{subcaption}
\usepackage{array}
\usepackage{changepage}
\usepackage{fontawesome5}

\newtheorem{proposition}{Proposition}
\newtheorem{definition}{Definition}

\newcommand{\ce}{\text{CE}}

\newcommand{\Softmax}{\text{softmax}}
\newcommand{\sg}{\text{sg}}
\newcommand{\m}{\mathbf}

\definecolor{titlepanelbg}{HTML}{FBF6E9}
\definecolor{titlepanelframe}{HTML}{B8AA95}
\definecolor{titlepaneltext}{HTML}{141414}
\usepackage[most]{tcolorbox}
\newtcolorbox{propbox}{
    enhanced,
    colback=accentgreen!4!bonebg!60!white,
    colframe=accentgreen,
    boxrule=0pt,
    leftrule=5pt,      
    arc=0pt,
    left=8pt, right=8pt, top=8pt, bottom=8pt,
    fonttitle=\bfseries\sffamily,
    coltitle=juniper
}
\newtcolorbox{theorembox}{
    enhanced,
    colback=titlepanelbg,
    colframe=titlepanelframe,
    boxrule=0pt,
    leftrule=5pt,      
    arc=0pt,
    left=8pt, right=8pt, top=2pt, bottom=2pt,
    fonttitle=\bfseries\sffamily,
    coltitle=juniper
}

\newcommand{\papertitle}{Inference-time Steering in Biological Design with Multimodal Meta Flow Maps}
\title{\fontsize{20}{24}\selectfont\papertitle}
\hypersetup{pdftitle={\papertitle}}

\author[1,$\ast$]{Ulrik Unneberg}
\author[1,3,4,$\ast$]{Shiyi Wang}
\author[1]{Dinko Franceschi}
\author[2]{Ziyu Xiong}
\author[1]{Boris Kozinsky}
\author[2]{Ellen D. Zhong}
\author[1,3,4]{Michael S. Albergo}
\affiliation[1]{Harvard University}
\affiliation[2]{Princeton University}
\affiliation[3]{Kempner Institute}
\affiliation[4]{IAIFI}

\date{}
\abstract{Biological design problems naturally have continuous (e.g. molecular structures), discrete (e.g. DNA residue types) and often both modalities (e.g. protein structure-sequence co-design). Diffusion and CTMC-based methods have been developed for multimodal generation, and, for cross-modal tasks, the two are typically combined. However, it remains challenging to adapt these methods at inference-time to fulfill design constraints. Recent developments of one-shot samplers such as Meta Flow Maps (MFM) have demonstrated high controllability for image generation, showcasing the power of inference-time steering with accurately estimated reward gradients. Here, we adapt Meta Flow Maps to biological domains, and develop an MFM framework both in discrete (dMFM) and multimodal settings (multiMFM). We demonstrate dMFM by designing DNA sequences with a target mechanical property. MultiMFM trained on the molecular datasets QM9 and GEOM-Drugs are applied to design molecules of a given physical property. Once distilled, a single sampler can steer its base generator toward new design objectives without retraining. On QM9, the same multiMFM sampler achieves lower mean absolute error than the published TFG-Flow reference on all six properties, counting all generated molecules. On a four-motif design task with 400-base-pair DNA sequences, dMFM meets the same accuracy, diversity, and uniqueness thresholds as Feynman--Kac steering in about one-third of the sampling time.}
\abstractfooter{%
  {\color{black}\faGlobe}\ \href{https://tullebulle.github.io/projects/multimfm}{Project Page}%
}
\begin{document}

\AddToHookNext{env/tcolorbox/begin}{%
  \colorlet{juniper}{slatetext}
  \tcbset{colback=titlepanelbg,colframe=titlepanelframe,coltext=titlepaneltext,
          natural height,after skip=0pt}%
}
\maketitle
\begingroup
\renewcommand{\thefootnote}{}
\footnotetext{$^*$ Equal Contribution. Correspondence: \texttt{ulrikunneberg@g.harvard.edu}; \texttt{fwang@math.harvard.edu}}
\endgroup
\renewcommand{\footnoterule}{%
  \kern -3pt
  \hrule width \linewidth
  \kern 2.6pt
}

\begin{figure}[!htbp]
 \centering
 \includegraphics[width=\linewidth]{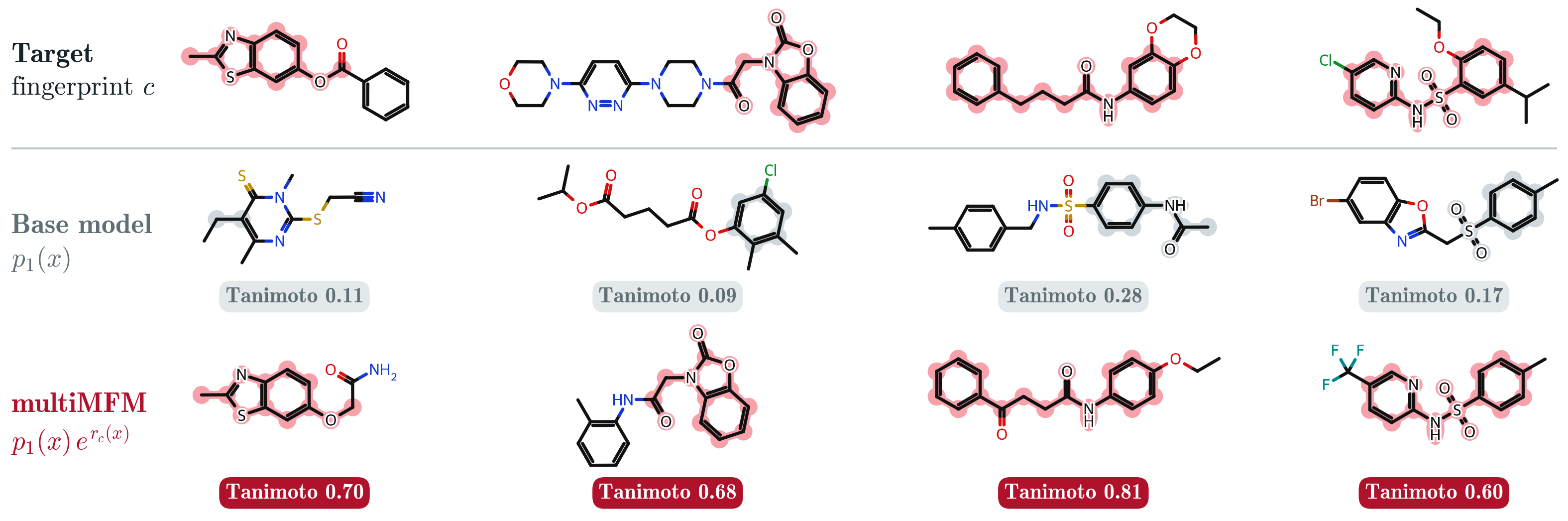}
 \caption{\textbf{Steering molecules toward a target fingerprint.} Each column shows a curated GEOM-DRUGS example. The top row shows the target, and the next two rows show unguided and guided outputs. The scores give FP2 Tanimoto similarity to the target fingerprint, with 1 indicating identical fingerprints. The expression $p_1(x)e^{r_c(x)}$ denotes the unnormalized ideal target for steering. Figure~\ref{fig:geom-fingerprint} shows the similarity distributions over all outputs.}
 \label{fig:geom examples}
\end{figure}
\section{Introduction}
\label{sec:intro}

De novo design of chemical and biological objects increasingly relies on generative models that can represent complex molecular structures \citep{ingraham2023chroma,watson2023rfdiffusion,didi2026binder,pacesa2025bindcraft}. In small-molecule design, this requires modeling discrete atom and bond types together with continuous three-dimensional geometry \citep{FlowMol3}. In DNA sequence design, the object is discrete, but the design objectives often depend on biological or biophysical properties that are difficult to specify directly from sequence alone \citep{nisonoff2025unlocking,brookes2019conditioning,zrimec2022controlling}. Across these settings, the central challenge is not only to generate valid samples, but to steer generation toward task-specific objectives.

The need for flexible steering at inference-time is a key motivation for controllable generative modeling. Molecular and sequence design tasks often require optimizing different combinations of objectives, such as validity, stability, binding affinity, activity, or constraint satisfaction. Recent work has therefore developed guidance and reward-driven sampling methods for discrete biological sequences and 3D molecular generation, including predictor-guided discrete diffusion and flow models, test-time reward refinement, multi-objective sequence guidance, and property-guided structure-based drug design \citep{ nisonoff2025unlocking,uehara2025reward,tang2025gumbel,chen2025multiobjective,kadan2025guided,hu2025target,stark2024dirichlet,jian2026badger,dhariwal2021diffusion}. Training or fine-tuning a separate generative model for every new reward specification limits the rate of experimentation. Instead, we seek to keep a base generator fixed and steer it through reward-guided inference, so that different objective combinations can be explored without retraining the generator from scratch.

\subsection{Related Work}

\paragraph{Consistency models and one-step samplers.}
A separate line of work accelerates diffusion and flow-based sampling by learning maps that approximate the solution operator of the generative dynamics. Progressive distillation and consistency models learn fast one-step or few-step samplers for diffusion models \citep{salimans2022progressive,song2023consistency,ConsistencyModel,zhou2025inductive, geng2025mean,kim2023consistency}, while flow-map methods formulate this as learning the solution map associated with a probability-flow ODE. Discrete Flow Maps extend to categorical generative models \citep{DFM}. Meta Flow Maps extend flow-maps to stochastic posterior sampling: conditioned on an intermediate state \(x_t\), an MFM draws samples from \(p_{1|t}(\cdot \mid x_t)\), enabling Monte Carlo estimates of value functions and reward gradients \citep{MFM}. Diamond Maps and GLASS Flows are closely related stochastic sampling and reward-alignment methods for flow and diffusion models \citep{DiamondMaps,GLASSFlows}. Our contribution is to adapt this posterior-sampling view by deriving a discrete and multimodal analogue for DNA sequence generation and molecular design. GILC corrects discrete diffusion logits using reward information \citep{dou2026gilc}; Riemannian MeanFlow develops flow maps on manifolds \citep{woo2026riemannian}. Additional biological background and related work are in Appendix~\ref{app:related-work}.

In this paper, we adapt Meta Flow Maps \citep{MFM} to biological design, developing inference-time steering frameworks for multimodal molecular generation (multiMFM), discrete sequence generation (dMFM). We instantiate these methods for small-molecule and DNA sequence design using domain-specific base generators. Our main contributions are:
\begin{propbox}
\begin{itemize}[leftmargin=0.6em]
\item We construct multiMFM for small-molecule generation. MultiMFM steers towards desired chemical-property targets at high accuracy, using a single distilled MFM that can be reused across property objectives;
\item We formulate discrete GLASS posterior sampling and derive discrete MFM;
\item We combine continuous and discrete MFMs into the multiMFM framework for mixed discrete--continuous steering;
\item dMFM enables inference-time optimization of generated DNA sequences toward prescribed predicted cyclizability values.
\end{itemize}
\end{propbox}

\section{Methods}
\label{sec:methods}
We review the mathematical framework and inference-time steering with reward gradient in the context of flow matching. Then we discuss an efficient estimator of the reward gradient $\nabla V_t(x)$ enabled by the recent development of Meta Flow Maps~\citep{MFM}. We develop the discrete and multimodal analogy of Meta Flow Maps (dMFM and multiMFM) which are applied for multimodal inference-time steering.

\textbf{Inference-time Steering.}
\refstepcounter{subsection}
\label{subsec:inference-time steering}
Let a flow matching model $b_t(x_t)$ sample a distribution $p_1(x_1)$. In practice for a given reward function $r(x_1)$, we may need to sample the reward tilted distribution $\propto p_1(x_1)e^{r(x_1)}$. For the Gaussian-source linear interpolant \eqref{interpolant}, exact drift, score, and posterior value function give the following ODE \textit{or} SDE sampler:
\begin{align}
&\text{ODE Sampler:}\quad dX_t=(b_t(X_t)+\frac{\sigma_t^2}{2}\nabla V_t(X_t))\, dt;\label{eq:ode}\\
&\text{SDE Sampler:}\quad \,dX_t=(b_t(X_t)+\frac{\sigma_t^2}{2}\nabla\log p_t(X_t)+\sigma_t^2\,\nabla V_t(X_t))\, dt+\sigma_t\,dB_t.\label{eq:sde}
\end{align}
The matching schedule is $\sigma_t^2=2(1-t)/t$ for $0<t<1$. The exact-law statement concerns the ideal dynamics; learned posterior maps, finite Monte Carlo budgets, numerical integration, and practical guidance modifications introduce approximation error.
The value function $V_t(x_t)$ is defined as $V_t(x_t)=\log\mathbb E_{X_1\sim p(\cdot|x_t)}[e^{r(X_1)}\,|\, X_t=x_t]$.
Various methods have been proposed to estimate $V_t(x_t)$. One estimator of $V_t(x_t)$ uses Meta Flow Maps $\Phi(\,\cdot\,;\, t,\, x_t)$~\citep{MFM}. Diamond Maps provide a related posterior-sampling construction~\citep{DiamondMaps}. Meta Flow Maps is an efficient one-step sampler that sends Gaussian noise $\epsilon$ to $\Phi(\epsilon;t,x_t)$ a sample of the posterior distribution $p_1(\cdot|x_t)$. Drawing $N$ noises $\epsilon_i$ and evaluate the meta flow map on $\epsilon_i$ for $i$ from 1 to $N$ gives us $N$ samples of $p_1(\cdot\,|x_t)$. We can form a Monte Carlo estimator of the gradient of the value function:
\begin{equation}
\label{MFM-G}
\widehat{\nabla V}\vphantom{\widehat{\nabla V}}^r_t(x_t)=\nabla_x\log\left(\frac{1}{N}\sum_{i=1}^N\exp(r(\Phi(\epsilon_i\,; t, x_t)))\right)
\end{equation}
for reward $r(\cdot)$ differentiable in its arguments, provided differentiation and expectation can be interchanged. This finite-$N$ log-mean estimator is generally biased. For discrete outputs, differentiating through simplex-valued predictions estimates a relaxed surrogate; it does not by itself justify pathwise differentiation through exact categorical samples. A gradient-free alternative is
\begin{equation}
\label{MFM-GF}
\frac{\sigma_t^2}{2}\widehat{\nabla V}\vphantom{\widehat{\nabla V}}^r_t(x_t)=\left(\dot{\beta}_t-\frac{\dot{\alpha}_t}{\alpha_t}\beta_t\right)\sum_{i=1}^N\Softmax_i(r(\Phi(\epsilon_i;\, t, x_t)))\cdot\Phi(\epsilon_i;\, t, x_t)+\frac{\dot{\alpha_t}}{\alpha_t}x_t-b_t(x_t).
\end{equation}
Here $X_t=\alpha_t X_0+\beta_t X_1$, with $\alpha_t=1-t$ and $\beta_t=t$ for the linear interpolant. For categorical posterior draws, Eq.~\eqref{MFM-GF} evaluates rewards on hard tokens without reward or sampler derivatives. Self-normalized weights are biased at finite $N$ and reward-independent at $N=1$. We test $N\geq2$ in the additional DNA controls; the molecular experiments use Eq.~\eqref{MFM-G}. The exact discrete check and implementation details are in Appendix~\ref{app:revision-controls}.

Meta flow maps is distilled from the base model $b_t(x_t)$. We illustrate inference-time steering with Meta Flow Map in Figure \ref{fig:dMFM-inner-time}:
\begin{figure}[ht]
 \centering
\includegraphics[width=0.8\linewidth]{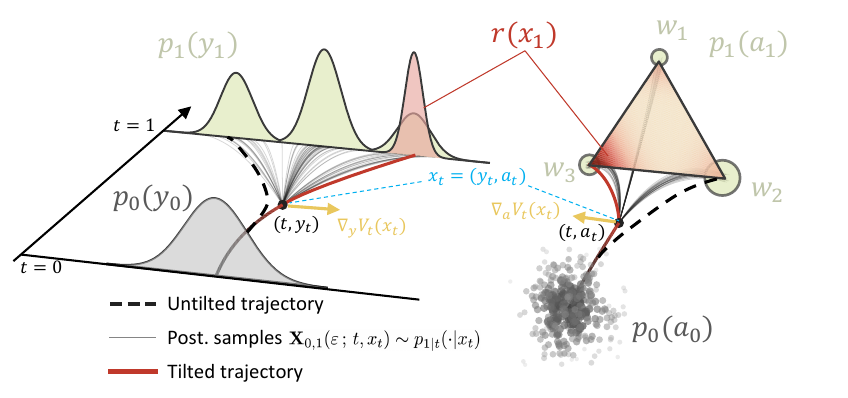}
 \caption{%
 \textbf{inference-time steering using multimodal Meta Flow Map.} Unguided trajectory is in dotted black. Conditional on current state $(t, y_t,a_t)$, multiMFM $\m X_{0,1}(\epsilon_y,\epsilon_a\,;\,t,y_t,a_t)$ obtains look-aheads from the joint posterior $p_{1|t}(y_1,a_1\mid y_t,a_t)$, as shown in light gray. Reward $r(x_1)$ evaluates the look-aheads, sending gradient signal back to guide path $(t,y_t,a_t)$.}
 \label{fig:dMFM-inner-time}
\end{figure}

\textbf{Discrete Meta Flow Maps.}
\refstepcounter{subsection}
\label{subsec:dMFM}
Here we develop the general framework adapting Meta Flow Maps to the discrete domain. We follow the notation of \citep{DFM} and work with $K$ discrete tokens. In dMFM for DNA, we have $K=4$. Let $\mathcal{V}=\{e_1,\dots,e_K\}\subset\mathbb{R}^K$ be the $K$ vertices of $\Delta^{K-1}$, the probability simplex in $\mathbb R^K$. A vertex corresponds to a token.

Discrete flow matching learns a denoiser $\psi(x_t)=\mathbb E[X_1|X_t=x_t]$ as the expected endpoint when the flow passes through $x_t$ instead of the velocity $b_t(x_t)$. Since $X_1$ is supported on $\mathcal V$, we have $\psi_t(x_t)\in \Delta^{K-1}$. If the interpolant between noise and data is linear as in equation \eqref{interpolant}, then the velocity $b_t(x_t)$ is analytic in $\psi(x_t)$ :
\begin{equation}
b_t(x)=\frac{\psi_t(x)-x}{1-t}.
\label{eq:base_drift_dMFM}
\end{equation}
$b_t(x_t)$ transports from Gaussian noise $p_0(x_0)$ to a categorical distribution $p_1(x_1)$ supported on vertices $\mathcal V$. Given $b_t(x_t)$ and intermediate state $x_t$, we extend the framework of GLASS~\citep{GLASSFlows} to sample from $p(x_1|X_t=x_t)$ by an inner flow matching process. The velocity field $\bar b_s(\bar x_s\,;\,t,x_t)$ of the inner flow matching process is analytic in $b_t$ as follows
\begin{equation}
\bar b_s(\bar x_s;t,x_t)
=
w_1\, \bar x_s + w_2\, \psi_{t^\ast}(S(\bar x_s,x_t)) + w_3\, x_t,
\label{eq:glass_teacher_dMFM}
\end{equation}
where $w_1,w_2,w_3$ are GLASS weights, and $t^*$ is a reparametrization of $t$ and $s$. The sufficient statistic $S(\bar{x}_s,\, x_t)$ is an analytic function linear in $\bar{x}_s$ and $x_t$. Drawing $\bar x_0\sim \mathcal{N}(0,\mathbb I)$ and solve for $\bar x_s$ from the ODE:
\begin{equation}
 \label{eq:inner flow}
 \frac{d}{ds}\bar{x}_s=\bar b_s(\bar x_s;t,x_t)
\end{equation}
from $s=0$ to $s=1$ yields a sample of $p(x_1|X_t=x_t)$. The inner velocity field $\bar{b}_s(\bar{x}_s;\, t, x_t)$ can be distilled into a Discrete Meta Flow Map (dMFM) $\mathbf X_{0,1}(\varepsilon \,;\,t,x_t)$ to draw a sample from $\mathcal{V}$ according to $p(x_1|X_t=x_t)$ in one shot.
\begin{theorembox}
\begin{definition}
A Discrete Meta Flow Map $\mathbf{X}_{s,u}(\cdot\,;\,t,x_t):\mathbb{R}^K\to\mathbb{R}^K$ is the solution operator for the ODE \eqref{eq:inner flow}. For each $t<1$, state $x_t$, and pair of times $0\le s\le u<1$, it satisfies
\begin{equation}
 \label{eq:dMFM defn}
 \mathbf{X}_{s, u}(\bar{x}_s\,;\, t, x_t)=\bar x_u,
\end{equation}
for $\bar x_s$ following the ODE \eqref{eq:inner flow}. The terminal map at $u=1$ is understood as an almost-sure endpoint limit.
\end{definition}
\end{theorembox}
We can reparameterize dMFM in terms of the \textit{mean meta denoiser} $\mathbf\Psi_{s,u}$:
\begin{equation}
\mathbf X_{s,u}(\bar x_s\,;\,t,x_t)
=
\frac{1-u}{1-s}\bar x_s+\frac{u-s}{1-s}\mathbf\Psi_{s,u}(\bar x_s\,;\,t,x_t),
\label{eq:meta_mean_denoiser}
\end{equation}
The meta denoiser $\mathbf \Psi_{s,u}$ is the endpoint of the secant line between $\bar{x}$ and $\mathbf X_{s,u}(\bar x_s\,;\,t,x_t)$ on the simplex $\Delta^{K-1}$. In training, we ensure $\mathbf \Psi_{s,u}$ to lie on $\Delta^{K-1}$ by parameterizing it with logits $\hat{\mathbf{z}}_{s,u}$:
\begin{equation}
\label{eq:softmax}
\mathbf{\hat\Psi}_{s,u}(\bar x_s\,;\,t,x_t)=\text{softmax}\big(\, \mathbf{\hat z}_{s,u}(\bar x_s\,;\,t,x_t)\big)\in\Delta^{K-1}.
\end{equation}
The neural network represents $\mathbf{\hat{z}}_{s,u}(\bar x_s\,;\,t,x_t)$. The meta denoiser $\mathbf{\hat\Psi}_{s,u}$ is related to the \textit{meta velocity} $\mathbf{\hat v}_{s,u}$ analogous to equation \eqref{eq:base_drift_dMFM}:
\begin{equation}
\mathbf{\hat v}_{s,u}(\bar x_s;t,x_t)
=
\frac{\mathbf{\hat\Psi}_{s,u}(\bar x_s\,;\,t,x_t)-\bar x_s}{1-s}.
\label{eq:meta_mean_velocity}
\end{equation}

\textbf{Training dMFM.}
\refstepcounter{subsection}
\label{subsec:training dMFM}
To train dMFM, we first notice the following fact:
\begin{theorembox}
\begin{proposition}[\bf{Diagonal Meta Denoiser}]
 \label{prop:diag loss}
 For the linear interpolant \eqref{interpolant}, the meta denoiser satisfies
 \begin{equation}
 \mathbf \Psi_{s,s}(\bar x_s\,;\, t, x_t)=\psi_{t^*}(S(\bar x_s,x_t)),
 \end{equation}
 where $\psi$ is the denoiser of the base discrete flow matching model. The base denoiser is evaluated at $t^*$ which is the GLASS reparameterization of $t$ and $s$. $S(\bar{x}_s, x_t)$ is the GLASS sufficient statistics.
\end{proposition}
\end{theorembox}

See Appendix \ref{app:dMFM} for a proof and analytic formulae of $t^*$ and $S(\bar x_s,x_t)$. To enforce Proposition \ref{prop:diag loss}, we introduce the diagonal loss as a KL divergence (equivalent to cross entropy up to the fixed teacher entropy) between $\hat{\mathbf\Psi}_{s,s}$ and $\psi_{t^*}$:
\begin{equation}
\label{eq:diag loss}
\mathcal L_{\mathrm{diag}}(\mathbf{\hat \Psi})
=
\mathbb{E}\left[\,
D_{KL}\bigg(\psi_{t^*}(S(\bar x_s,x_t))\bigg|\bigg|
\mathbf{\hat \Psi}_{s,s}(\bar x_s\,;\,t,x_t)\bigg)
\,
\right].
\end{equation}
With the outer condition fixed, let $D_s=\partial_s+\bar b_s\cdot\nabla_{\bar x}$. The Eulerian identity $D_s\mathbf X_{s,u}=0$ and Eq.~\eqref{eq:meta_mean_denoiser} give
\[
\mathbf\Psi_{s,u}=\mathbf\Psi_{s,s}
+\frac{(u-s)(1-s)}{1-u}\,D_s\mathbf\Psi_{s,u},\qquad s<u<1.
\]
For KL training, the neural target is made simplex-valued in logit space (Appendix~\ref{app:dMFM}).

The solution operator also satisfies consistency identities; the Eulerian, progressive, and Lagrangian formulations are given in Appendix~\ref{app:dMFM}. Each of the three losses $\mathcal{L}_{\mathrm{ESD}}$ $\mathcal{L}_{\mathrm{PSD}}$, and $\mathcal{L}_{\mathrm{LSD}}$ is called a consistency loss $\mathcal{L}_{\mathrm{con}}$. The overall training loss of $\hat{\m \Psi}$ is the sum of the diagonal loss \eqref{eq:diag loss} with any of the consistency loss
\begin{equation}
 \label{eq:sum loss}
 \mathcal{L}(\hat{\m \Psi})=\mathcal{L}_{\mathrm{diag}}(\hat{\m \Psi})+\mathcal{L}_{\mathrm{con}}(\hat{\m \Psi}).
\end{equation}
We use ESD for consistency training; PSD and LSD are theoretical alternatives.

\textbf{Multimodal Steering.}
\refstepcounter{subsection}
\label{subsec:multimodal steering}
Suppose state $x_t$ has a continuous modality $y_t$ and discrete modality $a_t$, i.e. $x_t=(y_t,a_t)$ as in Figure \ref{fig:dMFM-inner-time}. A multimodal Meta Flow Map (multiMFM) samples the joint $x_1=(y_1,a_1)$ from the posterior $p_{1|t}(y_1,a_1\mid y_t,a_t)$ and has continuous and discrete output components:
\begin{equation}
 \label{eq:multimodal mfm}
 \m X_{s,u}(\bar y_s, \bar a_s\,;\,t,y_t,a_t)=(\Phi_{s,u}^c,\,\m X^d_{s,u})(\bar y_s,\bar a_s\,;\,t,y_t,a_t)
\end{equation}
where $\Phi^c$ is the continuous MFM as in \citep{MFM} and $\m X^d$ is the dMFM introduced before. Both components depend on the joint inner and outer states; no independence between modalities is assumed. The value function $V(x_t)=V(y_t, a_t)$ can depend on both modalities. At inference-time, the paths of $y_t$ and $a_t$ are steered with partial gradients of $V(y_t,a_t)$ against $y_t$ and $a_t$ respectively.
\begin{equation}
\label{eq:multimodal steer}
\begin{cases}
 \ dY_t=(b^y_t(Y_t,A_t)+\frac{\sigma_{y,t}^2}{2}\,\partial_y V_t(Y_t, A_t))\, dt\\
 \ dA_t=(b^a_t(Y_t,A_t)+\frac{\sigma_{a,t}^2}{2}\,\partial_a V_t(Y_t, A_t))\, dt,
\end{cases}
\end{equation}

where $b_t^y$ is the velocity field of modality $y$ and $b^a_t$ is discrete flow matching velocity in the sense of equation \eqref{eq:base_drift_dMFM}. For the common linear schedule, $\sigma_{y,t}^2=\sigma_{a,t}^2=2(1-t)/t$. These ideal ODEs follow from \eqref{eq:ode} by setting $X_t=(Y_t, A_t)$ and split the gradient into $\nabla=(\partial_y,\partial_a)$.
\textbf{The coefficient used in practice.} In all our experiments we replace the coefficient
$\sigma_t^2/2$ by a tuned guidance strength $\gamma$, and we exponentiate a scaled reward:
\begin{equation}
\label{eq:practical steer}
\begin{cases}
 \ dY_t=\big(b^y_t(Y_t,A_t)+\gamma\,\widehat{\partial_y V}_t(Y_t, A_t)\big)\, dt\\
 \ dA_t=\big(b^a_t(Y_t,A_t)+\gamma\,\widehat{\partial_a V}_t(Y_t, A_t)\big)\, dt.
\end{cases}
\end{equation}
We found this more stable than the exact schedule, which diverges as $t\to0$ and vanishes as
$t\to1$ while the finite-$N$ estimate of $\nabla V$ varies in magnitude across samplers and
problem sizes. $\gamma$ and the reward scale are practical hyperparameters and form no part of the
ideal dynamics in Section~\ref{sec:methods}. We report their values for each experiment. On DNA the gradient is additionally rescaled to a fixed norm before the step. The partial gradients are estimated as in equation \eqref{MFM-G}, with the same relaxation caveat for categorical outputs. Independent modality schedules require a matching joint posterior; merely changing the two guidance coefficients does not preserve the above exact-law argument. In practice we also apply guidance windows and gradient caps, and use direction normalization in the stated DNA controls. None of these modifications preserves the exact-law guarantee; settings are reported in Appendices~\ref{app:revision-controls} and \ref{app:tabasco-training}.

\section{Experiments}

We evaluate the dMFM in DNA property guidance, and multimodal MFM on a molecule system containing discrete (atom types) and continuous (coordinates) modalities. In Section~\ref{sec:dna_experiments}, we train an unconditional DNA sequence generator and distill it into a dMFM. At inference time, we use reward guidance to generate DNA sequences with predicted cyclizability scores close to specified targets. In Section ~\ref{sec:molecular_experiments}, we perform property guidance on QM9 \citep{ramakrishnan2014quantum} and GEOM-DRUGS \citep{axelrod2022geom}. We further compare dMFM against common inference-time steering frameworks and examine posterior diversity and Monte Carlo error across sequence lengths. 

\begin{figure}[H]
 \centering
 \includegraphics[width=0.8\linewidth]{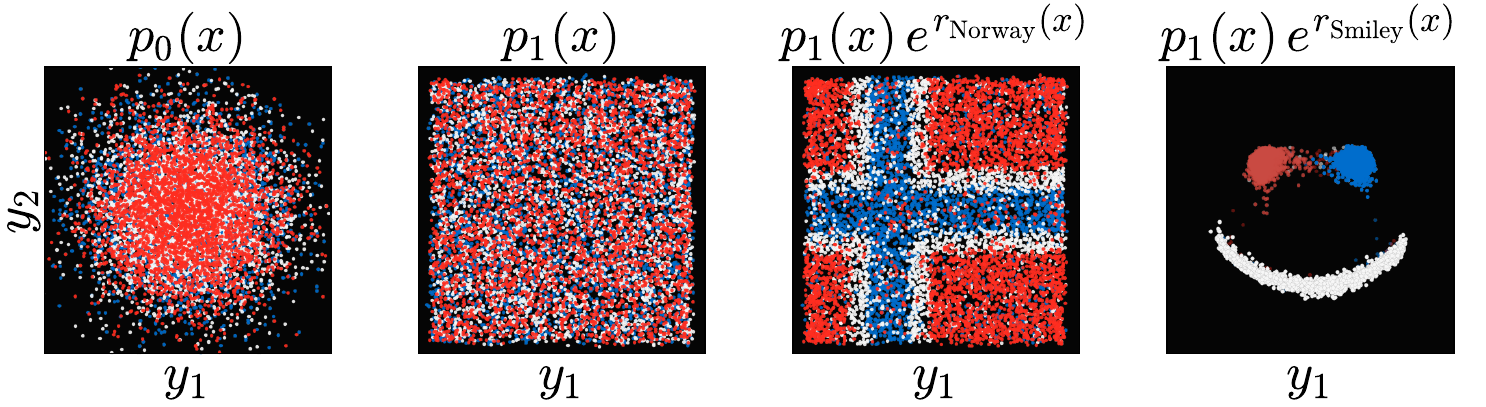}
 \caption{Examples of posterior guidance using a multimodal Meta Flow Map. $p_0(x)$ is the noise distribution, and $p_1(x)$ is the base model distribution. The Norway example steers only color coordinates, while the Smiley example steers both position and color. Both are steered with the one-step multiMFM: the Norway panel uses 100 outer steps with $N=8$ posterior samples and guidance over $t\in[0.80,0.95]$, the Smiley panel 200 outer steps with $N=16$, position guidance over $t\in[0,0.999]$ and color guidance over $t\in[0.80,0.98]$.}
 \label{fig:multimodal-toy}
\end{figure}

In Figure~\ref{fig:multimodal-toy} we give a synthetic multimodal illustration of multiMFM. We steer colored particles in $\mathbb R^2$ into a Norway flag or a smiley (Figure~\ref{fig:multimodal-toy}). For the flag, we steer only color, preserving the square spatial distribution. For the smiley, we steer position and color together. Details are in Appendix~\ref{app:toy-example}.

\subsection{Mechanical Property-Guided DNA Design}
\label{mechanical_prop}
\label{sec:dna_experiments}

We train a dMFM DNA sequence model and evaluate reward-guided sampling. First, we train a base discrete flow model in the ambient sequence space $(\mathbb{R}^{4})^{L}$, with each nucleotide represented by a vertex of $\Delta^{3}\subset\mathbb{R}^{4}$. The model architecture is similar to that of \citep{DFM}. After training the base model, we distill it into a dMFM using the Eulerian self-distillation (ESD) loss. As done in \citep{MFM}, we condition the dMFM network on the outer time and state $(t,x)$. We use a one-step student for the primary cyclizability experiment and vary the number of posterior draws in the controlled comparison. Architectural details are given in Appendix~\ref{dMFM_archi}.

Sequence-encoded DNA mechanics can carry regulatory information beyond
transcription-factor motif content. Loop-seq measurements showed that
intrinsic cyclizability is sequence dependent and that promoter-proximal
yeast nucleosome-depleted regions contain unusually low-cyclizability DNA
\citep{basu2021measuring}. Subsequent work used sequence-based
cyclizability prediction to study mechanical selection across eukaryotic
genomes \citep{park2024probing}, while related studies linked local
nucleosomal DNA mechanics to transcription-factor binding
\citep{mariani2025dna}. We evaluate dMFM for DNA design guided by predicted cyclizability. Given a target score, a pretrained guide predictor defines a terminal reward favoring 50-bp sequences whose predicted scores are close to the target. Reward-guided sampling generates candidate sequences whose mechanical properties and any regulatory effects require experimental validation.

\begin{figure}[H]
 \centering
 \includegraphics[width=\linewidth]{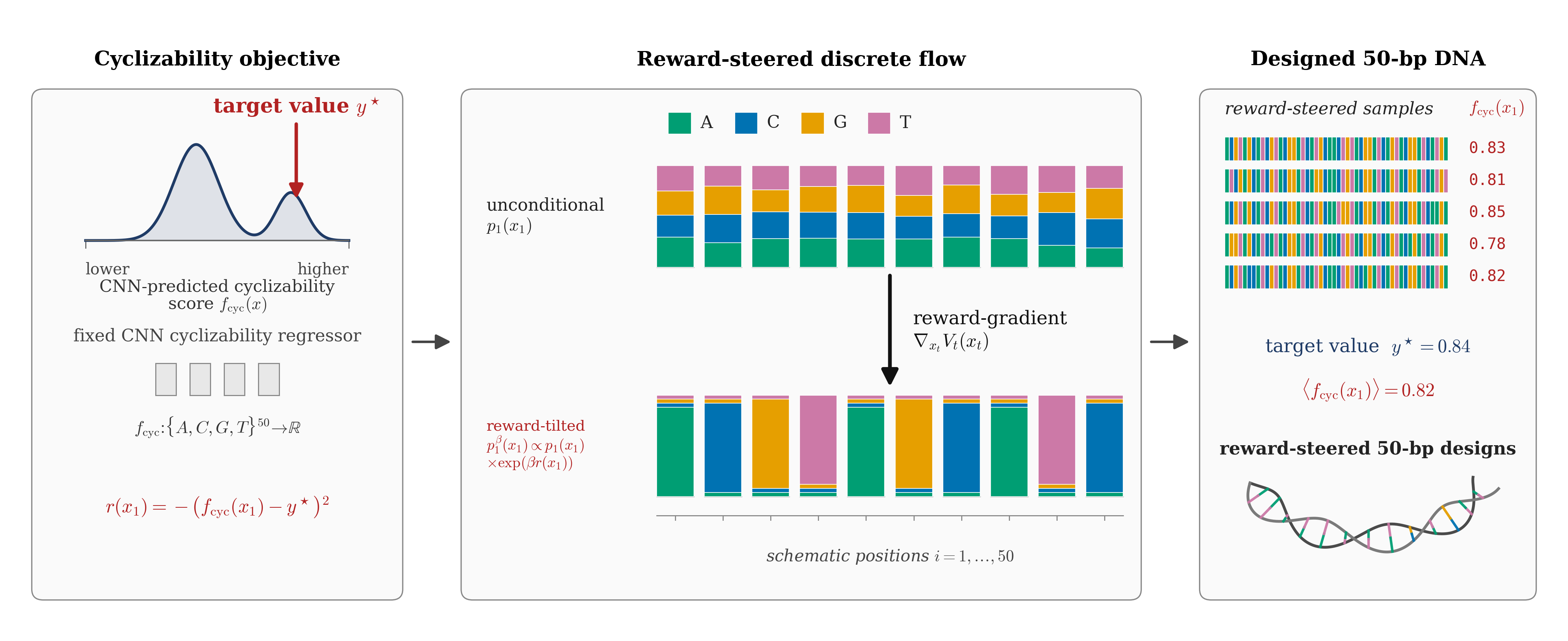}
 \caption{
\textbf{Schematic of cyclizability-guided DNA design.} The displayed target illustrates the
procedure. The experiment uses targets $-1$ and $+1$ and the scaled reward in
Eq.~\eqref{eqn:guidance reward dna}.
A guide predictor $f_{\mathrm{guide}}$ evaluates the terminal reward and supplies gradients for
sampling. Generated sequences are evaluated using a
parent-disjoint oracle predictor $f_{\mathrm{oracle}}$, which is not shown
above and is not used during guidance. On the 58 held-out test parents (8,294 windows), the guide
obtains Pearson $r=0.88$ with MAE $0.159$ and the oracle $r=0.87$ with MAE $0.162$. Their
independence is in training data (disjoint parents, different seeds), not architecture.
}
 \label{fig:dMFM_cyclizability_schematic}
\end{figure}

We evaluate cyclizability-guided DNA design for target scores
$y^\star\in\{-1,+1\}$. To separate guidance from evaluation, we train
two cyclizability regressors, a guide $f_{\mathrm{guide}}$ and an oracle
$f_{\mathrm{oracle}}$, on disjoint sets of parent sequences. Only
$f_{\mathrm{guide}}$ is differentiated during sampling, using the terminal reward
\begin{equation}
\label{eqn:guidance reward dna}
 r_{\mathrm{guide}}(x_1;y^\star)
 =
 -\kappa\left(f_{\mathrm{guide}}(x_1)-y^\star\right)^2,\qquad \kappa=\frac{0.5}{2(0.15)^2}\simeq11.1.
\end{equation}
The oracle is for evaluation and never used for guidance.
For each target, we generate 1,000 guided--unguided pairs of 50-bp sequences, using identical
initial noise within each pair, one dMFM step, and 32 posterior draws. We report oracle-evaluated
target error in Table~\ref{tab:dna-independent-oracle}. This protocol tests whether
target attainment transfers to a predictor trained on parent-disjoint data,
rather than measuring success only with the model being optimized. Target attainment transfers
strongly to the parent-disjoint oracle. Guidance
reduces oracle MAE from $1.174$ to $0.153$ for $y^\star=+1$ and from
$0.833$ to $0.117$ for $y^\star=-1$. This does not establish experimental
biological validity, because the oracle remains a learned predictor, but it
shows that the observed gains are not solely an artifact of evaluating with
the regressor used for guidance. The guided errors of 0.153 and 0.117 are comparable to the
oracle's own MAE of 0.16 against measured C0 on the held-out parents. Actual cyclizability on the
generated sequences remains unmeasured.

\begin{table}[t]
\centering\small
\caption{Independent cyclizability evaluation, 1,000 noise-paired guided/unguided sequences per target, one dMFM step and 32 posterior draws. The guide and oracle use disjoint parent sequences. Brackets are 95\% percentile bootstrap intervals over pairs (2,000 resamples). Guidance reduces oracle target error in 98.3\% ($+1$) and 97.2\% ($-1$) of pairs.}
\label{tab:dna-independent-oracle}
\resizebox{\linewidth}{!}{%
\begin{tabular}{crrrrr}
\toprule
Target & \multicolumn{2}{c}{Mean oracle score} & Unguided MAE & Guided MAE & Paired improvement \\ $y^\star$ & Unguided & Guided & \multicolumn{3}{c}{mean [95\% CI]} \\
\midrule
$+1$ & $-0.171$ & $0.920$ & $1.174\,[1.149,1.200]$ & $0.153\,[0.146,0.161]$ & $1.020\,[0.994,1.048]$ \\
$-1$ & $-0.171$ & $-0.964$ & $0.833\,[0.806,0.857]$ & $0.117\,[0.111,0.123]$ & $0.715\,[0.688,0.742]$ \\
\bottomrule
\end{tabular}}
\end{table}

To test steering without any learned reward evaluator, we additionally use
two exactly computable sequence rewards: a smooth occurrence score for the
motif \texttt{TTTTTC}, and a conjunction requiring both \texttt{TTTTTC}
and \texttt{AAAATT}. Across lengths $L\in\{50,100,200,400\}$, guidance
improves around 95\% of matched guided--unguided pairs, with all guidance hyperparameters fixed,
and preserves both sample uniqueness and Evo2 likelihood in every setting
(Appendix~\ref{app:exact-dna-rewards}).

Each 100-bp loop-seq record contains a central 50-bp yeast sequence flanked by fixed 25-bp adapters
and has a measured C0 value. Consecutive yeast windows overlap by 43 bp, allowing us to reconstruct
576 contiguous 1,044-bp parent sequences. Parents are split once into disjoint sets before window
extraction. Details are in Appendix~\ref{app:exact-dna-rewards}.

The separate diversity analysis shows complete sample uniqueness, with pairwise diversity at
99.7\% and 99.1\% of held-out diversity for positive and negative targets
(Appendix~\ref{app:dna-diversity}). Additional quantitative results for this DNA design task,
including predicted cyclizability score distributions for each target value, are reported in
Appendix~\ref{molecule train results}.

\paragraph{What does distillation add?} We fix the generator, reward, guidance rule, and budget of
16 inner calls. One-step dMFM reaches oracle MAE $0.1705\pm0.0037$, compared with
$0.1973\pm0.0028$ for the best tested direct-GLASS allocation (SEM, three seeds). In separate
batched timings, hard-token dMFM takes 5.96 ms/output, direct GLASS takes 9.17, and pathwise dMFM
takes 11.74. Hard-token and pathwise dMFM reach comparable accuracy when tuned separately.
Appendix~\ref{app:revision-controls} gives the allocations, reward calls, and exact discrete-law
check. Table~\ref{tab:rebuttal-dna-endpoints} compares the tuned method with deterministic endpoint
guidance and search.

\subsection{Multimodal Molecular Property Guidance}
\label{sec:molecular_experiments}

\subsubsection{QM9}
We model heavy atoms by their discrete types and continuous 3D coordinates. Our base generator adapts TABASCO \citep{vonessen2026tabasco} by replacing its categorical CTMC with a flow from a Gaussian prior to the simplex. We distill one multiMFM posterior sampler and reuse it across all property objectives. On QM9, the two distillation stages take a total of 2.50 hours on one H100 (Appendix~\ref{app:revision-cost}). For QM9 we use TFG-Flow's heavy-atom setup and report its published baselines, including the reference and conditional-model rows from \citet{EEGSDE} and training-free diffusion rows from \citet{ye2024tfg}. Table~\ref{tab:full_property_comparison} reports our MAE over all generated outputs, matching the population used for the published TFG-Flow MAE. The generators differ. Table~\ref{tab:qm9-confirmation-populations} also gives PoseBusters (PB) validity and errors on PB-valid outputs. Our QM9 configuration checks chemical validity, connectivity, bond lengths and angles, planarity, and internal clashes. The internal-energy test is disabled. TFG-Flow separates training-based from training-free methods; multiMFM is distilled once and then accepts any reward, and the distillation buys sampling efficiency rather than controllability, since the same steering can be run training-free with multimodal GLASS at higher inference cost.

\begin{table}[!htb]
    \centering
    \caption{
    Mean absolute error (MAE) for molecular property guidance.
    Published reference values, including the QM9 adaptation of Cond-Flow, are from the TFG-Flow benchmark \citep{lin2025tfg}.
    Energy-related properties are reported in meV.
    Our rows include every output and report mean $\pm$ SD over three seeds with 1,024 molecules per seed. TFG-Flow also reports all-output MAE. Published references use different generators. Table~\ref{tab:qm9-confirmation-populations} gives PB validity and PB-subset errors. Lower is better.
    }
    \small\setlength{\tabcolsep}{3pt}\label{tab:full_property_comparison}
    \resizebox{\textwidth}{!}{%
    \begin{tabular}{lcccccc}
        \toprule
        \textbf{Method}
        & $C_v$
        & $\mu$
        & $\alpha$
        & $\Delta\varepsilon$
        & $\varepsilon_{\mathrm{HOMO}}$
        & $\varepsilon_{\mathrm{LUMO}}$ \\
        \midrule

        Upper bound
        & 6.87
        & 1.61
        & 8.98
        & 1464
        & 645
        & 1457 \\

        \#Atoms
        & 1.97
        & 1.05
        & 3.86
        & 886
        & 426
        & 813 \\

        Lower bound
        & 0.040
        & 0.043
        & 0.09
        & 65
        & 39
        & 36 \\

        \midrule

        Cond-EDM \citep{hoogeboom2022equivariant}
        & 1.065
        & 1.123
        & 2.78
        & 671
        & 371
        & 601 \\

        EEGSDE \citep{EEGSDE}
        & 0.941
        & 0.777
        & 2.50
        & 487
        & 302
        & 447 \\

        UniGEM \citep{feng2025unigem}
        & 0.873
        & 0.805
        & 2.22
        & 511
        & 233
        & 592 \\

        Cond-Flow \citep{campbell2024generative}
        & 1.52
        & 0.962
        & 3.10
        & 805
        & 435
        & 693 \\

        \midrule

        DPS \citep{chung2024diffusionposteriorsamplinggeneral}
        & 5.26
        & 63.2
        & 51169
        & 1380
        & 744
        & \text{NA} \\

        LGD \citep{song2023loss}
        & 3.77
        & 1.51
        & 7.15
        & 1190
        & 664
        & 1200 \\

        FreeDoM \citep{yu2023freedom}
        & 2.84
        & 1.35
        & 5.92
        & 1170
        & 623
        & 1160 \\

        MPGD \citep{he2024manifold}
        & 2.86
        & 1.51
        & 4.26
        & 1070
        & 554
        & 1060 \\

        UGD \citep{bansal2024universal}
        & 3.02
        & 1.56
        & 5.45
        & 1150
        & 582
        & 1270 \\

        TFG \citep{ye2024tfg}
        & 2.77
        & 1.33
        & 3.90
        & 893
        & 568
        & 984 \\

        TFG-Flow \citep{lin2025tfg}
        & 1.75
        & 0.817
        & 2.32
        & 804
        & 364
        & 941 \\

        \midrule

        multiMFM (Ours) & $0.445 \pm 0.010$ & $0.592 \pm 0.011$ & $1.103 \pm 0.091$ & $494 \pm 11$ & $246 \pm 2$ & $322 \pm 15$ \\

        multiMFM-SS (Ours) & $0.431 \pm 0.010$ & $0.575 \pm 0.015$ & $1.020 \pm 0.054$ & $470 \pm 7$ & $243 \pm 7$ & $278 \pm 14$ \\

        \bottomrule
        \normalsize
    \end{tabular}%
    }
\end{table}
MultiMFM has lower all-output MAE than the published TFG-Flow reference on all six properties. Endpoint PB validity ranges from $90.0\%$ to $92.4\%$. Steer-search (multiMFM-SS) stores late base-model endpoint predictions along the same guided trajectory. It returns the PB-valid candidate with the lowest guide-predicted error, falling back to the integration endpoint if none qualifies. This increases PB validity to $95.6$--$98.6\%$. The outer integration step already computes the prediction needed for each candidate, so SS can reuse it. Our implementation recomputed it at each selected step (Algorithm~\ref{alg:mol mfm steer search}). Both methods use the same cross-entropy/ESD student with four off-diagonal jumps and 32 posterior samples per outer step.

We fixed configurations using oracle MAE within a tuning-run endpoint PB-validity band of $[0.90,0.93]$; the oracle is therefore involved in hyperparameter selection, though never in guidance. Table~\ref{tab:full_property_comparison} reports three confirmation seeds (7, 99 and 2024) at these settings, with 1,024 molecules per seed, and the only steer-search setting is the earliest time from which a candidate may be selected (Appendix~\ref{app:qm9-steering-protocol}). In a separate low-budget comparison using the same base generator, multiMFM reaches polarizability MAE 1.667 Bohr$^3$ at 470 generator forward equivalents, versus 2.477 at 473 for DPS. These counts measure generator work. The multiMFM runs also recorded trajectory time, while a separate timing audit evaluated DPS at other budgets (Appendix~\ref{app:revision-cost}).

\paragraph{Steering two properties at once.} Because the multiMFM sampler does not depend on the reward, the same distilled model can be steered toward two properties at once. We follow the paired-target benchmark of TFG-Flow \citep{lin2025tfg}, where the log-reward is the negative weighted sum of the two squared property errors. Each pair includes the dipole moment $\mu$. We reran TFG-Flow using the same target-sampling protocol. In all three pairs, multiMFM has lower error than TFG-Flow on both properties and also returns more PoseBusters-valid molecules (Table~\ref{tab:multiobjective}). On the gap and dipole pair, for example, the gap MAE drops from 981 to 525~meV and the dipole MAE from 1.05 to 0.71~D. Steer-search lowers the errors further and raises validity to about 95\%. Reward weights and the selection protocol are in Appendix~\ref{app:joint-steering}.

\begin{table}[t]
\centering\footnotesize
\caption{\textbf{Joint property steering on QM9.} MAE over all 1,024 outputs per seed and PoseBusters validity (PB, \% of outputs), reported as mean $\pm$ SD over three seeds. Units: $C_v$ in cal/(mol\,K), $\Delta\varepsilon$ in meV, $\alpha$ in Bohr$^3$, $\mu$ in D. Lower MAE and higher PB are better; the best value in each column is in bold.}
\label{tab:multiobjective}
\newcommand{\tsd}[1]{\,{\scriptsize$\pm$#1}}
\setlength{\tabcolsep}{4pt}
\begin{adjustbox}{max width=\linewidth}
\begin{tabular}{lccccccccc}
\toprule
& \multicolumn{3}{c}{$C_v$ and $\mu$} & \multicolumn{3}{c}{$\Delta\varepsilon$ and $\mu$} & \multicolumn{3}{c}{$\alpha$ and $\mu$} \\
\cmidrule(lr){2-4}\cmidrule(lr){5-7}\cmidrule(lr){8-10}
Method & $C_v$ & $\mu$ & PB & $\Delta\varepsilon$ & $\mu$ & PB & $\alpha$ & $\mu$ & PB \\
\midrule
TFG-Flow & 1.956\tsd{0.015} & 1.030\tsd{0.034} & 83.1\tsd{1.3} & 980.7\tsd{29.6} & 1.046\tsd{0.055} & 85.2\tsd{1.2} & 2.609\tsd{0.238} & 1.169\tsd{0.034} & 85.8\tsd{1.2} \\
multiMFM & 0.668\tsd{0.012} & 0.682\tsd{0.016} & 91.0\tsd{0.5} & 525.3\tsd{11.2} & 0.706\tsd{0.021} & 89.2\tsd{0.9} & 1.380\tsd{0.002} & 0.723\tsd{0.022} & 88.7\tsd{1.1} \\
multiMFM-SS & $\mathbf{0.625}$\tsd{0.010} & $\mathbf{0.655}$\tsd{0.010} & $\mathbf{95.5}$\tsd{0.5} & $\mathbf{484.5}$\tsd{8.2} & $\mathbf{0.670}$\tsd{0.019} & $\mathbf{95.1}$\tsd{0.1} & $\mathbf{1.352}$\tsd{0.034} & $\mathbf{0.689}$\tsd{0.016} & $\mathbf{95.4}$\tsd{0.8} \\
\bottomrule
\end{tabular}
\end{adjustbox}
\end{table}

\begin{figure}[H]
\centering
\includegraphics[width=0.88\linewidth]{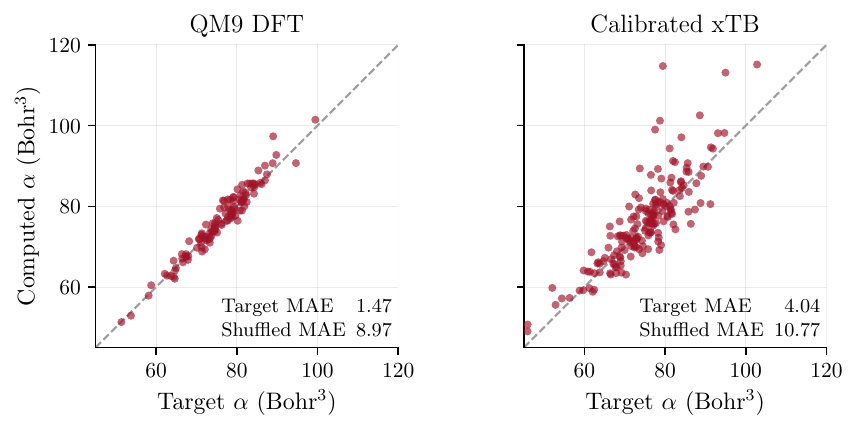}
\caption{\textbf{Independent polarizability checks.} Requested targets against QM9 DFT labels for generated molecules found in QM9 (left), and against calibrated D4 dispersion-model estimates from GFN2-xTB after hydrogen addition and relaxation for the remaining molecules (right). The diagonal marks exact agreement. The shuffled control reassigns targets among the molecules in each panel.}
\label{fig:polarizability-check}
\end{figure}

\paragraph{Independent polarizability checks.} The reported property errors come from a learned
oracle, so we also check polarizability outside any learned evaluator. For 117 generated structures
matching QM9, existing DFT labels give MAE 1.47 against their requested targets versus 8.97 after
target shuffling. For 180 unmatched structures, calibrated D4 estimates from GFN2-xTB give 4.04 versus 10.77.
Figure~\ref{fig:polarizability-check} shows the spread across structures. These checks support
polarizability targeting while revealing larger errors than the learned oracle. Appendix~\ref{app:polarizability} gives the matching and calibration protocols.

\subsubsection{GEOM-DRUGS}

On GEOM-DRUGS we steer toward structural fingerprints drawn from target pools capped at 71 or 30 heavy atoms. Generated molecules average about 25 heavy atoms in both settings. For a target fingerprint $c$, the guide $\mathcal E$ predicts bit probabilities from a molecule $G$. We use the reward $r_c(G)=20\,T_{\mathrm{soft}}(\mathcal E(G),c)$ in Eq.~\eqref{MFM-G}, where $T_{\mathrm{soft}}$ is the differentiable Tanimoto similarity. We train the guide using TFG-Flow's architecture and evaluate similarity by counting FP2 fingerprints directly on the generated molecules.

\begin{figure}[H]
    \centering
    \includegraphics[width=0.92\linewidth]{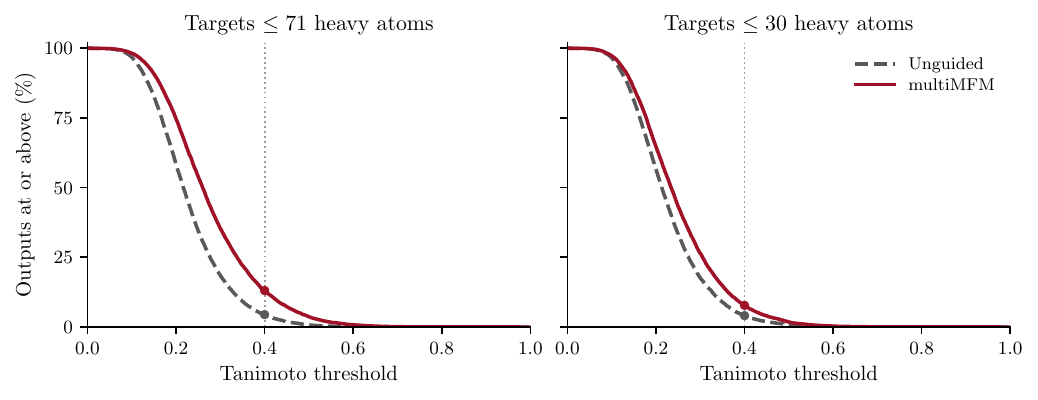}
    \caption{\textbf{How often do generated molecules reach a given fingerprint similarity?} Each curve gives the percentage of all 12,288 outputs per arm with FP2 Tanimoto similarity at or above the threshold on the horizontal axis. At a given threshold, a higher curve means more molecules reach it. The dots mark the 0.4 threshold discussed in the text. Guided and unguided trajectories share targets and initial noise.}
    \label{fig:geom-fingerprint}
\end{figure}

With the 71-atom target cap, guidance raises mean Tanimoto similarity from 0.229 to 0.276 and PB validity from $87.5\%$ to $89.5\%$ (Table~\ref{tab:geom_drugs_multimfm}). Figure~\ref{fig:geom examples} shows individual examples. Across all outputs, the fraction reaching a similarity of at least 0.4 rises from $4.44\%$ to $13.09\%$ with this cap and from $4.08\%$ to $7.77\%$ with the 30-atom cap (Figure~\ref{fig:geom-fingerprint}).

Under TFG-Flow's 30-heavy-atom cap and all-output scoring convention, mean similarity rises from 0.226 to 0.249 for our generator and from 0.170 to 0.208 for their published generator \citep{lin2025tfg}. The random-pair reference at this cap is 0.210. The 30-atom experiment uses a smaller guidance budget than our 71-atom experiment. Appendix~\ref{app:revision-fingerprint} gives the settings.
\begin{table}[H]
\small
\centering
\caption{\textbf{GEOM-DRUGS structural fingerprint guidance.} We report mean counted FP2 Tanimoto similarity to the target and the percentage of outputs passing PoseBusters. The floor is a random-pair reference from real molecules, and the margin is the mean minus this reference. For the 71-atom cap, the reference pairs a 20--30-heavy-atom molecule with a target of up to 71 heavy atoms. For the 30-atom cap, both molecules have at most 30 heavy atoms. Our uncertainties are SEM across three replicates of 4,096 outputs, each pooling four independent generation seeds. All our outputs converted successfully. TFG-Flow counts conversion failures as zero.}
\label{tab:geom_drugs_multimfm}
\begin{tabular*}{\linewidth}{@{\extracolsep{\fill}}lccc}
\toprule
Method & Tanimoto similarity $\uparrow$ & margin over floor $\uparrow$ & PB-valid (\%) \\
\midrule
\multicolumn{4}{l}{\emph{Molecules up to 71 heavy atoms}}\\
\quad Random pair of real molecules (floor) & $0.2195$ & --- & --- \\
\quad Our base generator (unguided) & $0.2288 \pm 0.0006$ & $+0.009$ & $87.5 \pm 0.2$ \\
\quad multiMFM & $\mathbf{0.2760 \pm 0.0016}$ & $\mathbf{+0.057}$ & $\mathbf{89.5 \pm 0.3}$ \\
\midrule
\multicolumn{4}{l}{\emph{Capped at 30 heavy atoms, TFG-Flow's protocol}}\\
\quad Random pair of real molecules (floor) & $0.2099$ & --- & --- \\
\quad TFG-Flow unconditional & $0.170 \pm 0.001$ & $-0.040$ & --- \\
\quad TFG-Flow \citep{lin2025tfg} & $0.208 \pm 0.002$ & $-0.002$ & --- \\
\quad Our base generator (unguided) & $0.2259 \pm 0.0004$ & $+0.016$ & $87.5 \pm 0.2$ \\
\quad multiMFM & $\mathbf{0.2488 \pm 0.0005}$ & $\mathbf{+0.039}$ & $\mathbf{89.0 \pm 0.5}$ \\
\bottomrule
\end{tabular*}
\normalsize
\end{table}

\subsection{Scaling and Robustness Study}

Posterior pairwise Hamming distances remain close to the GLASS reference from 50 to 400 bp
(Appendix~\ref{app:posterior-diversity}). We compare dMFM and multiMFM against inference-time
methods that share our base generator, our guide and our held-out oracle: best-of-$N$, which draws
$N$ samples and keeps the best; Feynman--Kac (FK) steering, which carries a population of particles
and periodically resamples it by look-ahead reward; DPS, which steers a single trajectory using the
reward at the model's one-step denoiser; and a deterministic endpoint flow-map (FMAP) control, the
look-ahead rule associated with Riemannian MeanFlow \citep{woo2026riemannian}, evaluated by
integrating the teacher flow to the endpoint so that no learned flow-map error is incurred. Appendix~\ref{app:revision-cost} gives generator and reward calls and measured sampling times. Table~\ref{tab:rebuttal-dna-endpoints} compares DNA endpoint guidance, DPS, FK and search. When the tuned FK
temperature goes to zero, FK becomes best-of-$N$. Search is not uniformly weaker: on the GEOM
fingerprint task best-of-$N$ is competitive with guidance at matched cost
(Appendix~\ref{app:revision-fingerprint}).

\paragraph{Scale-free Monte Carlo convergence.} We compare dMFM estimates of the value gradient in Eq.~\eqref{MFM-G} with a numerical GLASS reference for a quadratic GC-content target, a smooth motif-occurrence score, and a smooth two-motif conjunction (Appendix~\ref{app:scale-free-protocol}). Raw per-coordinate error relative to the GLASS reference depends on the scale of the reward gradient. When a sequence-level gradient is distributed over more coordinates, both its per-coordinate magnitude and the absolute error can decrease. We therefore report pooled relative $\ell_1$ error and mean cosine similarity. At each length, we evaluate 32 conditioning states obtained by integrating the base flow to $t=0.5$, with eight independent noise pools per state. Increasing the reference sample count reduces Monte Carlo noise. The reference still depends on the numerical solver and the relaxation used to differentiate categorical predictions.

\begin{figure}[H]
 \centering
 \includegraphics[width=\linewidth]{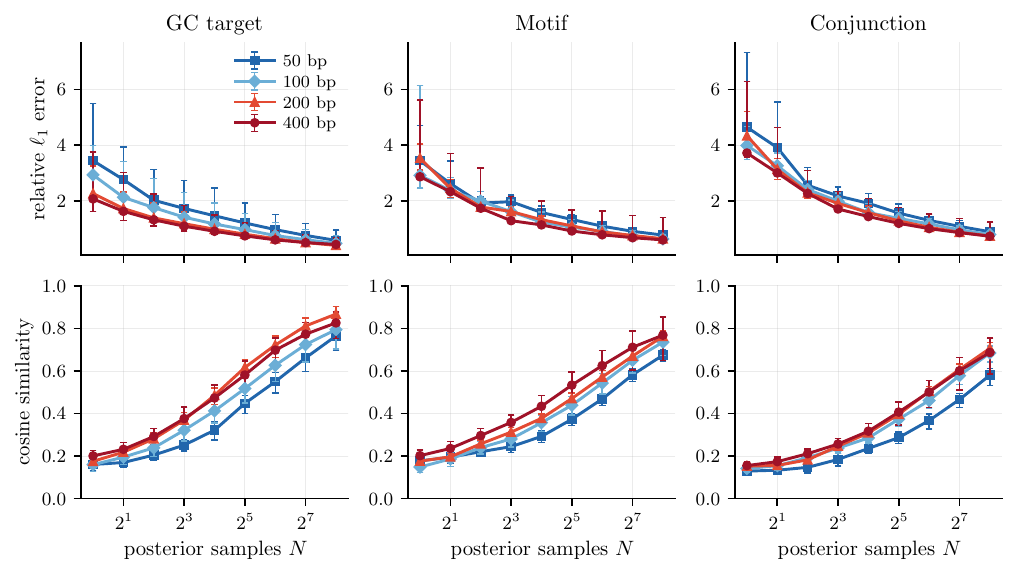}
 \caption{\textbf{Finite-sample dMFM gradient estimation from 50 to 400 bp.} We compare against an independent GLASS reference using 2,048 posterior samples. The top row shows pooled relative $\ell_1$ error and the bottom row shows mean cosine similarity. Conditioning states come from the base flow at $t=0.5$. Each dMFM posterior draw uses one network evaluation.}
 \label{fig:dna-scaling}
\end{figure}

Both relative $\ell_1$ error and cosine similarity improve as the number of posterior samples
increases. Crucially, neither relative error nor directional agreement deteriorates systematically
between 50 and 400 bp. This is not a claim that a fixed budget suffices for arbitrary sequence
lengths. At $N=8$, relative errors are $1.09$--$2.18$ and cosine similarities are $0.18$--$0.38$:
agreement with the reference is weak at this budget and generally improves with more draws (Appendix~\ref{app:scale-free-full}). The following fixed-quality study
tests whether these diagnostics translate into design accuracy and runtime.

\begin{figure}[H]
\centering
\includegraphics[width=\linewidth]{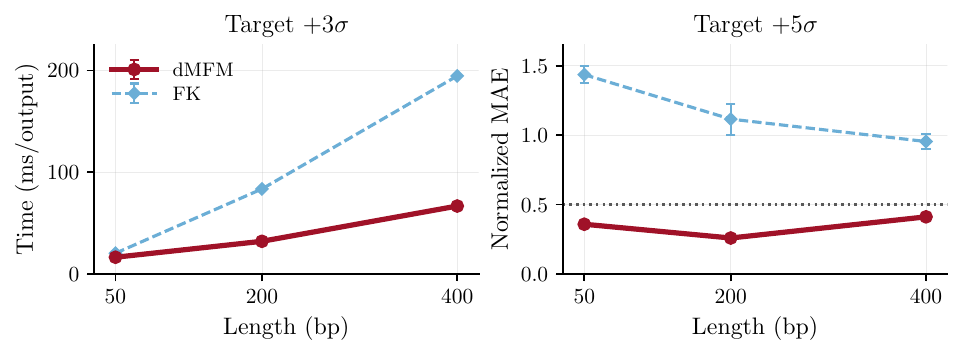}
\caption{\textbf{DNA steering at fixed quality.} Left: sampling time for the $+3\sigma$ target, with each method at its fastest setting that meets all three criteria. Right: normalized MAE for the $+5\sigma$ target. FK meets the criteria at none of the tested budgets there, so we show dMFM at its fastest passing setting and FK at its lowest error. The dotted line marks the MAE cutoff. Points and bars give the mean and SD over three seeds.}
\label{fig:fixed-quality}
\end{figure}

\paragraph{Sampling time at fixed quality.}\label{sec:fixed-quality}
We measure how long it takes to meet a design objective that rewards four motifs at once, with the target set $3\sigma$ or $5\sigma$ above the unguided mean. A setting counts as successful if its normalized target MAE is at most 0.5, its pairwise diversity is at least 90\% of the unguided reference, and at least 95\% of its sequences are unique. We compare the fastest tested dMFM and Feynman--Kac (FK) settings that meet these criteria (Figure~\ref{fig:fixed-quality}). For the $+3\sigma$ target at 400 bp, dMFM needs 66.8 ms per sequence and FK needs 194.5 ms, so dMFM is nearly three times faster. For the $+5\sigma$ target, dMFM succeeds at every tested length from 50 to 400 bp with 16 posterior samples, while FK does not reach the accuracy threshold at any budget we tried. Timings include reward evaluation and were measured on one H200 with batch size 25. Appendix~\ref{app:fixed-quality} gives the settings and per-seed variability.

\section{Discussion}

We have extended the framework of meta flow maps to the discrete and multimodal domains and
presented dMFM and multiMFM. The same posterior sampler steers individual QM9 properties and pairs
of properties by changing the reward at inference time: all-output MAE is below the published
TFG-Flow reference on all six single-property targets
(Table~\ref{tab:full_property_comparison}), and in all three paired tasks both property errors fall
relative to our TFG-Flow rerun with higher endpoint validity (Table~\ref{tab:multiobjective}). The
conditional baselines train one generator per property, where multiMFM reuses a single
reward-independent backbone distilled once in 2.50 GPU-hours. On top of multiMFM, steer-search
uses the same guided trajectories and improves both all-output accuracy and the fraction of returned molecules that pass PoseBusters. On GEOM-DRUGS the approach carries to
drug-sized molecules, where the Tanimoto similarity with the target fingerprint exceeds both the
floor given by randomly paired molecules and TFG-Flow's published value.

We showcased the potential of dMFM in scientific domains by designing DNA with a target
cyclizability and with prescribed motifs. On DNA, the controlled comparison against direct GLASS
isolates the benefit of distillation at a fixed inner budget, and the fixed-quality experiment
measures how much sampling time is needed as sequences grow from 50 to 400 bp.

These benefits depend on the target and on how quality is measured, and four limits are worth
stating plainly. Search is competitive for mild geometric targets on GEOM, where best-of-$N$
matches guidance at equal cost (Appendix~\ref{app:revision-fingerprint}). Independent
polarizability checks give larger target errors than the learned oracle. Steer-search
scores candidates with the guide $f_{\textrm{guide}}$ rather than the oracle, and configurations
were selected using oracle MAE inside a validity band, so the reported numbers are not free of
oracle involvement in tuning. Finally, the finite-sample value gradient is a heuristic at the low
budgets we use end to end. Our work opens avenues for applying dMFM and multiMFM steering
to base models with higher intrinsic validity, and to larger-scale protein and DNA
structure--sequence co-design.

\FloatBarrier
\section*{Impact Statement}
This paper presents work whose goal is to advance the field
of Machine Learning. There are many potential societal
consequences of our work, none which we feel must be
specifically highlighted here.
We used published yeast and molecular datasets and evaluated all generated designs
computationally. Experimental measurements would be needed to confirm the cyclizability of a
generated DNA sequence or to establish the biological activity or safety of a generated molecule.
Appendix~\ref{app:licenses} identifies the data sources and the available licensing information.

\section*{Reproducibility Statement}
Appendix~\ref{app:proofs} gives the assumptions and derivations for posterior steering, and
Appendix~\ref{app:algorithms} gives pseudocode for sampling and candidate selection.
For the DNA experiments, Appendix~\ref{dMFM_archi} describes the model and training settings, and
Table~\ref{tab:parent-split} reports the number of parent sequences and extracted windows in each
split. For QM9 and GEOM-Drugs, Appendix~\ref{app:tabasco-training} gives the generator,
distillation, and guidance settings. Appendix~\ref{app:revision-controls} specifies how
configurations were selected, which outputs were scored, how variability across seeds was
calculated, and how sampling time was measured.

\section*{Acknowledgments}
UU and SW contributed equally and agreed their name may be exchanged. UU and BK acknowledges support from the NSF through the Harvard University Materials Research Science and Engineering Center Grant No. DMR-2011754 and by the NSF Harnessing the Data Revolution Big Idea under Grant No. 2118201. UU is supported by Aker Scholarship, SW is supported by Kempner Graduate Fellowship. MSA and SW are also supported by the National Science Foundation under Cooperative Agreement PHY-2525568 (The NSF AI Institute for Artificial Intelligence and Fundamental Interactions, http://iaifi.org/). ZX and EDZ acknowledge support from the National Institutes of Health under grant number DP2GM164606. This work has been made possible in part by a gift from the Chan Zuckerberg Initiative Foundation to establish the Kempner Institute for the Study of Natural and Artificial Intelligence. We wish to thank the discussions with Peter Potaptchik, Peter Holderrieth, Adhi Saravanan, Keith Matanachai and Donghae Lee who have all been very helpful for this work.

\bibliographystyle{plainnat}
\bibliography{bibliography}

\appendix
\section{Additional Background and Related Work}
\label{app:related-work}

For small molecule design, unconditional generation is rarely sufficient. Molecules are usually sought under task-specific constraints or desired properties. Materials applications may require compounds with target electronic, thermodynamic, or mechanical properties, such as a desired band gap, formation energy, or elastic response, while drug-discovery applications often require ligands that bind a protein pocket and simultaneously satisfy constraints such as affinity, selectivity, solubility, toxicity, and synthetic accessibility \citep{zeni2025generative,chen2024mattergpt,kadan2025guided,hu2025target,fromer2024pareto}. Since these objectives can compete with one another, practical molecular design requires generative models that can adapt across multiple design tasks.

Sequence-dependent DNA mechanics are increasingly recognized as contributors to nucleosome organization and cis-regulatory function \citep{basu2021measuring,basu2022deciphering,jiang2023assessing,mariani2025dna}. Promoters and active enhancers often coincide with nucleosome-depleted or accessible chromatin, and evidence suggests that these patterns may be shaped in part by sequence-encoded mechanical properties, including intrinsic cyclizability, a proxy for DNA bendability \citep{basu2021measuring,jiang2023assessing}. Yet many motif-centric synthetic regulatory designs specify transcription factor binding sites while leaving the surrounding DNA-shape and flexibility context under-specified \citep{yella2018flexibility, zhang2023deep}. Designing sequences with target mechanical profiles could help synthetic regulatory regions better resemble natural cis-regulatory elements.

\paragraph{Generative models for molecular and sequence design.}
Recent 3D molecular generators use equivariant diffusion, flow matching, or diffusion-transformer architectures to jointly model atom types and molecular geometry without relying on a fixed autoregressive atom-generation order \citep{hoogeboom2022equivariant,zheng2024equivariant,irwin2025semlaflow,FlowMol3,joshi2025all}. Methods for 3D molecule generation, optimization, and property-guided design include PropMolFlow \citep{PropMolFlow}, JODO \citep{JODO}, GCDM \citep{GCDM}, GeoLDM \citep{GeoLDM}, EquiFM \citep{EquiFM}, and EEGSDE \citep{EEGSDE}.

In parallel, generative models have been developed for regulatory DNA and genome-scale sequence design, including conditional regulatory-sequence diffusion models such as DNA-Diffusion \citep{dasilva2026designing} and D3 \citep{sarkar2026designing}, promoter-focused diffusion models such as multinomial diffusion for promoter design \citep{du2024synthetic}, and genome-scale autoregressive foundation models such as Evo \citep{nguyen2024sequence} and Evo 2 \citep{brixi2026genome}. However, these approaches differ in how controllability is achieved: some models are trained on paired data samples, whereas genome-scale foundation models are often steered by inference-time search. Dirichlet Flow Matching \citep{stark2024dirichlet} develops flow matching on the simplex for categorical sequence generation and enables both classifier and classifier-free guidance. While this provides an important route to controllable DNA generation, our approach differs in that steering is formulated through posterior samples of the clean object under a fixed base generator, allowing arbitrary downstream rewards to be changed at inference-time without retraining the generator or learning a new conditional model.

\paragraph{Recent guidance and flow-map methods.}
GILC derives gradient-informed logit corrections from a denoiser-based variational approximation \citep{dou2026gilc}. In its molecular setup, guidance acts on atom types within a generator that also produces coordinates. Our molecular reward can depend jointly on coordinates and atom types, using stochastic joint posterior look-aheads. GILC requires no posterior-distillation training. For $C_v$, gap, HOMO, and LUMO, GILC-PG reports MAEs of $1.53$, $783$, $374$, and $875$ (Table~4 of \citealp{dou2026gilc}). Our all-endpoint MAEs are $0.445$, $494$, $246$, and $322$ on the same properties (Table~\ref{tab:full_property_comparison}). These are cross-generator comparisons. GILC-PG's remaining two entries are $0.808$ and $2.15$ in printed order. Their dipole and polarizability labels conflict with the ordering of the cited reference bounds. Riemannian MeanFlow learns deterministic manifold flow maps \citep{woo2026riemannian}; our endpoint-flow-map control tests the associated deterministic look-ahead rule on the same DNA generator, while dMFM estimates a reward-weighted posterior expectation.

\paragraph{Inference-time guidance for biological sequences.}
Existing inference-time methods include classifier or reward guidance, diffusion posterior sampling, flow-map trajectory tilting, Feynman--Kac steering, best-of-\(N\) sampling, beam search, and Monte Carlo tree search \citep{ho2022classifier,chung2024diffusionposteriorsamplinggeneral,lin2025tfg,TestTimeScaling,Hartman2025FeynmanKacSteering,didi2026binder}. Recent biological applications include beam-search-guided DNA generation with Evo 2 and inference-time search for protein binder design \citep{brixi2026genome,didi2026binder}. These methods typically use particle weights given by rewards estimated by rolling out to the endpoint, denoiser approximations, or task-specific search procedures. In contrast, MFM-based steering estimates the terminal value gradient from posterior samples of the clean object, giving a gradient-informed steering mechanism that keeps the base generator fixed and can be applied across continuous, discrete, and mixed discrete--continuous modalities.

\section{Additional DNA Evaluation}
\label{app:dna-diversity}

\subsection{Cyclizability, diversity, and sequence-model scores}

We evaluated whether C0-steered yeast DNA dMFM samples preserve raw sequence diversity relative to held-out real yeast sequences. The reference data consist of length-$50$ yeast middle-window DNA sequences over $\{A,C,G,T\}$ from \citep{basu2021measuring}. Samples from the parent-disjoint L = 50 dMFM trained on the 230 a-parents, novelty and nearest-neighbour distances are measured against the 58 held-out test parents. Tables~\ref{tab:yeast_real_diversity_baselines}--\ref{tab:yeast_evo2_plausibility} are all computed on the same 1{,}000 samples per target as Table~\ref{tab:dna-independent-oracle}. For each steering direction, we analyzed 1{,}000 unguided and 1{,}000 guided samples from the dMFM C0 runs.

For two sequences $x,y$ of length $L$, normalized Hamming distance was computed as
\[
h(x,y) = \frac{1}{L}\sum_i \mathbf{1}[x_i \neq y_i].
\]
We report exact uniqueness, exact novelty relative to the \texttt{a\_train} and held-out test parents, nearest-reference distance, nearest-generated distance, and mean pairwise generated distance. Real-data baselines were computed by drawing 1{,}000 windows without replacement from the full data and from the \texttt{a\_train}, \texttt{a\_val} and held-out \texttt{test} parent sets using analyzer seed $0$. The primary comparator is the held-out \texttt{test\_sample}. Evo2 was used as an external sequence-model plausibility check; Evo~2 7B was run in bf16 without FlashAttention or Transformer Engine, as in the original scoring runs, and since FlashAttention is exact attention this affects only floating-point reduction order. For a sequence $x=(x_1,\ldots,x_L)$, the forward mean log-probability was
\[
\mathrm{mean\_logprob}_{\mathrm{fwd}}(x)
=
\frac{1}{L-1}\sum_{i=2}^{L}
\log p(x_i \mid x_1,\ldots,x_{i-1}).
\]
The same score was computed on the reverse complement $\mathrm{rc}(x)$, and the reported score averages the forward and reverse-complement mean log-probabilities. Negative log-likelihood is reported as $-\mathrm{mean\_logprob}$, with nonparametric bootstrap confidence intervals over sequence-level NLL values using 2{,}000 resamples.

\begin{table}[h]
\centering
\caption{Real-data diversity baselines for 1{,}000-sequence samples, on the parent-disjoint splits: \texttt{a\_train} are the generator's training parents, \texttt{test} the 58 held-out test parents, and \texttt{full\_sample} draws from all 82{,}368 windows.}
\label{tab:yeast_real_diversity_baselines}
\begin{adjustbox}{max width=\textwidth}
\begin{tabular}{lrrrrr}
\toprule
Set & $n$ & Exact unique & Nearest generated & Pairwise generated & Pairwise median \\
\midrule
\texttt{full\_sample} & 1000 & 1.0000 & 0.5219 & 0.7377 & 0.7400 \\
\texttt{a\_train\_sample} & 1000 & 1.0000 & 0.5200 & 0.7361 & 0.7400 \\
\texttt{a\_val\_sample} & 1000 & 1.0000 & 0.5194 & 0.7385 & 0.7400 \\
\texttt{test\_sample} & 1000 & 1.0000 & 0.5219 & 0.7381 & 0.7400 \\
\bottomrule
\end{tabular}
\end{adjustbox}
\end{table}

\begin{table}[h]
\centering
\caption{Diversity statistics for generated C0-steered yeast dMFM samples, from the parent-disjoint $L=50$ model at the one-step, $N=32$ operating point --- the same 1{,}000 samples per target that Table~\ref{tab:dna-independent-oracle} and Table~\ref{tab:yeast_evo2_plausibility} report. \emph{Nearest train} and \emph{Novel train} are against the \texttt{a\_train} parents, \emph{test} against the 58 held-out test parents, and \emph{held-out} is the \texttt{test\_sample} baseline of Table~\ref{tab:yeast_real_diversity_baselines}. The two targets share one unguided set, so the two \texttt{unguided} rows are identical.}
\label{tab:yeast_generated_diversity}
\begin{adjustbox}{max width=\textwidth}
\begin{tabular}{rlrrrrrrrrrrr}
\toprule
Target & Set & $n$ & Guide score mean & Exact unique & Novel train & Novel test & Nearest train & Nearest test & Nearest gen. & Pairwise gen. & Pairwise / held-out & Nearest gen. / held-out \\
\midrule
-1.0000 & \texttt{guided} & 1000 & -1.0015 & 1.0000 & 1.0000 & 1.0000 & 0.4475 & 0.4740 & 0.4963 & 0.7314 & 0.9910 & 0.9508 \\
-1.0000 & \texttt{unguided} & 1000 & -0.1767 & 1.0000 & 1.0000 & 1.0000 & 0.4583 & 0.4817 & 0.5221 & 0.7374 & 0.9991 & 1.0003 \\
 1.0000 & \texttt{guided} & 1000 & 1.0004 & 1.0000 & 1.0000 & 1.0000 & 0.4582 & 0.4818 & 0.5095 & 0.7360 & 0.9971 & 0.9761 \\
 1.0000 & \texttt{unguided} & 1000 & -0.1767 & 1.0000 & 1.0000 & 1.0000 & 0.4583 & 0.4817 & 0.5221 & 0.7374 & 0.9991 & 1.0003 \\
\bottomrule
\end{tabular}
\end{adjustbox}
\end{table}

All generated samples are exact-unique and exact-novel relative to both \texttt{a\_train} and the held-out test parents. However, exact novelty alone is a weak diversity criterion, so the main comparison is against the held-out \texttt{test\_sample} pairwise and nearest-neighbor baselines. The \texttt{target\_c0 = +1} guided set preserves held-out-level global diversity: its mean pairwise Hamming fraction is $0.7360$, nearly identical to the held-out baseline of $0.7381$ and corresponding to $0.9971\times$ the held-out value. Its nearest-generated distance is lower than held-out, $0.5095$ versus $0.5219$, indicating mild local clustering, but the global pairwise diversity remains effectively held-out-level. The \texttt{target\_c0 = -1} guided set clusters slightly more, with pairwise diversity $0.7314$ or $0.9910\times$ the held-out baseline and nearest-generated distance $0.4963$ or $0.9508\times$ the held-out baseline. Both guided sets therefore sit below the held-out baseline on the nearest-neighbour statistic and the negative target sits further below, but the gap is small: a $0.9\%$ deficit in pairwise diversity and a $4.9\%$ deficit in nearest-generated distance. Both deficits are within five percentage points of the held-out baseline, so neither guided set is strongly clustered.

\begin{table}[h]
\centering
\caption{Evo2 sequence-model plausibility for generated and reference yeast sequences, on the parent-disjoint $L=50$ dMFM at the one-step, $N=32$ operating point ($n=1000$ per set). Reference rows are 1{,}000-window draws from the training, validation and held-out test parents and from all windows; $\Delta$ is against \texttt{split\_test\_sample}.}
\label{tab:yeast_evo2_plausibility}
\begin{adjustbox}{max width=\textwidth}
\begin{tabular}{lllrrlrrr}
\toprule
Source & Set & Target & $n$ & Bases & Orientation & Evo2 NLL mean [95\% CI] & Perplexity & $\Delta$ held-out \\
\midrule
\texttt{generated} & \texttt{guided} & -1.0000 & 1000 & 49 & \texttt{forward\_rc\_mean} & 1.3344 [1.3304, 1.3380] & 3.7976 & -0.0068 \\
\texttt{generated} & \texttt{unguided} & -1.0000 & 1000 & 49 & \texttt{forward\_rc\_mean} & 1.3653 [1.3622, 1.3683] & 3.9168 & +0.0241 \\
\texttt{generated} & \texttt{guided} & 1.0000 & 1000 & 49 & \texttt{forward\_rc\_mean} & 1.3661 [1.3632, 1.3685] & 3.9199 & +0.0249 \\
\texttt{generated} & \texttt{unguided} & 1.0000 & 1000 & 49 & \texttt{forward\_rc\_mean} & 1.3653 [1.3622, 1.3683] & 3.9168 & +0.0241 \\
\texttt{reference} & \texttt{split\_test\_sample} & -- & 1000 & 49 & \texttt{forward\_rc\_mean} & 1.3412 [1.3362, 1.3459] & 3.8237 & +0.0000 \\
\texttt{reference} & \texttt{split\_train\_sample} & -- & 1000 & 49 & \texttt{forward\_rc\_mean} & 1.3447 [1.3395, 1.3494] & 3.8370 & +0.0035 \\
\texttt{reference} & \texttt{split\_val\_sample} & -- & 1000 & 49 & \texttt{forward\_rc\_mean} & 1.3411 [1.3357, 1.3465] & 3.8231 & -0.0001 \\
\texttt{reference} & \texttt{full\_sample} & -- & 1000 & 49 & \texttt{forward\_rc\_mean} & 1.3484 [1.3442, 1.3524] & 3.8511 & +0.0071 \\
\bottomrule
\end{tabular}
\end{adjustbox}
\end{table}

The scale to read these differences against is the spread among the real splits themselves,
which is $0.0071$ nats: \texttt{full\_sample} $1.3484$, \texttt{split\_train\_sample} $1.3447$ and
\texttt{split\_val\_sample} $1.3411$, against held-out $1.3412$. Every generated set lies within
$0.025$ nats of held-out real, one to three and a half times that spread, so none is implausible
under Evo~2. Guidance moves the two targets in opposite directions by a small amount: steering to
\texttt{target\_c0 = -1} lowers NLL from the unguided $1.3653$ to $1.3344$, marginally below
held-out ($\Delta = -0.0068$, bootstrap intervals just overlapping), while steering to $+1$ leaves
it at the unguided value ($1.3661$ against $1.3653$, $\Delta = +0.0249$, intervals disjoint from
held-out). Neither difference is large enough to support a direction-specific plausibility claim.
The conclusion Evo~2 supports is therefore the weaker one: guided and unguided sets alike remain
exact-novel and Evo~2-plausible at close to held-out level, and the diversity question is settled
by the Hamming statistics of Table~\ref{tab:yeast_generated_diversity} rather than by Evo~2.

\section{Theoretical Background and Proofs}
\label{app:proofs}

\subsection{Flow Matching}
The central problem of molecular generative models is to sample the molecule distribution $X_1\sim p_1(x_1)$. In our molecular experiments, $p_1(x_1)$ is a joint distribution over heavy-atom identities and 3D coordinates. For DNA, $p_1(x_1)$ is a joint categorical distribution over four nucleotide bases $\{A,C,G,T\}$ across the sequence. Each nucleotide is represented by a vertex of $\Delta^3\subset\mathbb R^4$, so a length-$L$ sequence lies in $\mathcal V^L$. A perfectly trained base velocity field $b_t(x_t)$ should transport Gaussian noise to this discrete endpoint support in the terminal limit.

Let $X_t$ be a noised state at time $t$ for $t$ between 0 and 1. A common choice is the linear interpolant
\begin{equation}
 \label{interpolant}
 X_t=(1-t)\, X_0+t\, X_1,
\end{equation}
where $X_0\sim \mathcal N (0,\,\mathbb I)$ is Gaussian noise at time 0. We denote the distribution of $X_t$ as $p_t(x_t)$. An ODE with the same one-time marginals as the interpolant is
\begin{equation}
 \label{ode}
 d X_t=b_t(X_t)\, dt,
\end{equation}
where $b_t(X_t)$ is a trained velocity field. The ODE sampler \eqref{ode} is a special case $\sigma_t=0$ in the SDE sampler
\begin{equation}
 \label{sde}
 dX_t=(b_t(X_t)+\frac{\sigma_t^2}{2}\nabla\log p_t(X_t))\, dt+\sigma_t \, dB_t.
\end{equation}
Here $\sigma_t$ is an arbitrary noise schedule and $B_t$ is the standard Brownian motion. The score $\nabla\log p_t(x_t)$ is related to analytically to the trained velocity field via
\begin{equation}
 \label{score and velocity}
 \nabla \log p_t(x_t)=\frac{t\, b_t(x_t)-x_t}{1-t}.
\end{equation} We notice that practical molecular generators have been using the ODE path \eqref{ode} for efficiency and numerical stability.

\subsection{Discrete Meta Flow Maps (dMFM)}
\label{app:dMFM}
\begin{theorembox}
\begin{proposition}[\bf{Diagonal Meta Denoiser}]
 For linear interpolant \eqref{interpolant}, the meta denoiser satisfies
 \begin{equation}
 \mathbf \Psi_{s,s}(\bar x_s\,;\, t, x_t)=\psi_{t^*}(S(\bar x_s,x_t)),
 \end{equation}
 where $\psi$ is the denoiser of the base discrete flow matching model. The base denoiser is evaluated at $t^*$ which is the GLASS reparameterization of $t$ and $s$. $S(\bar{x}_s, x_t)$ is the GLASS sufficient statistics.
\end{proposition}
\end{theorembox}
\begin{proof}
For the linear interpolant
\begin{equation}
 X_t=(1-t)X_0+tX_1,
\end{equation}
the base discrete flow matching velocity and denoiser satisfy
\begin{equation}
 b_t(x)=\frac{\psi_t(x)-x}{1-t}.
\end{equation}
In the notation of \citep{GLASSFlows}, the inner conditional flow path has
\begin{equation}
 \bar \alpha_s=s,\qquad \bar \sigma_s=1-s,\qquad \bar \gamma=0,
\end{equation}
from which we can compute the GLASS weights as:
\begin{align*}
 w_1(s)
 &= \frac{\partial_s\bar\sigma_s}{\bar\sigma_s}
 = -\frac{1}{1-s}, \\
 w_2(s)
 &= \partial_s\bar\alpha_s-\bar\alpha_s w_1(s)
 = 1+\frac{s}{1-s}
 = \frac{1}{1-s}, \\
 w_3(s)
 &= -\bar\gamma w_1(s)=0.
\end{align*}
By \citep{GLASSFlows}, the GLASS denoiser is related to the denoiser of the base flow with sufficient statistics $S(\bar x_s,x_t)$ as
\begin{equation}
 D_{\mu(s),\Sigma(s)}(x_t,\bar x_s)
 =
 \psi_{t^\ast}(S(\bar x_s,x_t)),
\end{equation}
as the GLASS velocity is therefore
\begin{align}
 \bar b_s(\bar x_s;t,x_t)
 &=
 w_1(s)\bar x_s
 +w_2(s)\psi_{t^\ast}(S(\bar x_s,x_t))
 +w_3(s)x_t \nonumber \\
 &=
 -\frac{1}{1-s}\bar x_s
 +\frac{1}{1-s}\psi_{t^\ast}(S(\bar x_s,x_t)) \nonumber \\
 &=
 \frac{\psi_{t^\ast}(S(\bar x_s,x_t))-\bar x_s}{1-s}.
\end{align}
The base discrete flow denoiser evaluated at time $t^*$is related to the GLASS velocity as
\begin{equation}
 \psi_{t^\ast}(S(\bar x_s,x_t))
 =
 (1-s)\bar b_s(\bar x_s;t,x_t)+\bar x_s.
 \label{eqn:base denoiser}
\end{equation}

Now we identify \(\bar b_s\) with the diagonal meta velocity
\(\mathbf v_{s,s}\). By the definition of the discrete meta flow map in equation \eqref{eq:dMFM defn},
\(\mathbf X_{s,u}(\bar x_s;t,x_t)\) is the solution operator of the inner ODE equation \eqref{eq:inner flow}.
Hence, for fixed \((t,x_t)\) and initial condition \(\bar x_s\),
\begin{equation}
 \left.
 \frac{d}{du}\mathbf X_{s,u}(\bar x_s;t,x_t)
 \right|_{u=s}
 =
 \bar b_s(\bar x_s;t,x_t).
 \label{eqn:inner ode}
\end{equation}
On the other hand, the discrete meta flow map is parametrized with the meta-denoiser as,
\begin{equation}
 \mathbf X_{s,u}(\bar x_s;t,x_t)
 =
 \frac{1-u}{1-s}\bar x_s
 +
 \frac{u-s}{1-s}
 \mathbf\Psi_{s,u}(\bar x_s;t,x_t).
 \label{eqn:param of dmfm}
\end{equation}
Differentiating equation \eqref{eqn:param of dmfm} with respect to \(u\) gives
\begin{align}
 \frac{d}{du}\mathbf X_{s,u}(\bar x_s;t,x_t)
 &=
 -\frac{1}{1-s}\bar x_s
 +\frac{1}{1-s}\mathbf\Psi_{s,u}(\bar x_s;t,x_t)
 +\frac{u-s}{1-s}
 \partial_u\mathbf\Psi_{s,u}(\bar x_s;t,x_t).
\end{align}
On the diagonal of meta flow map times \(u=s\), the last term vanishes, and we have
\begin{equation}
 \left.
 \frac{d}{du}\mathbf X_{s,u}(\bar x_s;t,x_t)
 \right|_{u=s}
 =
 \frac{\mathbf\Psi_{s,s}(\bar x_s;t,x_t)-\bar x_s}{1-s}.
\end{equation}
By the definition of the meta velocity and equation \eqref{eqn:inner ode}, we have
\begin{equation}
 \mathbf v_{s,s}(\bar x_s;t,x_t)
 =
 \frac{\mathbf\Psi_{s,s}(\bar x_s;t,x_t)-\bar x_s}{1-s}=
 \bar b_s(\bar x_s;t,x_t).
 \label{eqn:form of diagonal meta velocity}
\end{equation}
Combining equation \eqref{eqn:form of diagonal meta velocity} with \eqref{eqn:base denoiser}, we obtain
\begin{equation}
 \mathbf\Psi_{s,s}(\bar x_s;t,x_t)
 =
 (1-s)\mathbf v_{s,s}(\bar x_s;t,x_t)+\bar x_s
 =
 (1-s)\bar b_s(\bar x_s;t,x_t)+\bar x_s
 =
 \psi_{t^\ast}(S(\bar x_s,x_t)).
\end{equation}
\end{proof}
For the independent Gaussian noises in the outer and inner linear interpolants, the promised reparameterization is explicit. For $0\leq t,s<1$, let
\begin{equation}
 q=\frac{t^2}{(1-t)^2}+\frac{s^2}{(1-s)^2},\qquad
 t^*=\frac{\sqrt q}{1+\sqrt q},\qquad
 S(\bar x_s,x_t)=\frac{\frac{t}{(1-t)^2}x_t+\frac{s}{(1-s)^2}\bar x_s}
 {\sqrt q(1+\sqrt q)}.
 \label{eq:glass-explicit}
\end{equation}
Indeed, the two Gaussian likelihoods depend on the endpoint through precision $q$ and the numerator in $S$. The single observation at $t^*$ has the same likelihood in that endpoint, up to an endpoint-independent factor, so its posterior mean is the required conditional denoiser. At $s=t=0$, the conditional denoiser is the unconditional mean, so no value of $S$ is needed. The argument also applies to endpoints supported on simplex vertices and to jointly modeled modalities with a common schedule.

dMFM is the solution operator of an ODE in equation \eqref{eq:dMFM defn} imposes further constraints on $\mathbf{X}_{s,u}$ and the meta denoiser $\mathbf{\Psi}_{s,u}(\bar x_s\,;\,t,x_t)$. One such constraint is $\m X_{s,u}$ obeying the Euler's Equation:
\begin{equation}\label{eq:euler}
 \partial_s\m X_{s,u}(\bar{x}_s;t,x_t)+\m v_{s,s}(\bar{x}_s;t,x_t)\cdot\nabla\m X_{s,u}(\bar{x}_s;t,x_t)=0.
\end{equation}
Expressing \ref{eq:euler} in terms of the meta denoiser $\m\Psi$ similar to \citep{DFM}, we have:
\begin{equation}
\hspace*{-0.25cm}
\boldsymbol{\Psi}_{s,w}(\bar{x}_s;t,x_t)
=
\boldsymbol{\Psi}_{s,s}(\bar{x}_s;t,x_t)
-\gamma_{w,s}\!\left(
\partial_s\boldsymbol{\Psi}_{s,w}(\bar{x}_s;t,x_t)
+J_x\boldsymbol{\Psi}_{s,w}(\bar{x}_s;t,x_t)\bar b_s(\bar{x}_s;t,x_t)
\right).
\label{eq:denoiser euler}
\end{equation}
Here $\gamma_{w,s}=\frac{(s-w)(1-s)}{1-w}$ and $J_x$ is the Jacobian acting on $\m \Psi$. The right side of constraint \eqref{eq:denoiser euler} is an identity for the exact denoiser, but need not be a probability vector for a neural approximation. A simplex-valued \textit{Eulerian Self Distillation Target} $\m T^{\mathrm{ESD}}_{s,w}$ is therefore required in the cross-entropy loss below; a logit-space construction is given below.
\begin{equation}
 \label{eq:esd loss}
 \mathcal{L}_{\mathrm{ESD}}(\mathbf{\hat \Psi})=\mathbb E\left[\ce\left(\sg(\mathbf T^{\mathrm{ESD}}_{s,w}(\hat{\m \Psi})(\bar x_s\,;\, t,x_t))\bigg|\bigg|\hat{\m \Psi}_{s,w}(\bar x_s\,;\, t,x_t)\right)\right].
\end{equation}
Constraint \eqref{eq:denoiser euler} has two equivalent exact-flow formulations, discussed below. These identities do not imply identical optimization behavior for finite neural networks. The Progressive Self Distillation Loss $\mathcal{L}_{\mathrm{PSD}}$ and Lagrangian Self Distillation Loss $\mathcal{L}_{\mathrm{LSD}}$ are defined next. One such constraint comes from the semi-group property of $\m X_{s,u}$. We require applying one dMFM from time $s$ to $w$ is equivalent to iterative applications of dMFM from time $s$ to $u$ and then from $u$ to $w$ for $s\leq u\leq w$, i.e.
\begin{equation}
 \label{eq:consistency}
 \mathbf{X}_{s,w}(\bar x_s\,;\, t,x_t)=\mathbf{X}_{u,w}(\mathbf{X}_{s,u}(\bar x_s\,;\, t,x_t);\, t,x_t)
\end{equation}
Converting equation \eqref{eq:consistency} from meta flow map $\mathbf{X}_{s,u}$ to denoiser $\mathbf{\Psi}_{s,u}$ we get:
\begin{equation}
 \label{eq:consistency denoiser}
 \mathbf{\Psi}_{s,w}(\bar x_s\,;\,t,x_t)=\alpha_{s,u,w}\mathbf{\Psi}_{s,u}(\bar x_s\,;\,t,x_t)+\beta_{s,u,w}\mathbf{\Psi}_{u,w}(\mathbf{X}_{s,u}(\bar x_s\,;\, t,x_t)\,;\, t,x_t)
\end{equation}
Here
\[
\alpha_{s,u,w}=\frac{(u-s)(1-w)}{(w-s)(1-u)},\qquad
\beta_{s,u,w}=\frac{(w-u)(1-s)}{(w-s)(1-u)},
\]
for $s<u<w<1$, with boundary values given by limits. These weights are nonnegative and sum to one. We call the right side of equation \eqref{eq:consistency denoiser} the \textit{Progressive Self Distillation Target} $\mathbf{T}^{\mathrm{PSD}}_{s,u,w}(\mathbf\Psi)(\bar x_s\,;\, t,x_t)$. The neural network $\mathbf{\hat {\Psi}}_{s,w}$ is trained to match the target $\m T^{\mathrm{PSD}}_{s,u,w}(\hat{\m \Psi})$ for any $s\leq u\leq w$ according to the loss \eqref{eq:consistency denoiser}
\begin{equation}
 \label{eq:psd loss}
 \mathcal{L}_{\mathrm{PSD}}(\mathbf{\hat \Psi})=\mathbb E\left[\ce\left(\sg(\mathbf T^{\mathrm{PSD}}_{s,u,w}(\hat{\m \Psi})(\bar x_s\,;\, t,x_t))\bigg|\bigg|\hat{\m \Psi}_{s,w}(\bar x_s\,;\, t,x_t)\right)\right]
\end{equation}
The above loss is defined as the \textit{Progressive Self Distillation Loss (PSD)}. There is another constraint, equivalent to constraint \eqref{eq:consistency denoiser}. Similar to \citep{DFM}, it is:
\begin{equation}
\hspace*{-0.25cm}
\boldsymbol{\Psi}_{s,w}(\bar{x}_s;t,x_t)
=
\boldsymbol{\Psi}_{w,w}\!\left(\mathbf{X}_{s,w}(\bar{x}_s;t,x_t);t,x_t\right)
-\gamma_{s,w}\,\partial_w\boldsymbol{\Psi}_{s,w}(\bar{x}_s;t,x_t),
\label{eq:denoiser lagrange}
\end{equation}

Here $\gamma_{s,w}=(w-s)(1-w)/(1-s)$. As for ESD, the raw right side need not remain on the simplex for a neural approximation. The cross-entropy loss therefore requires a simplex-valued \textit{Lagrangian Self Distillation Target} $\m T^{\mathrm{LSD}}_{s,w}(\m \Psi)(\bar{x}_s;t,x_t)$. At training time, constraint \eqref{eq:denoiser lagrange} is enforced via the cross-entropy
\begin{equation}
 \label{eq:lsd loss}
 \mathcal{L}_{\mathrm{LSD}}(\mathbf{\hat \Psi})=\mathbb E\left[\ce\left(\sg(\mathbf T^{\mathrm{LSD}}_{s,w}(\hat{\m \Psi})(\bar x_s\,;\, t,x_t))\bigg|\bigg|\hat{\m \Psi}_{s,w}(\bar x_s\,;\, t,x_t)\right)\right],
\end{equation}
which is defined as the \textit{Lagrangian Self Distillation Loss (LSD)}.

\paragraph{Simplex-valued consistency targets.}
For ESD, write $D_s=\partial_s+\bar b_s\cdot\nabla_x$, $\kappa_{s,w}=(1-w)/((w-s)(1-s))$, and
\[
\delta_{s,w}=D_s\hat{\m z}_{s,w}
-\langle\hat{\m\Psi}_{s,w},D_s\hat{\m z}_{s,w}\rangle\mathbf 1.
\]
When the logarithm has positive arguments, the corresponding logit-space target is
\[
\m T^{\mathrm{ESD}}_{s,w}
=\Softmax\!\left(\hat{\m z}_{s,s}
-\log(\mathbf 1-\kappa_{s,w}^{-1}\delta_{s,w})\right).
\]
For LSD, put $\eta_{s,w}=\partial_w\hat{\m z}_{s,w}-\langle\hat{\m\Psi}_{s,w},\partial_w\hat{\m z}_{s,w}\rangle\mathbf 1$. The analogous target is
\[
\m T^{\mathrm{LSD}}_{s,w}
=\Softmax\!\left(\hat{\m z}_{w,w}(\hat{\m X}_{s,w})
-\log(\mathbf 1+\gamma_{s,w}\eta_{s,w})\right).
\]
The fixed outer condition $(t,x_t)$ is suppressed in these expressions. These are formal logit-space targets. In practice, we use clipping and weighting of the separate loss terms in the training.

\subsection{Composite Rewards}

For composite rewards, the relevant independence is under the conditional endpoint law $p_{1|t}(\cdot\mid x_t)$. Conditional independence yields additivity of value functions, and hence of their gradients where the identity holds in a neighborhood. Gradient additivity alone does not imply independence.

\label{app:composite rewards}
\begin{theorembox}
\begin{proposition}[\bf{Composite Reward}]
 Fix $t$ and suppose the conditional joint moment-generating function of $(r_1(X_1),r_2(X_1))$ is finite in a neighborhood of the origin. At each $x_t$, these rewards are independent under $p_{1|t}(\cdot\mid x_t)$ if and only if
 \[
 V_t^{w_1r_1+w_2r_2}(x_t)=V_t^{w_1r_1}(x_t)+V_t^{w_2r_2}(x_t)
 \]
 for all weights in that neighborhood. If this identity holds on an open set of conditioning states and the value functions are differentiable there, their gradients add on that set.
\end{proposition}
\end{theorembox}
\textit{Remark:} Distinct predictors or physical properties do not establish conditional independence. Without it, apply the estimator to the combined reward. The finite-sample estimator \eqref{MFM-G} is generally biased; the estimator statement in the proof below is conditional on genuinely unbiased individual estimators being available.
\begin{proof}
Let \(t\) and \(x_t\) be fixed. Throughout the proof, all expectations are taken with
respect to the conditional law \(X_1\sim p_{1|t}(\cdot\mid x_t)\). Define
\[
 A := r_1(X_1), \qquad B := r_2(X_1).
\]
For any reward \(\rho\), we denote
\[
 V_t^\rho(x_t)
 :=
 \log \mathbb E\left[\exp(\rho(X_1))\mid X_t=x_t\right],
\]
and let the estimator
\(\widehat{\nabla V}^{\,\rho}_t(x_t)\) estimates
\(\nabla V_t^\rho(x_t)\). Suppose that \(A=r_1(X_1)\) and \(B=r_2(X_1)\) are independent random
variables under \(p_{1|t}(\cdot\mid x_t)\). By the moment-generating-function
factorization criterion for independence, or equivalently by the uniqueness
theorem for moment generating functions, independence of $A$ and $B$ implies that for all
\(a,b\) in a neighborhood of the origin,
\[
 \mathbb E\left[e^{aA+bB}\right]
 =
 \mathbb E\left[e^{aA}\right]\,
 \mathbb E\left[e^{bB}\right].
\]
For weights \(a=w_1\) and \(b=w_2\) in this neighborhood, we obtain
\begin{align}
 V_t^{\,w_1r_1+w_2r_2}(x_t)
 &=
 \log
 \mathbb E\left[
 \exp\left(w_1r_1(X_1)+w_2r_2(X_1)\right)
 \right] \nonumber\\
 &=
 \log
 \left(
 \mathbb E\left[e^{w_1r_1(X_1)}\right]\,
 \mathbb E\left[e^{w_2r_2(X_1)}\right]
 \right)\nonumber \\
 &=
 \log \mathbb E\left[e^{w_1r_1(X_1)}\right]
 +
 \log \mathbb E\left[e^{w_2r_2(X_1)}\right]\nonumber \\
 &=
 V_t^{\,w_1r_1}(x_t)+V_t^{\,w_2r_2}(x_t).
 \label{eqn:split V}
\end{align}

If this identity holds on an open set of \(x_t\) and the value functions are differentiable, it gives:
\[
 \nabla V_t^{\,w_1r_1+w_2r_2}(x_t)
 =
 \nabla V_t^{\,w_1r_1}(x_t)
 +
 \nabla V_t^{\,w_2r_2}(x_t).
\]
If the individual estimators are unbiased, linearity of expectation gives
\[
\begin{aligned}
 \mathbb E_{\mathrm{MC}}\left[
 \widehat{\nabla V}^{\,w_1r_1}_t(x_t)
 +
 \widehat{\nabla V}^{\,w_2r_2}_t(x_t)
 \right]
 &=
 \nabla V_t^{\,w_1r_1}(x_t)
 +
 \nabla V_t^{\,w_2r_2}(x_t) \\
 &=
 \nabla V_t^{\,w_1r_1+w_2r_2}(x_t).
\end{aligned}
\]
Hence the sum $\widehat{\nabla V}^{\,w_1r_1}_t(x_t)+\widehat{\nabla V}^{\,w_2r_2}_t(x_t)$ is an unbiased estimator of
\(\nabla V_t^{\,w_1r_1+w_2r_2}(x_t)\).

Conversely, suppose that for all weights \(w_1,w_2\) in a neighborhood of the origin, the composite value
function factorizes as
\[
 V_t^{\,w_1r_1+w_2r_2}(x_t)
 =
 V_t^{\,w_1r_1}(x_t)
 +
 V_t^{\,w_2r_2}(x_t).
\]
Exponentiating both sides, we have
\[
 \mathbb E\left[
 \exp\left(w_1r_1(X_1)+w_2r_2(X_1)\right)
 \right]
 =
 \mathbb E\left[e^{w_1r_1(X_1)}\right]\,
 \mathbb E\left[e^{w_2r_2(X_1)}\right].
\]
In term of moment generating functions, the above equations says
\begin{equation}
 M_{A,B}(w_1,w_2)=M_A(w_1)M_B(w_2),
 \label{eqn:factor M}
\end{equation}
where \(M_{A,B}\) is the joint moment generating function of \((A,B)\) and
\(M_A,M_B\) are the marginal moment generating functions. By the
moment-generating-function factorization criterion for independence, equation \eqref{eqn:factor M}
implies that \(A\) and \(B\) are independent. Equivalently,
\(r_1(X_1)\) and \(r_2(X_1)\) are independent random variables under
\(p_{1|t}(\cdot\mid x_t)\).
\end{proof}

\if false
\subsection{Multimodal Meta Flow Maps (multiMFM)}
\label{app:multimodal mfm}
We now show that steering with system of SDEs \eqref{eq:multimodal steer} yields samples the tilted posterior $p_1(y_1,a_1)$.
\begin{theorembox}
\begin{proposition}
In multimodal flow matching, if the base velocity field $b_t^y(Y_t, A_t)$ and $b_t^a(Y_t,A_t)$ jointly sample the distribution $p_1(y_1,a_1)$, then the coupled SDE
\begin{equation}
\label{eq:multimodal-steer-restated}
\begin{cases}
 \ dY_t=(b^y_t(Y_t,A_t)+\frac{\sigma_{, t}^2}{2}\,\partial_y\log p_t(Y_t,A_t)+\sigma_{y,t}^2\,\partial_y V_t(Y_t, A_t))\, dt+\sigma_{y,t}\,dB_t\\
 \ dA_t=(b^a_t(Y_t,A_t)+\frac{\sigma_{a,t}^2}{2}\partial_a\log p_t(Y_t,A_t)+\sigma_{a,t}^2\,\partial_a V_t(Y_t, A_t))\, dt+\sigma_{a,t}\,dB_t,
\end{cases}
\end{equation}
samples the tilted distribution $p_1(y_1, a_1)e^{r(y_1,a_1)}$ where the value function is
\begin{equation}
 \label{eq:multimodal value function}
 V_t(y_t,a_t)=\log\mathbb E(e^{r(Y_1,A_1)}|Y_t=y_t,A_t=a_t)
\end{equation}
\end{proposition}
\end{theorembox}
\begin{proof}

\end{proof}
\fi

\newpage

\section{Algorithms}
\label{app:algorithms}

\begin{algorithm}[H] %
 \caption{dMFM Training}
 \label{alg:dmfm-training}
 \begin{algorithmic}[1]
 \REQUIRE Initial parameters $\theta$ of $\hat{\m z}$; base discrete flow matching denoiser $\psi$
 \WHILE{not converged}
 \STATE Sample $x_0\sim p_0$, $x_1\sim p_1$, $\epsilon\sim\mathcal{N}(0,\mathbb I_d)$; sample $t,s,u \sim\text{Unif}[0,1]$
 \STATE Arrange $s<u$
 \STATE $x_t=(1-t)x_0+tx_1$; $\bar x_s=(1-s)\epsilon+s\,x_1$
 \STATE \# Monte Carlo estimate of losses
 \STATE Compute GLASS time $t^*(t,s)$ and sufficient statistic $S(\bar x_s,x_t)$
 \STATE Compute GLASS denoiser $\psi_{t^*}(S(\bar x_s,x_t))$
 \STATE $\mathcal{L}_{\mathrm{diag}}\leftarrow-\psi_{t^*}(S(\bar x_s, x_t))\log \bigg(\Softmax(\hat{\m z}_{s,s}(\bar x_s\,;\,t, x_t))\bigg)$
 \STATE Compute ESD Loss $\mathcal{L}_{\mathrm{ESD}}$
 \STATE $\mathcal{L}_{\mathrm{dMFM}}\leftarrow\mathcal{L}_{\mathrm{diag}}+\mathcal{L}_{\mathrm{ESD}}$
 \STATE Compute $\nabla_{\theta}\mathcal{L}_{\mathrm{dMFM}}$
 \STATE minimize $\mathcal L_{\mathrm{dMFM}}$ by gradient descent
 \ENDWHILE
 \RETURN $\theta$
 \end{algorithmic}
\end{algorithm}

\begin{algorithm}[H] %
 \caption{Multimodal MFM (multiMFM) Steering}
 \label{alg:mfm steering}
 \begin{algorithmic}[1]
 \REQUIRE Continuous MFM $\Phi^c$; discrete dMFM $\m X^d$; multimodal MFM $\m X=(\Phi^c,\,\m X^d)$; base velocity field $b^y_t$ and $b^a_t$ for continuous modality $y$ and discrete modality $a$; differentiable reward $r(y, a)$; times $0=t_0<t_1<\cdots<t_T=1$; dimension $d_c$ of $y$; token size $M$; number of MFM lookaheads $N$; guidance strength $\gamma$
 \STATE Initialize $y_0, a_0\sim p_0$
 \FOR{$k=0,...,T-1$}
 \STATE $dt\leftarrow t_{k+1}-t_k$
 \STATE Sample iid $\epsilon_i^y\sim\mathcal{N}(0,\mathbb I_{d_c})$ and $\epsilon^a_i\sim\mathcal{N}(0,\mathbb I_{M})$ for $i=1,...,N$
 \STATE $(y_{1,i},\,a_{1,i})\leftarrow\m X_{0,1}(\epsilon^y_i,\,\epsilon^a_i\,;\,t_k,y_{t_k},a_{t_k})$
 \STATE Compute $\widehat{\partial_y V}\vphantom{\widehat{\nabla V}}^r_{t_k}(y_{t_k},a_{t_k})$ and $\widehat{\partial_a V}\vphantom{\widehat{\nabla V}}^r_{t_k}(y_{t_k},a_{t_k})$ with equation \eqref{MFM-G}
 \STATE With $x_t=(y_t,a_t)$, set $x_{t_{k+1}}\leftarrow x_{t_k}+dt\,\bigl[b_{t_k}(x_{t_k})+\gamma\,\widehat{\nabla V}^{\,r}_{t_k}(x_{t_k})\bigr]$ as in Eq.~\eqref{eq:practical steer}
 \ENDFOR
 \RETURN ($y_1, a_1$)
 \end{algorithmic}
\end{algorithm}

The property regressor $\mathcal R$ supplies guidance during sampling. We use the evaluation oracle to select QM9 hyperparameters and to report final errors. The sampler takes $\gamma$ as an input and advances with \eqref{eq:practical steer}.

For multiMFM-SS with the steer-search trick, the sampler keeps a candidate set. In the QM9 runs
reported here, the candidates are the \emph{base model's endpoint predictions} $D_{t_k}(x_k)$
recorded at every outer step from $t_{\min}$ onward, together with the final integration endpoint
--- not the individual posterior look-aheads that enter the guidance estimate. At the end the
sampler converts the candidates, scores them with the guide, and returns the PB-valid one with the
lowest guide error, falling back to the endpoint if none passes.
\begin{algorithm}[H]
\caption{QM9 steer-search from base-model endpoint predictions}
\label{alg:mol mfm steer search}
\begin{algorithmic}[1]
\REQUIRE Inputs to Algorithm~\ref{alg:mfm steering}; earliest selection time $t_{\min}$; base endpoint predictor $D_t$; guide regressor $\mathcal R$; target $y^\star$; PB checker $\pi$
\STATE Initialize candidate set $\mathcal C\leftarrow\emptyset$
\FOR{each step of the guided trajectory in Algorithm~\ref{alg:mfm steering}}
\IF{$t_k\ge t_{\min}$}
\STATE Append $D_{t_k}(x_k)$ to $\mathcal C$
\ENDIF
\STATE Advance the guided state using the posterior-based value gradient
\ENDFOR
\STATE Append final endpoint $x_T$ to $\mathcal C$
\STATE Convert candidates and compute guide errors $e(c)=|\mathcal R(c)-y^\star|$ and PB validity $\pi(c)$
\IF{any candidate passes PB}
\RETURN $\arg\min_{c\in\mathcal C:\pi(c)=1}e(c)$
\ELSE
\RETURN $x_T$
\ENDIF
\end{algorithmic}
\end{algorithm}
On each stored step, the base generator supplies the same network output for $D_{t_k}(x_k)$ and the ordinary update at $(x_k,t_k)$. Caching that output suffices for both operations. The Table~\ref{tab:full_property_comparison} implementation called the base generator a second time on 12--64 steps per trajectory, depending on the property, and used the same posterior draws as the endpoint arm. Candidate storage, guide scoring, molecular conversion, and PB checks also incur cost.

\section{Architectures}

\subsection{dMFM} \label{dMFM_archi}

The student model is a 1D DiT-based conditional denoiser that operates on
sequence inputs \(x \in \mathbb{R}^{B \times L \times K}\) and produces a
conditional mean estimate
\[
\Psi_{s,t}(x; t_{\mathrm{cond}}, x_{\mathrm{cond}}).
\]
Rather than directly predicting velocity, the model induces a flow via
\[
v_{s,t}(x) = \frac{\Psi_{s,t}(x) - x}{1 - s}.
\]

The architecture follows a standard DiT design with \(N=4\) transformer blocks.
Each block consists of AdaLN-modulated self-attention and MLP layers with
residual gating. Rotary positional embeddings are applied along the sequence
dimension.

The model conditions on three scalars \((s,t,t_{\mathrm{cond}})\) via learned
timestep embeddings. Two conditioning streams are used:
the first half of the network uses
\[
c_{\mathrm{first}} = \mathrm{SiLU}(e_s(s) + e_t(t) + e_{\mathrm{cond}}(t_{\mathrm{cond}})),
\]
while the second half and output layer use
\[
c_{\mathrm{second}} = \mathrm{SiLU}(e_s^{(2)}(s) + e_t^{(2)}(t) + e_{\mathrm{cond}}(t_{\mathrm{cond}})).
\]

Inputs lie in the ambient space over a \(K\)-token alphabet and are embedded via a linear
combination of learned embeddings \(E_x \in \mathbb{R}^{K \times d}\).
A separate embedding \(E_{x_{\mathrm{cond}}}\) is used for the conditional
observation.

The conditional input is gated by \(t_{\mathrm{cond}}\) through an AdaLN-style
modulation:
\[
\widetilde{x}_{\mathrm{cond}}
=
(1+\Gamma_{\mathrm{cond}})
\odot E_{x_{\mathrm{cond}}}(x_{\mathrm{cond}})
+
\Delta_{\mathrm{cond}},
\]
with \(\Delta_{\mathrm{cond}}, \Gamma_{\mathrm{cond}}\) produced from
\(e_{\mathrm{cond}}(t_{\mathrm{cond}})\).
The final token input is
\[
x_{\mathrm{tok}} = E_x(x) + \widetilde{x}_{\mathrm{cond}}.
\]
For the conditional branch to vanish exactly at \(t_{\mathrm{cond}}=0\), the gate must explicitly enforce that boundary condition; the displayed affine modulation alone does not guarantee it.

Each transformer block applies AdaLN-modulated attention and MLP updates:
\[
h \leftarrow h + g_{\mathrm{msa}} \odot \mathrm{MSA}(\cdot),
\qquad
h \leftarrow h + g_{\mathrm{mlp}} \odot \mathrm{MLP}(\cdot),
\]
where modulation parameters are affine functions of the conditioning vector. We trained the dMFM for 10 hours on one 80GB NVIDIA H100 GPU.

\begin{table}[h]
\centering
\small
\caption{Hyperparameters for DNA dMFM.}
\label{tab:hyperparameters_microft}
\begin{tabular}{ll}
\toprule
\textbf{Hyperparameter} & \textbf{Value} \\
\midrule

\multicolumn{2}{l}{\emph{Data / state}} \\
Sequence length $L$ & $50$ \\
Alphabet size $K$ & $4$ \\
Gap range & $[0.75, 1.0]$ \\

\midrule
\multicolumn{2}{l}{\emph{Architecture}} \\
Hidden dimension $d$ & $192$ \\
Transformer blocks & $4$ \\
Attention heads & $6$ \\
Head dimension & $32$ \\
MLP expansion ratio & $4.0$ \\
Conditioning dimension & $192$ \\
Attention softcap & $50.0$ \\

\midrule
\multicolumn{2}{l}{\emph{Parameters}} \\
Total parameters & $3{,}420{,}484$ \\
DiT backbone & $2{,}912{,}836$ \\
Embeddings & $1{,}536$ \\
$x_{\mathrm{cond}}$ gate & $74{,}112$ \\
Time embedders & $432{,}000$ \\

\midrule
\multicolumn{2}{l}{\emph{Training}} \\
GLASS NFE & $8$ \\

\midrule
\multicolumn{2}{l}{\emph{Loss / curriculum}} \\
Consistency loss $\mathcal{L}_{\mathrm{ESD}}$ & ESD loss \\
Diagonal weight & $1.0$ \\
Consistency weight & $1.0$ \\

\bottomrule
\end{tabular}
\end{table}

\begin{table}[h]\centering
\caption{DNA training per sequence length. All models are parent-disjoint
(generator and dMFM on the 230 \emph{a}-training parents, selected on the 29
\emph{a}-validation parents). Architecture is identical across lengths
($d{=}192$, 4 DiT blocks, 6 heads, FF$\times$4); only batch size varies.}
\label{tab:dna-per-length}
\begin{tabular}{lrrrr}
\toprule
 & $L{=}50$ & $L{=}100$ & $L{=}200$ & $L{=}400$ \\
\midrule
\multicolumn{5}{l}{\emph{Base generator (DFM/DiT)}} \\
Training steps & 200{,}000 & 200{,}000 & 200{,}000 & 200{,}000 \\
Batch size & 512 & 256 & 128 & 64 \\
Learning rate & \multicolumn{4}{c}{$5\times10^{-5}$} \\
\midrule
\multicolumn{5}{l}{\emph{dMFM student}} \\
Selected step & 49{,}000 & 39{,}000 & 45{,}000 & 45{,}750 \\
Batch size & 64 & 64 & 32 & 16 \\
Learning rate & \multicolumn{4}{c}{$1\times10^{-4}$} \\
\midrule
Windows per parent & 143 & 135 & 121 & 93 \\
\bottomrule
\end{tabular}
\end{table}

\begin{table}[h]\centering
\caption{Parent-disjoint split. Parents are split \emph{before} windows
are extracted, so every window count is an exact whole-parent multiple. The five
subsets are mutually parent-disjoint, verified at build time and again at training
time. No subsampling is applied to any training consumer.}
\label{tab:parent-split}
\begin{tabular}{lrrrrr}
\toprule
Subset & Parents & $L{=}50$ & $L{=}100$ & $L{=}200$ & $L{=}400$ \\
\midrule
\texttt{a\_train} (generator, dMFM, guide) & 230 & 32{,}890 & 31{,}050 & 27{,}830 & 21{,}390 \\
\texttt{a\_val} (selection) & 29 & 4{,}147 & 3{,}915 & 3{,}509 & 2{,}697 \\
\texttt{b\_train} (oracle) & 230 & 32{,}890 & 31{,}050 & 27{,}830 & 21{,}390 \\
\texttt{b\_val} (oracle selection) & 29 & 4{,}147 & 3{,}915 & 3{,}509 & 2{,}697 \\
\texttt{test} (held out) & 58 & 8{,}294 & 7{,}830 & 7{,}018 & 5{,}394 \\
\midrule
Total & 576 & 82{,}368 & 77{,}760 & 69{,}696 & 53{,}568 \\
\bottomrule
\end{tabular}
\end{table}

\begin{table}[H]\centering
\caption{C0 regressor accuracy on the 58 held-out test parents (8{,}294 windows),
parent-disjoint from both regressors' training and selection parents. The guide
supplies the steering gradient; the oracle is used only for post-hoc scoring and
never enters generation, selection or hyperparameter choice.}
\label{tab:c0-regressor-accuracy}
\begin{tabular}{llrrrr}
\toprule
Model & Trained on & MAE & RMSE & Pearson $r$ & Spearman $\rho$ \\
\midrule
Guide & \texttt{a\_train} (230 parents) & 0.1588 & 0.2306 & 0.8774 & 0.8838 \\
Oracle & \texttt{b\_train} (230 parents) & 0.1620 & 0.2347 & 0.8724 & 0.8764 \\
\bottomrule
\end{tabular}
\end{table}

\label{architecture}

\newcommand{\onehot}{\text{OneHot}}
\newcommand{\softmax}{\text{softmax}}
\subsection{Multimodal Meta Flow Map} \label{multimodal mfm}

\subsubsection{Unconditional Flow Matching Model}

We model the joint state
\[
x_1 = (y_1,a_1) \in \mathbb{R}^d\times\{1,\dots,K\},
\]
where $a_1$ is a discrete class label and $y_1$ is a continuous coordinate. We embed the discrete variable in one-hot space and train entirely in the Euclidean state
\[
x_1 = \big(y_1, \onehot(a_1)\big) \in \mathbb{R}^d \times \mathbb{R}^K .
\]
Classes are recovered only at the end by projecting the discrete component back to a categorical variable. We use a Gaussian-source linear interpolant for both modalities. Given
\[
y_0 \sim \mathcal{N}(0,I_d),
\qquad
a_0 \sim \mathcal{N}(0,I_K),
\]
independently of $X_1$, define
\[
y_t = (1-t)y_0 + t y_1,
\qquad
a_t = (1-t)a_0 + t\,\onehot(a_1).
\]
Thus $a_t \in \mathbb{R}^K$ during training; it is not constrained to the simplex except at the endpoint. The joint dynamics are therefore a smooth ODE in $\mathbb{R}^{d+K}$. The conditional path velocities are
\[
v_t^y = \frac{y_1-y_t}{1-t},
\qquad
v_t^a = \frac{\onehot(a_1)-a_t}{1-t}.
\]

Rather than regress velocities directly, we predict the data endpoint. A single network
\[
f_\theta(t,y_t,a_t)
=
\big(\hat y_1(t,y_t,a_t),\hat z(t,y_t,a_t)\big)
\]
outputs a continuous endpoint $\hat y_1\in\mathbb{R}^d$ and class logits $\hat z\in\mathbb{R}^K$. The predicted discrete endpoint is
\[
\hat a_1(t,y_t,a_t)
=
\softmax \hat z(t,y_t,a_t)
\in \Delta^{K-1}.
\]
The induced sampling velocity is
\[
v_\theta(t,y_t,a_t)
=
\left(
\frac{\hat y_1-y_t}{1-t}
,\frac{\hat a_1-a_t}{1-t}\right).
\]
This parametrization matches the linear interpolant structure, gives both modalities the same endpoint-to-current-state velocity form, and allows the discrete head to be trained with standard cross-entropy. We train with endpoint losses
\[
\mathcal{L}_y(\theta)
=
\mathbb{E}
\left[
\left\|
\hat y_1(t,y_t,a_t)-y_1
\right\|_2^2
\right],
\]
\[
\mathcal{L}_a(\theta)
=
\mathbb{E}
\left[
\mathrm{CE}\big(\hat z(t,y_t,a_t),a_1\big)
\right],
\]
and
\[
\mathcal{L}(\theta)
=
\mathcal{L}_y(\theta)
+
\mathcal{L}_a(\theta).
\]
The expectation is over
\[
X_1\sim p_{\mathrm{data}},
\qquad
t\sim \mathcal{U}[0,1],
\qquad
(y_0,a_0)\sim
\mathcal{N}(0,I_d)\otimes \mathcal{N}(0,I_K).
\]
For the linear interpolant, the MSE endpoint loss is equivalent to velocity matching up to the factor $(1-t)^{-2}$. The cross-entropy loss is a discrete denoising objective whose softmax output is also used as the endpoint prediction in the velocity field. The endpoint predictor is a small DiT-style transformer, similar to that of \citep{DFM}, over two modality tokens. We encode
\[
h^y = W_y y_t + e_y,
\qquad
h^a = W_a a_t + e_a,
\]
where $e_y,e_a$ are learned modality embeddings, giving
\[
H_0 = (h^y,h^a) \in \mathbb{R}^{2\times D}.
\]
A stack of transformer blocks with full self-attention lets the continuous and discrete tokens exchange information at every layer. Time enters through adaLN-Zero. A sinusoidal embedding of $t$ is passed through an MLP to produce $\tau(t)$, which generates LayerNorm modulation parameters $(s,b,g)$ for each block. For the MLP sublayer,
\[
\mathrm{Block}(H,\tau)
=
H
+
g_2(\tau)\odot
\mathrm{MLP}
\left(
\mathrm{LN}_2(H)\odot(1+s_2(\tau)) + b_2(\tau)
\right),
\]
with an analogous modulated attention sublayer. The gates $g(\tau)$ are zero-initialized, so the network starts as the identity and learns time-dependent corrections. After the final block, modality-specific heads decode the two tokens:
\[
\hat y_1 = W_y^{\mathrm{out}} H_L[y],
\qquad
\hat z = W_a^{\mathrm{out}} H_L[a].
\]
Thus
\[
f_\theta(t,y_t,a_t) = (\hat y_1,\hat z).
\]

At inference, we sample
\[
(y_0,a_0)
\sim
\mathcal{N}(0,I_d)\otimes \mathcal{N}(0,I_K)
\]
and integrate
\[
\frac{d}{dt}
\begin{pmatrix}
y_t\\
a_t
\end{pmatrix}
=
v_\theta(t,y_t,a_t)
\]
on $[0,1-\epsilon]$, for example with explicit Euler. The endpoint-form velocities are
\[
\frac{\hat y_1-y_t}{1-t},
\qquad
\frac{\hat a_1-a_t}{1-t}.
\]
At the terminal step, the continuous output is read from $\hat y_1$, while the class is sampled from
\[
\mathrm{Categorical}(\Softmax \hat z).
\]
The margin $\epsilon>0$ avoids the singularity at $t=1$. Hyperparameters found in Table \ref{tab:hyperparameters_multimfm}.

\begin{table}[H]
\centering
\small
\caption{Training hyperparameters for the multiMFM toy example.}
\label{tab:hyperparameters_multimfm}
\begin{tabular}{ll}
\toprule
\textbf{Hyperparameter} & \textbf{Value} \\
\midrule

\multicolumn{2}{l}{\emph{Data / state}} \\
Number of classes $K$ & $3$ \\
Continuous dimension $d$ & $2$ \\
Source distribution & $\mathcal{N}(0,I)$ for both modalities \\
Probability path & Linear interpolant \\

\midrule
\multicolumn{2}{l}{\emph{Architecture}} \\
Model width $D$ & $128$ \\
Transformer blocks & $6$ \\
Attention heads & $8$ \\
MLP expansion ratio & $4$ \\
Tokens per sample & $2$, one per modality \\
Conditioning & adaLN-Zero \\

\midrule
\multicolumn{2}{l}{\emph{Optimization (all stages)}} \\
Optimizer & AdamW \\
Learning-rate schedule & Cosine decay with warmup \\
Warmup steps & $500$ \\

\midrule
\multicolumn{2}{l}{\emph{Base flow model}} \\
Batch size & $4096$ \\
Training steps & $20{,}000$ \\
Peak learning rate & $3\times 10^{-4}$ \\
EMA decay & $0.999$ \\

\midrule
\multicolumn{2}{l}{\emph{Meta flow map, diagonal stage}} \\
Batch size & $2048$ \\
Training steps & $10{,}000$ \\
Peak learning rate & $3\times 10^{-4}$ \\
EMA decay & $0.999$ \\

\midrule
\multicolumn{2}{l}{\emph{Meta flow map, ESD stage}} \\
Batch size & $1024$ \\
Training steps & $10{,}000$ \\
Peak learning rate & $1\times 10^{-4}$ \\
EMA decay & $0.995$ \\
Inner-gap anneal steps & $5{,}000$ \\

\midrule
\multicolumn{2}{l}{\emph{Loss / curriculum}} \\
Continuous loss $\mathcal{L}_y$ & MSE on $\hat y_1$ \\
Discrete loss $\mathcal{L}_c$ & Cross-entropy on $\hat z$ \\
Consistency loss $\mathcal{L}_{\mathrm{ESD}}$ & ESD loss \\
Base flow model & $\mathcal{L}=\mathcal{L}_y+\mathcal{L}_c$ \\
Diagonal stage & GLASS velocity match, both modalities weighted $1.0$ \\
ESD stage & $\mathcal{L}=\mathcal{L}_{\mathrm{diag}}+\mathcal{L}_{\mathrm{ESD}}$, both weighted $1.0$ \\

\midrule
\multicolumn{2}{l}{\emph{Sampling}} \\
Integrator & Explicit Euler \\
Sampling steps & $100$ \\
Early-stop margin $\epsilon$ & $10^{-3}$ \\
Class readout & Sample from $\softmax(\hat z)$ at $t=1-\epsilon$ \\

\bottomrule
\end{tabular}
\end{table}

\subsubsection{Extension to Multimodal Meta Flow Maps.}

The multimodal Meta Flow Map uses the same DiT backbone as the unconditional
multimodal flow model, with three additional conditioning inputs: the inner times
$(s,u)$ and the outer state $x_{\mathrm{cond}}=x_t=(y_t,a_t)$. The current inner
state $\bar x_s=(\bar y_s,\bar a_s)$ is embedded as in the base model,
\[
h_{\bar y}=W_y\bar y_s+e_y,\qquad
h_{\bar a}=W_a\bar a_s+e_a .
\]
The outer conditioning state is embedded by a separate conditional projection,
\[
h_y^{\mathrm{cond}}=W_y^{\mathrm{cond}}y_t+e_y^{\mathrm{cond}},\qquad
h_a^{\mathrm{cond}}=W_a^{\mathrm{cond}}a_t+e_a^{\mathrm{cond}} .
\]
We inject this conditioning additively into the corresponding modality tokens,
gated by an embedding of the outer time $t$
\[
h_y^{(0)}=h_{\bar y}+g_y(t)\odot h_y^{\mathrm{cond}},\qquad
h_a^{(0)}=h_{\bar a}+g_a(t)\odot h_a^{\mathrm{cond}} .
\]
The gates $g_y(t),g_a(t)$ are produced by an MLP from the Fourier embedding of
$t$ and are initialized so that the conditional branch vanishes at the
unconditional limit.

The inner Meta Flow Map times are encoded separately,
\[
c_{s,u,t}
=
\phi_s(s)+\phi_u(u)+\phi_t(t),
\]
and passed to each transformer block through adaLN-Zero modulation. Thus each
block receives shift, scale, and gate parameters
\[
(\beta_\ell,\gamma_\ell,\alpha_\ell)
=
\operatorname{MLP}_\ell(c_{s,u,t}),
\]
and applies
\[
h \leftarrow h+
\alpha_\ell\odot
f_\ell\!\left((1+\gamma_\ell)\odot \operatorname{LN}(h)+\beta_\ell\right),
\]
for both attention and MLP sublayers. The output heads predict a continuous
endpoint $\widehat\Psi^y_{s,u}\in\mathbb R^{d_y}$ and categorical logits
$\hat{\m z}^a_{s,u}$, with
\[
\widehat{\m \Psi}^a_{s,u}=\operatorname{softmax}(\hat{\m z}^a_{s,u}).
\]
The model is trained with diagonal matching and ESD consistency, using MSE for
the continuous head and cross-entropy for the discrete head.
We trained the multiMFM for 24 hours on one 80GB NVIDIA H100 GPU.

\label{DNA train details}

\section{Experimental Details}

Hardware is specified for the individual experiments below.

\subsection{Exactly evaluable DNA rewards}
\label{app:exact-dna-rewards}

The loop-seq assay provides 100-bp records, so a central 50-bp yeast window flanked by fixed
25-bp adapters carries a measured C0 value. Consecutive central windows overlap by 43\,bp (stride
7), so they reconstruct into 576 contiguous 1,044-bp parent sequences. We split the 576 parents
once, before any window is extracted, into two disjoint halves of 230 training and 29 validation
parents each, plus 58 held-out test parents (8,294 windows). The generator and the guide predictor
$f_{\mathrm{guide}}$ are trained on the first half, the oracle $f_{\mathrm{oracle}}$ on the second,
and every number we report is evaluated on the test parents, which none of the three has seen.
Because the split precedes window extraction, no window in one partition overlaps a window in
another; a split applied after extraction would place overlapping 43-bp neighbours on both sides.

The cyclizability oracle remains a learned model and therefore cannot
completely exclude shared predictor bias. We therefore evaluate dMFM
using rewards that can be computed directly from the generated sequence.
The first reward applies a smooth maximum over occurrences of the motif \texttt{TTTTTC}. The
second applies a smooth minimum to the occurrence scores of \texttt{TTTTTC} and
\texttt{AAAATT}, requiring both motifs.

For every reward and length $L\in\{50,100,200,400\}$, we generate 100
paired guided and unguided samples. Each pair uses identical initial noise,
and all guidance hyperparameters are fixed across lengths. We evaluate the
exact target error, uniqueness, normalized pairwise Hamming distance,
nearest distance to a parent-disjoint test set, and Evo~2-7B
negative log-likelihood.

Data splitting was done as follows. 230 parents for the generator and guide, 230 for the oracle, 29 + 29 validation parents, and 58 held-out test parents. Windows are extracted after splitting, giving $\lfloor (1044 - L)/7 \rfloor + 1$ windows per parent (143, 135, 121, 93 for $L = 50, 100, 200, 400)$, so every split is an exact whole-parent multiple.
All generated sequences remain unique, and the changes in Hamming diversity and Evo~2 likelihood are small or favorable.

\begin{table}[H]
 \centering
 \caption{
 Paired reduction in exactly computed target error. Positive values mean
 that the guided sample has lower target error than its unguided pair.
 Parentheses give 95\% confidence intervals over the paired improvement.
 }
 \label{tab:exact-dna-reward-improvement}
 \begin{tabular}{lcc}
 \toprule
 Reward & Length $L$ & Paired error reduction [95\% CI] \\
 \midrule
 Motif & 50 & $0.126\,[0.109,\,0.144]$ \\
 Motif & 100 & $0.106\,[0.093,\,0.121]$ \\
 Motif & 200 & $0.095\,[0.084,\,0.105]$ \\
 Motif & 400 & $0.066\,[0.056,\,0.075]$ \\
 \midrule
 Conjunction & 50 & $0.092\,[0.080,\,0.106]$ \\
 Conjunction & 100 & $0.067\,[0.058,\,0.076]$ \\
 Conjunction & 200 & $0.057\,[0.050,\,0.064]$ \\
 Conjunction & 400 & $0.044\,[0.038,\,0.051]$ \\
 \bottomrule
 \end{tabular}
\end{table}

Guidance improves 93--98\% of matched pairs across the eight settings.
Every generated sample is unique. Relative to unguided sampling, normalized
pairwise Hamming diversity decreases by only $0.008$--$0.020$, while
nearest-test distance decreases by $0.003$--$0.012$. Evo~2 NLL improves
in every setting. Thus, target attainment persists under exactly computed
rewards without evidence of sample duplication or reduced sequence-model
plausibility.

\subsection{Scale-free Monte Carlo protocol}
\label{app:scale-free-protocol}

Let $g^\star$ be an independent GLASS estimate using 2,048 terminal-noise
samples, and let $\widehat g_N$ be an estimate using $N$ independent
terminal samples from the dMFM sampler. For $S$ conditioning states,
we define
\begin{align}
 \operatorname{RelL1}(\widehat g_N,g^\star)
 &=
 \frac{\sum_{s=1}^{S}\|\widehat g_{N,s}-g^\star_s\|_1}
 {\sum_{s=1}^{S}\|g^\star_s\|_1}, \\
 \operatorname{Cos}(\widehat g_N,g^\star)
 &=
 \frac{1}{S}\sum_{s=1}^{S}
 \frac{\langle \widehat g_{N,s},g^\star_s\rangle}
 {\|\widehat g_{N,s}\|_2\|g^\star_s\|_2}.
\end{align}
The pooled normalization avoids unstable ratios for individual states whose
reference gradient is nearly zero.

For every length, we use 32 conditioning states, obtained by integrating the
base flow from Gaussian noise to $t=0.5$ rather than held out from the data, and eight
independent noise pools per state. Table~\ref{tab:scale-free-summary}
reports representative Monte Carlo budgets; the complete sweep from
$N=1$ to $N=256$ appears in
Appendix~\ref{app:scale-free-full}.

\begin{table}[H]
 \centering
 \caption{
 Scale-free finite-MC gradient accuracy. Each entry is
 relative $\ell_1$ error / cosine similarity against an independent
 GLASS-2048 reference, for finite-$N$ estimates from the one-step dMFM student.
 Lower relative error and higher cosine are better.
 }
 \label{tab:scale-free-summary}
 \begin{tabular}{llcccc}
 \toprule
 Reward & MC samples
 & 50 bp & 100 bp & 200 bp & 400 bp \\
 \midrule
 GC & 8 & $1.73/.25$ & $1.41/.32$ & $1.18/.37$ & $1.09/.38$ \\
 GC & 128 & $.76/.66$ & $.61/.72$ & $.50/.81$ & $.50/.77$ \\
 \midrule
 Motif & 8 & $1.97/.24$ & $1.61/.28$ & $1.62/.31$ & $1.29/.36$ \\
 Motif & 128 & $.91/.58$ & $.74/.65$ & $.76/.67$ & $.68/.71$ \\
 \midrule
 Conjunction & 8 & $2.18/.18$ & $1.99/.24$ & $1.91/.25$ & $1.71/.26$ \\
 Conjunction & 128 & $1.08/.47$ & $.96/.58$ & $.87/.61$ & $.86/.60$ \\
 \bottomrule
 \end{tabular}
\end{table}

\subsection{Complete scale-free Monte Carlo results}
\label{app:scale-free-full}

\begin{table}[H]
 \centering
 \caption{
 Complete scale-free gradient-estimation results. Each entry is
 relative $\ell_1$ error / cosine similarity against the independent
 GLASS-2048 reference, for finite-$N$ estimates from the one-step dMFM student.
 }
 \label{tab:scale-free-full}
 \scriptsize
 \setlength{\tabcolsep}{3.5pt}
 \begin{tabular}{llcccc}
 \toprule
 Reward & $N$ & 50 bp & 100 bp & 200 bp & 400 bp \\
 \midrule
 GC & 1 & $3.44/.16$ & $2.93/.16$ & $2.26/.18$ & $2.07/.20$ \\
 GC & 2 & $2.76/.17$ & $2.13/.19$ & $1.73/.22$ & $1.62/.23$ \\
 GC & 4 & $2.02/.20$ & $1.76/.24$ & $1.39/.28$ & $1.32/.29$ \\
 GC & 8 & $1.73/.25$ & $1.41/.32$ & $1.18/.37$ & $1.09/.38$ \\
 GC & 16 & $1.46/.32$ & $1.17/.41$ & $.98/.49$ & $.91/.47$ \\
 GC & 32 & $1.21/.45$ & $.97/.52$ & $.80/.62$ & $.74/.58$ \\
 GC & 64 & $.97/.55$ & $.76/.63$ & $.64/.72$ & $.60/.70$ \\
 GC & 128 & $.76/.66$ & $.61/.72$ & $.50/.81$ & $.50/.77$ \\
 GC & 256 & $.58/.76$ & $.48/.79$ & $.40/.87$ & $.44/.83$ \\
 \midrule
 Motif & 1 & $3.44/.18$ & $2.91/.15$ & $3.53/.18$ & $2.86/.20$ \\
 Motif & 2 & $2.62/.19$ & $2.37/.19$ & $2.45/.20$ & $2.33/.24$ \\
 Motif & 4 & $1.92/.22$ & $1.99/.24$ & $1.78/.26$ & $1.74/.30$ \\
 Motif & 8 & $1.97/.24$ & $1.61/.28$ & $1.62/.31$ & $1.29/.36$ \\
 Motif & 16 & $1.58/.29$ & $1.24/.36$ & $1.33/.38$ & $1.14/.43$ \\
 Motif & 32 & $1.33/.37$ & $1.06/.44$ & $1.10/.47$ & $.92/.53$ \\
 Motif & 64 & $1.09/.47$ & $.90/.54$ & $.89/.57$ & $.78/.63$ \\
 Motif & 128 & $.91/.58$ & $.74/.65$ & $.76/.67$ & $.68/.71$ \\
 Motif & 256 & $.77/.67$ & $.63/.74$ & $.64/.76$ & $.60/.77$ \\
 \midrule
 Conjunction & 1 & $4.64/.13$ & $3.99/.14$ & $4.34/.15$ & $3.72/.15$ \\
 Conjunction & 2 & $3.91/.13$ & $3.26/.15$ & $3.13/.16$ & $3.00/.17$ \\
 Conjunction & 4 & $2.56/.15$ & $2.41/.19$ & $2.29/.18$ & $2.27/.21$ \\
 Conjunction & 8 & $2.18/.18$ & $1.99/.24$ & $1.91/.25$ & $1.71/.26$ \\
 Conjunction & 16 & $1.91/.24$ & $1.58/.29$ & $1.58/.31$ & $1.44/.32$ \\
 Conjunction & 32 & $1.56/.29$ & $1.37/.37$ & $1.28/.40$ & $1.19/.41$ \\
 Conjunction & 64 & $1.30/.37$ & $1.17/.46$ & $1.05/.50$ & $1.00/.50$ \\
 Conjunction & 128 & $1.08/.47$ & $.96/.58$ & $.87/.61$ & $.86/.60$ \\
 Conjunction & 256 & $.89/.58$ & $.80/.68$ & $.74/.71$ & $.73/.69$ \\
 \bottomrule
 \end{tabular}
\end{table}

\subsection{DNA Mechanics Steering}
\label{molecule train results}

For a target cyclizability $y^\star$ and a sequence predictor $f_{\text{cyc}}$, the unscaled reward is
\begin{equation}
 r_{\mathrm{unscaled}}(x;y^\star)= - |f_{\text{cyc}}(x) - y^\star |^2.
\end{equation}
The main cyclizability experiment in Eq.~\eqref{eqn:guidance reward dna} uses the guide CNN as $f_{\text{cyc}}$ and multiplies this reward by $\kappa\simeq11.1$. To differentiate the predictor with respect to nucleotide probabilities, we bypass its initial one-hot encoding step and pass the probability vectors directly to the network.

The DNA search baselines require a stochastic sampler in order to
branch, and use the SDE form of the same base generator, equation \eqref{eq:sde} with $V\equiv0$,
which has the same marginals as the ODE sampler; best-of-$N$ and the dMFM use the deterministic
sampler.

\begin{figure}[H]
\centering
\includegraphics[width=\textwidth]{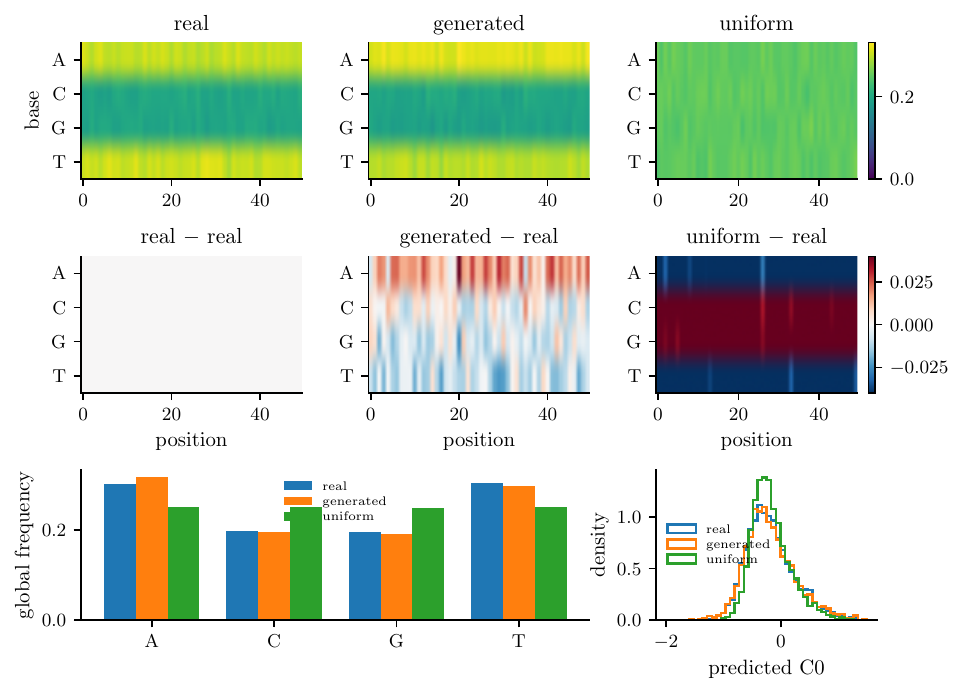}

\caption{Comparison of real yeast DNA sequences, sequences generated by the parent-disjoint $L=50$ model, and a uniform baseline. Top row: position-wise base frequencies for the three sets, on a shared colour scale. Middle row: the corresponding differences from the real frequencies. Bottom row: global base marginals and the cyclizability distributions. The generated samples reproduce the real position-wise base-frequency structure and global base marginals, whereas the uniform baseline lacks the observed nucleotide biases. Cyclizability score distributions further show that generated sequences better match the real sequence distribution.}
\label{fig:yeast_generation_eval}
\end{figure}

\begin{figure}[H]
 \centering
 \begin{subfigure}{0.3\linewidth}
 \centering
 \includegraphics[width=\linewidth]{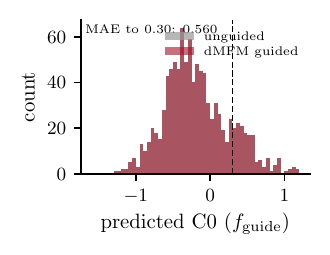}
 \caption{No guidance ($\gamma=0$).}
 \label{fig:hist1}
 \end{subfigure}
 \hfill
 \begin{subfigure}{0.3\linewidth}
 \centering
 \includegraphics[width=\linewidth]{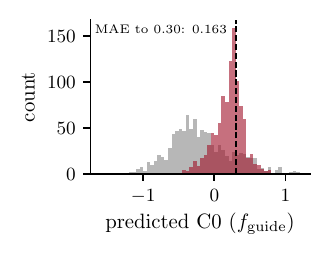}
 \caption{Moderate guidance ($\gamma=2$, 4 inner steps, $N=8$).}
 \label{fig:hist-moderate}
 \end{subfigure}
 \hfill
 \begin{subfigure}{0.3\linewidth}
 \centering
 \includegraphics[width=\linewidth]{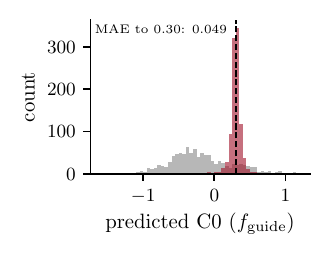}
 \caption{Strong guidance ($\gamma=8$ at the operating point, 1 inner step, $N=32$).}
 \label{fig:hist2}
 \end{subfigure}
 \caption{Degrees of tilt of the cyclizability distribution as the guidance strength $\gamma$ varies, for the parent-disjoint $L=50$ model. Each panel overlays the unguided and guided score distributions; at $\gamma=0$ the two coincide. The three strengths are chosen from a sweep over $\gamma\in\{0,1,2,4,8,32\}$. All three panels are $n=1000$ paired guided--unguided samples at target $0.30$; mean $|f_{\mathrm{guide}}-0.30|$ is $0.560$, $0.163$ and $0.049$ left to right. The ladder is not monotone in $\gamma$ at a fixed $(\text{steps},N)$ split --- it is best at $\gamma=4$ and regresses by $\gamma=32$ --- so the rightmost panel is the one-step, $N=32$ operating point rather than a larger $\gamma$.}
 \label{fig:histograms}
\end{figure}

\begin{figure}[H]
 \centering
 \includegraphics[width=\linewidth]{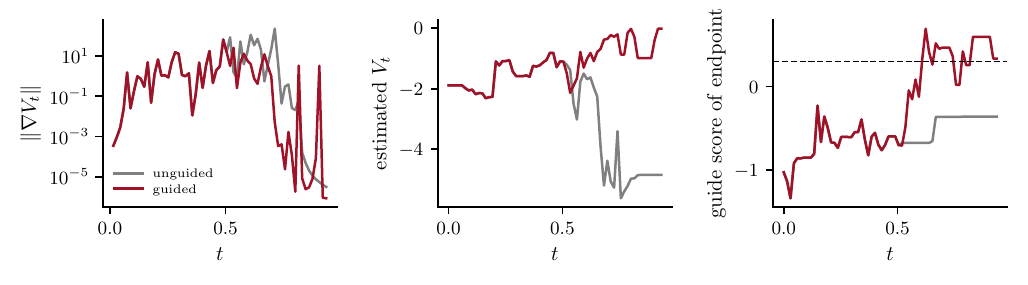}
 \caption{Demonstration of guidance using dMFM, for one guided and one unguided DNA sample from the parent-disjoint $L=50$ model. Left: the norm of the value gradient along the trajectory, on a logarithmic axis. Middle: the estimated value. Right: the guide-predicted score of the current endpoint estimate. The gradients push the discrete variables in ambient space towards a sequence of higher reward. The sample shown is representative of the set; per-sample traces for the remaining samples are produced by the same script.}
 \label{fig:guidance_demo}
\end{figure}

We verified the validity of our generative backbone by distribution comparison of both cyclizability and correlation metrics, as in Figure \ref{fig:yeast_generation_eval}. One can further inspect the effect of tilting the dMFM in Figure \ref{fig:histograms} as a function of guidance strength, and an example of a guided sample in Figure \ref{fig:guidance_demo}.

\begin{table}[H]
\centering
\begin{tabular}{lc}
\hline
Comparison & Total variation \\
\hline
Real (train parents) vs.\ real (held-out parents) & 0.0101 \\
Generated vs.\ real (held-out parents) & 0.0144 \\
Uniform vs.\ real (held-out parents) & 0.1064 \\
\hline
\end{tabular}
\bigskip
\caption{Total-variation distance between global base-composition marginals. The first row is the distance between two disjoint sets of real parents, a finite-sample reference for variation between real splits. Generated sequences are closer to held-out composition than the uniform baseline.}
\label{tab:pearson_corr}
\end{table}

\subsection{Posterior diversity diagnostics}
\label{app:posterior-diversity}

We ran additional DNA ablations to check posterior recovery, gradient-estimator
scaling, and sequence quality after steering. Posterior recovery is evaluated
by comparing normalized pairwise Hamming distances from dMFM posterior samples
to the corresponding GLASS posterior sampler across sequence lengths and
intermediate times. The distances closely match the GLASS reference across
lengths \(L\in\{50,100,200,400\}\) and times \(t\in\{0,0.25,0.5,0.75\}\),
showing that dMFM preserves posterior diversity rather than collapsing to a
single endpoint under scaling. Note that it's expected that diversity will collapse for increasing $t$.

\begin{table}[H]
\centering
\small
\caption{Posterior diversity scaling; entries are dMFM / GLASS normalized pairwise Hamming distances.}
\label{tab:dna_posterior_diversity_scaling}
\begin{tabular}{ccccc}
\toprule
$t$ & $L=50$ & $L=100$ & $L=200$ & $L=400$ \\
\midrule
0.00 & 0.732 / 0.736 & 0.737 / 0.738 & 0.742 / 0.740 & 0.731 / 0.733 \\
0.25 & 0.713 / 0.716 & 0.711 / 0.714 & 0.717 / 0.717 & 0.714 / 0.713 \\
0.50 & 0.563 / 0.555 & 0.552 / 0.563 & 0.556 / 0.559 & 0.567 / 0.555 \\
0.75 & 0.063 / 0.059 & 0.056 / 0.060 & 0.061 / 0.061 & 0.067 / 0.060 \\
\bottomrule
\end{tabular}
\end{table}

\subsection{dMFM direction diagnostic against GLASS}
\label{app:raw-gradient-mae}

At $L=50$ we compare one-step and four-step students with a GLASS-128 gradient reference. The
stored reference is near zero relative to the estimates, so raw per-coordinate MAE largely measures
estimate magnitude. We report direction agreement instead, averaging the recorded 32-state,
four-repeat grids at $t=0.5$. Near-zero reference directions remain sensitive to numerical and
Monte Carlo error; this diagnostic is not a proof of posterior accuracy. The independent GLASS-2048
study in Appendix~\ref{app:scale-free-protocol} uses a separate protocol and also includes
finite-reference uncertainty.

\begin{table}[H]
\centering
\small
\caption{
Cosine similarity between the dMFM value gradient and a GLASS-128 reference at $L=50$, as a
function of the number of posterior samples (MC). For direction-normalized guidance, this is
more informative than raw MAE: the reference gradient has norm $\approx 0.01$ against estimates of $0.2$--$10$, so a
per-coordinate MAE mostly measures the estimate's own size. At the one-step operating point used
throughout (top row of each reward), direction improves steadily with MC; composing the four-step
student four times (bottom row) does not. Each entry averages 32 conditioning states and four noise
repeats.
}
\label{tab:raw-gradient-mae}
\begin{tabular}{llrrrrrr}
\toprule
Reward & dMFM configuration & MC=1 & MC=2 & MC=4 & MC=8 & MC=16 & MC=32 \\
\midrule
GC & 1-step (operating point) & 0.115 & 0.112 & 0.152 & 0.175 & 0.227 & \textbf{0.297} \\
 & 4-step student $\times$4 & 0.137 & 0.142 & 0.128 & 0.112 & 0.122 & 0.142 \\
\midrule
Motif & 1-step (operating point) & 0.140 & 0.148 & 0.170 & 0.196 & 0.258 & \textbf{0.302} \\
 & 4-step student $\times$4 & 0.170 & 0.132 & 0.146 & 0.128 & 0.154 & 0.158 \\
\midrule
Conjunction & 1-step (operating point) & 0.049 & 0.048 & 0.074 & 0.102 & 0.142 & \textbf{0.176} \\
 & 4-step student $\times$4 & 0.082 & 0.083 & 0.085 & 0.073 & 0.061 & 0.076 \\
\bottomrule
\end{tabular}
\end{table}

\subsection{multiMFM Toy Example}
\label{app:toy-example}

\subsubsection{Multimodal Flag Example}
 We first showcase an example of multiMFM in a synthetic toy example of colored particles in $\mathbb R^2$. The state space is $x=(c, y_1, y_2)$ where $c \in \mathcal C :=\{\text{Blue}, \text{Red}, \text{White}\}$ and $y_1, y_2 \in \mathbb R$. We let $p_0=\mathcal N(0, \mathbb I_3) \times N(0, \mathbb I_2)$ and $p_1=\mathcal U(\mathcal C) \times \mathcal U([-1, 1]^2).$ We first train a multimodal flow matching model to learn $p_1$, before we train a multimodal Meta Flow Map. As our first demo we use a multimodal reward given where a reward $r_{\text{Norway}}$ is dependent the relationship of position (continuous) and color (discrete). Here we do the steering only on the discrete coordinates, and we observe the shape of the base distribution (square) is maintained. The second reward $r_{\text{Smiley}}$ is similarily depending on both position and color, but we here steer both position and color simultaneously. Note that as sampling is still stochastic, so we expect low-reward samples to also occur. More details are in Appendix \ref{multimodal mfm}.

Throughout, let $X_1=(c,y)$ denote the joint endpoint, where
$c\in\mathbb{R}^K$ are the model-order color coordinates and
$y=(y_1,y_2)\in\mathbb{R}^2$ is the spatial coordinate. We use the smooth box
indicator
\[
\sigma_k(z;a,b)
=
\operatorname{sigmoid}\!\big(k(z-a)\big)
\operatorname{sigmoid}\!\big(k(b-z)\big),
\]
which approximates $\mathbf{1}_{[a,b]}(z)$ as $k\to\infty$. We also use the soft
union
\[
a\sqcup b = 1-(1-a)(1-b).
\]

\subsubsection{Norway flag reward}

The Norway reward defines three soft regions in the $(y_1,y_2)$ plane and assigns
a target color to each region. Let $x_0$ denote the horizontal center of the
vertical bar, and let $w_W$ and $w_B$ denote the white and blue half-widths, with
$w_B<w_W$. The white and blue Nordic crosses are
\[
W(y)
=
\sigma_k(y_1;x_0-w_W,x_0+w_W)
\sqcup
\sigma_k(y_2;-w_W,w_W),
\]
\[
B(y)
=
\sigma_k(y_1;x_0-w_B,x_0+w_B)
\sqcup
\sigma_k(y_2;-w_B,w_B).
\]
These define nonnegative soft region scores in the color order
$(R,B,W)$:
\[
s_R(y)=1-W(y),\qquad
s_B(y)=B(y),\qquad
s_W(y)=W(y)\bigl(1-B(y)\bigr).
\]
We then reorder these scores into the model color convention $(B,W,R)$:
\[
s(y)=\bigl(s_B(y),s_W(y),s_R(y)\bigr)\in\mathbb R_{\geq0}^3 .
\]

If $c$ is represented as probabilities, the reward is
\[
r_{\mathrm{Norway}}(X_1)
=
\langle c,s(y)\rangle .
\]
The log-reward used for value estimation is
\[
\log r_{\mathrm{Norway}}(X_1)
=
\log\!\left(\max\{\langle c,s(y)\rangle,\varepsilon\}\right).
\]
If $c$ is represented as logits, we instead use the region-conditioned
log-softmax reward
\[
\log r_{\mathrm{Norway}}^{\mathrm{soft}}(X_1)
=
\left\langle
s(y),\operatorname{logsoftmax}(c)
\right\rangle .
\]
Optionally, $s(y)$ is stop-gradiented when we want the reward to guide only the
categorical coordinates.

\subsubsection{Smiley reward}

The smiley reward replaces the cross-shaped regions with three localized
features: two Gaussian eyes and a parabolic mouth. Define
\[
G(y;\mu,\sigma)
=
\exp\!\left(
-\frac{\|y-\mu\|_2^2}{2\sigma^2}
\right).
\]

With eye centers
\[
\mu_R=(-x_e,y_e),\qquad \mu_B=(x_e,y_e),
\]
and shared scale $\sigma_e$, define
\[
E_R(y)=G(y;\mu_R,\sigma_e),
\qquad
E_B(y)=G(y;\mu_B,\sigma_e).
\]

The mouth is a Gaussian tube around the parabola
$y_2=y_0+\kappa y_1^2$, gated to a finite rectangle
\[
M(y)
=
\exp\!\left(
-\frac{(y_2-y_0-\kappa y_1^2)^2}{2\sigma_m^2}
\right)
\sigma_k(y_1;-m_x,m_x)
\sigma_k(y_2;m_y^-,m_y^+).
\]

A square gate restricts the reward to the learned spatial support:
\[
S(y)=\sigma_k(y_1;-1,1)\sigma_k(y_2;-1,1).
\]

In model color order $(B,W,R)$, the feature scores are
\[
s(y)
=
S(y)\bigl(E_B(y),M(y),E_R(y)\bigr)
\in\mathbb{R}_{\ge 0}^3 .
\]
These scores are not normalized; the smiley features
are localized, so most of the plane has $s(y)\approx 0$.

The smiley reward couples spatial features to color probabilities by
\[
r_{\mathrm{Smiley}}(X_1)
=
\sum_{k=1}^K \operatorname{softmax}(c/T)_k\, s_k(y),
\]
where $T$ is the color temperature. The corresponding log-reward is computed as
\[
\log r_{\mathrm{Smiley}}(X_1)
=
\operatorname{logsumexp}_{k}
\left[
\log\bigl(\max\{s_k(y),\varepsilon\}\bigr)
+
\log \operatorname{softmax}(c/T)_k
\right].
\]
This rewards samples that place the correct color on the corresponding spatial
feature.

\subsection{Training details for molecular models}
\label{app:tabasco-training}

We trained unconditional TABASCO-based molecular generators on QM9 and
GEOM-Drugs, jointly modeling heavy-atom identities and three-dimensional
coordinates. For each dataset, we froze the generator and trained
a multimodal meta flow map (MFM) using its GLASS posterior velocity as the
teacher. Distillation used a fixed subset of each training set rather than all
of it: $150{,}000$ of the $\approx 1.17$M GEOM-Drugs molecules, and $49{,}744$
of the $50{,}000$ QM9 molecules on which the QM9 base generator was trained (the remaining
$256$ were held out for evaluation).
The same frozen QM9 MFM was used for all six property-guidance
tasks. Base-model hyperparameters are listed in
Table~\ref{tab:tabasco-base-training}.

\begin{table}[t]
 \centering
 \small
 \caption{Base-model training hyperparameters for the TABASCO molecular
 experiments. Checkpoint steps identify the generators used for MFM
 distillation and guidance. The GEOM-Drugs effective batch includes seven
 additional random rotations of each molecule.}
 \label{tab:tabasco-base-training}
 \begin{tabular}{lll}
 \toprule
 \textbf{Hyperparameter} & \textbf{QM9} & \textbf{GEOM-Drugs} \\
 \midrule
 \multicolumn{3}{l}{\emph{Data / state}} \\
 Training set & $50{,}000$ molecules & $\approx 1.17$M conformers \\
 Hydrogen atoms & Excluded & Excluded \\
 Maximum heavy atoms in data & $9$ & $71$ \\
 Atom-vector dimension & $9$ & $9$ \\
 Coordinate normalization divisor & $1.0$ & $2.0$ \\
 Probability path & Linear & Linear \\
 Training-time distribution & $\operatorname{Beta}(1.8,1)$ & $\operatorname{Beta}(1.8,1)$ \\
 \midrule
 \multicolumn{3}{l}{\emph{Architecture}} \\
 Hidden width & $64$ & $256$ \\
 Transformer layers & $4$ & $16$ \\
 Attention heads & $4$ & $8$ \\
 Cross-attention & Enabled & Enabled \\
 \midrule
 \multicolumn{3}{l}{\emph{Optimization}} \\
 Optimizer & AdamW & Adam \\
 Optimizer $(\beta_1,\beta_2)$ & $(0.9,0.999)$ & $(0.9,0.995)$ \\
 Learning rate & $2\times 10^{-3}$ & $2\times 10^{-3}$ \\
 Learning-rate schedule & Constant & Constant \\
 Weight decay & $0.01$ & $0$ \\
 Gradient clipping ($\ell_2$) & $1.0$ & $0.5$ \\
 EMA decay & --- & $0.999$ \\
 \midrule
 \multicolumn{3}{l}{\emph{Training}} \\
 Batch before rotation copies & $128$ & $512$ \\
 Additional rotation copies & $0$ & $7$ \\
 Batch including rotation copies & $128$ & $4{,}096$ \\
 Selected checkpoint step & $100{,}000$ & $89{,}310$ \\
 Coordinate / atom loss coefficients & $1.0\,/\,0.1$ & $1.0\,/\,0.1$ \\
 \bottomrule
 \end{tabular}
\end{table}

\begin{table}[t]
 \centering
 \small
 \caption{Hyperparameters of the selected final MFM training phases.
 The update counts refer to these phases only. Both students were
 initialized from previously trained MFM checkpoints: the QM9 student from a
 preceding $40{,}000$-update diagonal-only phase at peak learning rate
 $2\times10^{-4}$, itself initialized from the frozen base-flow weights.}
 \label{tab:tabasco-mfm-training}
 \begin{tabular}{lll}
 \toprule
 \textbf{Hyperparameter} & \textbf{QM9} & \textbf{GEOM-Drugs} \\
 \midrule
 \multicolumn{3}{l}{\emph{Architecture / training}} \\
 Hidden width / layers / heads & $64\,/\,4\,/\,4$ & $256\,/\,16\,/\,8$ \\
 Conditioning & Additive & Additive \\
 Velocity parameterization & Endpoint & Endpoint \\
 Batch per GPU & $64$ & $96$ \\
 Number of GPUs & $1$ & $4$ \\
 Global batch & $64$ & $384$ \\
 Selected updates in phase & $100{,}000$ & $10{,}000$ \\
 Cosine schedule horizon & $100{,}000$ & $30{,}000$ \\
 Time-embedding max frequency & $4$ & $200$ \\
 \midrule
 \multicolumn{3}{l}{\emph{Optimization}} \\
 Optimizer & Adam & Adam \\
 Peak learning rate & $5\times10^{-5}$ & $10^{-4}$ \\
 Warmup steps & $500$ & $500$ \\
 Gradient clipping ($\ell_2$) & $1.0$ & $1.0$ \\
 EMA decay & $0.999$ & $0.995$ \\
 \midrule
 \multicolumn{3}{l}{\emph{Objective / conditioning}} \\
 Objective & Diagonal + ESD & Diagonal + ESD \\
 Atom loss & Cross-entropy & Squared error \\
 Coordinate / atom weights & $1.0\,/\,1.0$ & $1.0\,/\,1.0$ \\
 Diagonal / ESD loss weights & $1.0\,/\,1.0$ & $2.0\,/\,1.0$ \\
 ESD delta / target clip & None & $8.0\,/\,10.0$ \\
 Maximum inner-time jump $u-s$ & $1.0$ & $0.15$ \\
 Inner-gap anneal fraction & $0.5$ & $0.2$ \\
 Maximum training time & $0.95$ & $0.95$ \\
 Conditioning states & Noised data endpoints & Noised data endpoints \\
 Extra mass at $t_{\mathrm{cond}}=0$ & $0$ & $0.1$ \\
 \bottomrule
 \end{tabular}
\end{table}

\subsection{QM9 and GEOM-Drugs steering protocol}
\label{app:qm9-steering-protocol}

\paragraph{Use during guidance.}
The QM9 student used in Table~\ref{tab:full_property_comparison} is the 100,000-update
cross-entropy/ESD checkpoint following the 40,000-update diagonal phase. It is evaluated with four
off-diagonal flow-map jumps and $32$ posterior samples within a $128$-step outer ODE trajectory,
with guidance acting in $t\in[0.05,0.95]$.
Both QM9 rows of Table~\ref{tab:full_property_comparison} come from the same guided run. One
configuration per property was selected under a common rule --- lowest oracle MAE with
final-endpoint PoseBusters validity in $[0.90, 0.93]$ --- over the guidance strength $\gamma$,
the reward scale $\lambda$, a per-molecule RMS cap on the guidance gradient (applied separately to
coordinate and atom gradients), and the earliest
time $t_{\min}$ from which steer-search may select a candidate. The oracle was used for configuration selection. We evaluated the selected settings with three distinct generation seeds (7, 99, 2024). For each property, the first 1,000 atom counts and targets for seed 99 also appear in the earlier evaluation in Table~\ref{tab:qm9-evaluation-populations}.

\begin{table}[H]
\centering\small
\caption{QM9 guidance settings shared by paired endpoint and SS outputs. A dash means no cap.}
\label{tab:qm9-paired-settings}
\begin{tabular}{lcccccc}
\toprule
 & $C_v$ & $\mu$ & $\alpha$ & $\Delta\varepsilon$ & $\varepsilon_{\mathrm{HOMO}}$ & $\varepsilon_{\mathrm{LUMO}}$ \\
\midrule
$\gamma$ & $8$ & $6$ & $15$ & $1$ & $3$ & $2.75$ \\
Reward scale $\lambda$ & $0.75$ & $2.16$ & $0.15$ & $3000$ & $10000$ & $6000$ \\
Gradient RMS cap & $1.0$ & $1.5$ & $0.3$ & -- & -- & $2.0$ \\
$t_{\min}$ (SS earliest time) & $0.5$ & $0.9$ & $0.6$ & $0.7$ & $0.6$ & $0.8$ \\
\bottomrule
\end{tabular}
\end{table}

\noindent In the three-seed confirmation, SS reduces all-output oracle MAE for all six properties. Using the unrounded seed means underlying Table~\ref{tab:full_property_comparison}, the reductions range from $1.3\%$ for HOMO to $13.6\%$ for LUMO. Guide-predicted error falls by $41$--$73\%$, as expected when the guide itself ranks the candidates.

The selected GEOM-Drugs MFM used two flow-map integration steps and eight posterior samples
within a $100$-step outer ODE trajectory. For GEOM-DRUGS the reward was tilted with $\lambda=20$
and the value gradient scaled by the guidance strength $\gamma=2$ (\texttt{mu} in the released
code), applied at every outer step for $t\in[0.1,0.9]$. These settings were chosen in earlier pilot
sweeps and the confirmation runs use fresh generation seeds 101--112; the run records do not
enforce exclusion of a held-out target pool, so we do not claim one. The matched-cap block of
Table~\ref{tab:geom_drugs_multimfm} uses four posterior samples and guides every second step,
i.e.\ a cheaper setting than the one above.
These inference
settings are separate from the training budgets above. These molecular experiments therefore use few-step posterior sampling rather than a single map evaluation.
Note that the samplers \eqref{eq:ode} and \eqref{eq:multimodal steer} carry the coefficient
$\sigma_t^2/2=(1-t)/t$ in front of the estimated value gradient, whereas the implementation that
produced the reported GEOM-DRUGS numbers multiplies the estimate by the constant $\gamma$ above
--- that is, it integrates the practical sampler \eqref{eq:practical steer} used throughout
this work. With $\gamma=2$, the ratio of the practical coefficient to the ideal one is $2t/(1-t)$, ranging from $2/9$ at $t=0.1$ to $18$ at $t=0.9$.

\paragraph{Fingerprint guide predictor.}
The guide $\mathcal E$ maps a heavy-atom molecule (coordinates and atom types) to a 1024-bit
structural fingerprint. It follows TFG-Flow's predictor for this task: a six-layer
E(3)-equivariant graph network (128-dimensional node features, 128-dimensional edge features,
attention, SiLU) whose node features are mean-pooled over the real atoms and mapped by a linear
head to 1024 logits, $1.06$M parameters in total. Atom types are embedded in 64 dimensions from
the GEOM-DRUGS heavy-atom vocabulary (C, N, O, F, S, Cl, Br, I and a dummy class) and coordinates
are consumed in the generator's frame (\AA{} divided by $2.0$). Targets are the OpenBabel FP2 path
fingerprint of the molecule, with bonds re-perceived from the 3-D coordinates, which is TFG-Flow's
fingerprint definition. Training minimises the binary cross-entropy of the 1024 bits on
$1{,}172{,}182$ GEOM-DRUGS molecules, with $146{,}401$ held out for validation and model selection
by validation Tanimoto similarity (predictions thresholded at $0.5$). We used AdamW with gradient
clipping $1.0$ and trained in four legs, warm-starting each from the previous: one single-GPU leg at
learning rate $10^{-4}$, then two three-GPU legs (per-GPU batch 256, global 768) at
$3\times10^{-4}$, and a final three-GPU leg of 40 epochs at peak learning rate $10^{-3}$ with 500
warmup steps and cosine decay. Validation Tanimoto progressed
$0.764\to0.788\to0.817\to0.852$ across the legs; the selected checkpoint is epoch 34 of the last
leg, with validation Tanimoto $0.852$ and validation BCE $0.0686$.

\subsection{Mode collapse checks on molecular steering}

We compute PoseBusters (PB) validity over all generated molecules, including conversion failures in the denominator, using each dataset's PB configuration. Table~\ref{tab:pb-validity} reports QM9 validity for the 1,000-output runs described in Appendix~\ref{app:revision-molecules}. On GEOM-DRUGS, guided and unguided outputs share the same initial noise and targets.

\begin{table}[H]
 \centering
 \small
 \caption{PoseBusters validity (\%). The guided QM9 columns use the CE/ESD student, with 1,000 outputs per run and respectively 1, 3, 3, 4, 3, and 3 runs in the property order shown. We give mean $\pm$ SEM across runs where available. Several runs reuse a seed. The shared unsteered baseline uses generation seeds 1, 2, and 3. The GEOM-DRUGS row pools three replicates of 4,096 outputs per arm, each comprising four distinct generation seeds.}
 \label{tab:pb-validity}
 \setlength{\tabcolsep}{3.0pt}
 \begin{tabular}{llrrrr}
 \toprule
 \textbf{Dataset} & \textbf{Guidance target} & \textbf{N}
 & \textbf{Unsteered (\%)} & \textbf{MultiMFM (\%)} & \textbf{MultiMFM-SS (\%)} \\
 \midrule
 QM9 & $C_v$ & $1{,}000$ & $98.4 \pm 0.23$ & $90.5$ & $98.4$\\
 QM9 & $\mu$ & $1{,}000$ & $98.4 \pm 0.23$ & $91.3 \pm 0.15$ & $96.2 \pm 0.06$\\
 QM9 & $\alpha$ & $1{,}000$ & $98.4 \pm 0.23$ & $92.5 \pm 0.36$ & $98.5 \pm 0.20$\\
 QM9 & $\Delta\varepsilon$ & $1{,}000$ & $98.4 \pm 0.23$ & $91.8 \pm 0.30$ & $98.4 \pm 0.26$\\
 QM9 & $\varepsilon_{\mathrm{HOMO}}$ & $1{,}000$ & $98.4 \pm 0.23$ & $90.2 \pm 0.58$ & $98.1 \pm 0.44$\\
 QM9 & $\varepsilon_{\mathrm{LUMO}}$ & $1{,}000$ & $98.4 \pm 0.23$ & $90.6 \pm 0.17$ & $97.2 \pm 0.19$\\
 \midrule
 GEOM-Drugs & Structural fingerprint & $4{,}096\times3$ & $87.5$ & $89.5$ & --\\
 \bottomrule
 \end{tabular}
\end{table}

QM9 PB validity was $98.4\pm0.23\%$ before steering, $90.2$--$92.5\%$ with multiMFM, and $96.2$--$98.5\%$ with multiMFM-SS. For the GEOM-DRUGS fingerprint-guidance runs, validity was $89.5\%$, against
$87.5\%$ for the unsteered base generator on the same molecules. QM9 summaries contain both a uniqueness fraction and a fraction normalized by the total number generated. Let $n_{\mathrm{SMILES}}$ be the number of molecules for which a SMILES string was obtained, $n_{\mathrm{unique}}$ the number of distinct strings, and $N$ the number generated. The recorded
metrics are
\begin{equation}
 U = \frac{n_{\mathrm{unique}}}{n_{\mathrm{SMILES}}},
 \qquad
 U_{\mathrm{all}} = \frac{n_{\mathrm{unique}}}{N}.
\end{equation}
SMILES were produced using RDKit's \texttt{MolToSmiles}. The uniqueness
calculation precedes PB filtering: these numbers describe the molecules
with generated SMILES, not the subset that passes every PB check. As seen in Table \ref{tab:qm9-uniqueness}, the uniqueness improves under steering.

\begin{table}[htbp]
 \centering
 \small
 \caption{QM9 uniqueness (\%) in the earlier diagonal-student experiment (Appendix~\ref{app:rebuttal-qm9-seeds}). Each entry is the mean $\pm$ SEM across generation seeds 1, 2, and 3, with 1,000 outputs per seed and property. Both steered uniqueness measures use guided endpoints. Steer-search uses separately tuned trajectories and selects among posterior look-aheads and the endpoint. The unsteered column uses the same baseline runs as Table~\ref{tab:pb-validity}.}
 \label{tab:qm9-uniqueness}
 \begin{tabular}{lrrrr}
 \toprule
 \textbf{Target} & \textbf{Unsteered $U$ (\%)}
 & \textbf{Steered $U$ (\%)} & \textbf{Steered $U_{\mathrm{all}}$ (\%)}
 & \textbf{Steer-search $U$ (\%)} \\
 \midrule
 $C_v$ & $70.8 \pm 0.51$ & $94.2 \pm 0.40$ & $92.9 \pm 0.52$ & $97.7 \pm 0.22$ \\
 $\mu$ & $70.8 \pm 0.51$ & $88.2 \pm 0.28$ & $87.3 \pm 0.32$ & $97.8 \pm 0.39$ \\
 $\alpha$ & $70.8 \pm 0.51$ & $94.6 \pm 0.17$ & $93.9 \pm 0.06$ & $98.3 \pm 0.23$ \\
 $\Delta\varepsilon$ & $70.8 \pm 0.51$ & $89.3 \pm 0.63$ & $88.9 \pm 0.72$ & $97.5 \pm 0.33$ \\
 $\varepsilon_{\mathrm{HOMO}}$ & $70.8 \pm 0.51$ & $90.9 \pm 0.90$ & $89.9 \pm 0.82$ & $98.2 \pm 0.32$ \\
 $\varepsilon_{\mathrm{LUMO}}$ & $70.8 \pm 0.51$ & $90.8 \pm 0.34$ & $90.1 \pm 0.32$ & $97.9 \pm 0.35$ \\
 \bottomrule
 \end{tabular}
\end{table}

\section{Licences}
\label{app:licenses}

We used QM9 for molecular property-guided generation experiments. QM9 is cited
through its original dataset paper~\citep{ramakrishnan2014quantum}; the dataset
card we used lists the license as CC0 1.0. GEOM-DRUGS is taken from \citep{axelrod2022geom}.

We used PoseBusters~\citep{buttenschoen2024posebusters}
for physical-validity evaluation; the PoseBusters repository is licensed under
the MIT License.

For DNA experiments, we used 50-bp yeast DNA sequences and cyclizability
measurements from the loop-seq study of \citep{basu2021measuring}. The
corresponding Nature data-availability statement reports that sequencing data
are deposited in NCBI SRA under accession PRJNA667271, that source data are
provided with the paper, and that there are no restrictions on data
availability. We did not identify a separate software-style license for the
supplementary loop-seq data.

\clearpage
\section{Additional Controls, Protocols, and Cost Accounting}
\label{app:revision-controls}

\subsection{Exact discrete law and guidance estimators}
\begin{figure}[t]
\centering
\includegraphics[width=\linewidth]{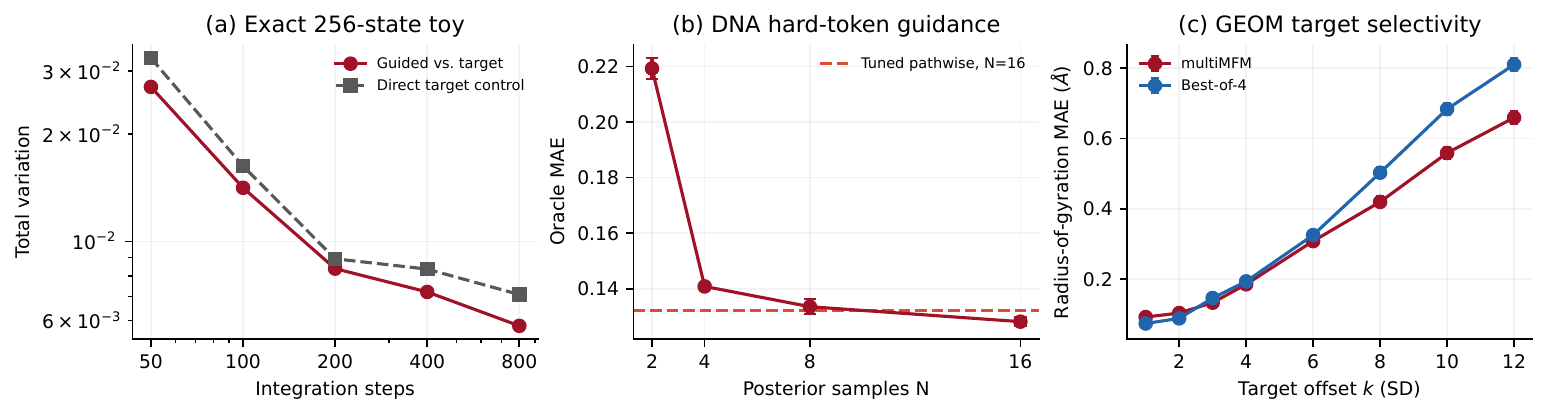}
\caption{Controls for guidance and target selectivity. (a) Exact discrete toy: guided samples and direct-target integration control. (b) DNA hard-token guidance: oracle MAE, with SEM across seeds; the dashed line is tuned pathwise guidance. (c) GEOM radius-of-gyration targeting: SEM across 128 molecules from one seed at each target offset. Panels use distinct protocols, detailed in Appendix~\ref{app:revision-controls}.}
\label{fig:revision-controls}
\end{figure}

The toy uses length four and four tokens, a seeded distribution over all 256 states, and a quadratic terminal reward. Exact enumeration supplies the base denoiser, posterior mean, and tilted target; no network is trained. For each integration resolution we draw 500,000 samples. The direct-target control integrates a flow with the analytically tilted endpoint law. Total variation is computed between the empirical categorical histogram and the analytic target, so finite-sample error remains even with accurate integration. The target and base distributions differ by TV $0.3936$. At 800 integration steps, guided samples have TV $0.0058$ from the exact target. At 400 steps, multiplying the prescribed guidance correction by $0,0.5,1,$ or $1.5$ gives target TVs $0.3937,0.2143,0.0063,$ and $0.1734$ in a separate coefficient sweep. This tests the coefficient as well as numerical refinement.

Substituting the discrete base drift below gives
\begin{equation}
\label{eq:hard-guidance}
\frac{\sigma_t^2}{2}\widehat{\nabla V}_t(x_t)
=\frac{\sum_i w_i Z_i-\psi_t(x_t)}{1-t},\qquad
w_i=\frac{e^{r(Z_i)}}{\sum_j e^{r(Z_j)}}.
\end{equation}
For categorical posterior draws $Z_i$, this evaluates $r$ on hard tokens and requires no reward or sampler derivatives. Finite learned maps are decoded to hard tokens in our DNA implementation, introducing posterior approximation error. Self-normalized weights remain biased at finite $N$; at $N=1$ they are reward-independent. We therefore test $N\geq2$. Molecular experiments use the pathwise estimator \eqref{MFM-G}; the new DNA estimator and scaling controls use \eqref{MFM-GF}.

In the molecular implementation we use a tuned strength $\gamma$ in place of the ideal coefficient, with a scaled terminal reward inside the value function:
\begin{equation}
\label{eq:practical-steer-capped}
 dX_t=\bigl(b_t(X_t)+\gamma\,C_t[\widehat{\nabla V_t}(X_t)]\bigr)\,dt.
\end{equation}
Here $C_t$ applies the experiment's guidance window and gradient cap; DNA additionally uses direction normalization at the stated operating points. The reward scale changes posterior importance weights and cannot generally be absorbed into $\gamma$. These practical settings are reported with each experiment and do not preserve the ideal-law guarantee.

A relaxed-denoiser diagnostic gives cosine similarities to the exact value gradient of about $0.94$--$0.98$ at $t=0.1$--$0.75$, but the relaxed gradient nearly vanishes at $t=0.9$. This finite toy does not establish an unbiased pathwise estimator for categorical endpoints. In learned DNA experiments, Eq.~\eqref{MFM-GF} decodes the look-aheads to hard one-hot sequences before reward evaluation. The rule still depends on posterior quality and can have high importance-weight variance.

For a separate comparison of gradient directions, we evaluate the two rules at 16 states per time with 2,048 posterior samples. At $t=0.7$ and $0.8$, both rules have redraw cosine similarity above $0.7$ in 15 of 32 cases. On those 15 cases, their mean cross-rule cosine is $0.87$. At $t=0.9$ the estimated gradients are small and directional agreement breaks down. This conditional comparison complements the final design errors in Table~\ref{tab:dna-rules}.

\begin{table}[t]
\centering\small
\caption{DNA guidance at $y^\star=0.30$, mean $\pm$ SEM across repeats of 300 outputs. The two rules use guide-selected configurations from the same allocation/window sweep. The final Eq.~\eqref{MFM-GF} configurations use eight fresh confirmation seeds; Eq.~\eqref{MFM-G} uses five evaluation seeds. Timing is measured separately in Table~\ref{tab:dna-cost}.}
\label{tab:dna-rules}
\resizebox{\linewidth}{!}{%
\begin{tabular}{lrrr}
\toprule
Rule & Posterior samples $N$ & Repeats & Oracle MAE \\
\midrule
Eq.~\eqref{MFM-GF} & 2 & 5 & $0.2192 \pm 0.0038$ \\
Eq.~\eqref{MFM-GF} & 4 & 5 & $0.1408 \pm 0.0009$ \\
Eq.~\eqref{MFM-GF} & 8 & 8 & $0.1335 \pm 0.0027$ \\
Eq.~\eqref{MFM-GF} & 16 & 8 & $0.1281 \pm 0.0015$ \\
Eq.~\eqref{MFM-G}, tuned & 16 & 5 & $0.1321 \pm 0.0029$ \\
\bottomrule
\end{tabular}}
\end{table}
\begin{table}[t]
\centering\small
\caption{Controlled DNA distillation ablation, target $y^\star=0.30$. Mean $\pm$ SEM over three seeds of 300 outputs. Each row uses 848 generator forward calls, Eq.~\eqref{MFM-GF}, the same guide, strength, and guidance window. Reward-call counts differ; equal generator counts do not imply equal FLOPs.}
\label{tab:dna-distillation}
\resizebox{\linewidth}{!}{%
\begin{tabular}{lrrr}
\toprule
Posterior sampler & Samples $N$ & Inner steps $S$ & Oracle MAE \\
\midrule
dMFM & 16 & 1 & $0.1705 \pm 0.0037$ \\
GLASS & 16 & 1 & $0.5681 \pm 0.0074$ \\
GLASS & 8 & 2 & $0.1973 \pm 0.0028$ \\
GLASS & 4 & 4 & $0.2722 \pm 0.0067$ \\
GLASS & 2 & 8 & $0.4122 \pm 0.0079$ \\
\bottomrule
\end{tabular}}
\end{table}

\paragraph{Ablation scope.} The controlled distillation experiment holds guidance strength and window fixed; it is separate from the tuned estimator experiment. The former uses three seeds of 300 samples at target $0.30$ and fixes $N S=16$. The latter selects windows and sample allocations with guide-only pilots; the best gradient-free configurations are checked on fresh seeds. Its $N=2,4$ entries use five evaluation repeats and $N=8,16$ use eight confirmation repeats. All displayed uncertainties in these two tables are SEM across seed means, not across individual sequences. A deterministic terminal-flow-map look-ahead control reaches $0.1425\pm0.0034$ at the top tested allocation. This is a control for the steering rule associated with flow maps, not an independently trained reproduction of every Riemannian MeanFlow component. Its teacher solve is assigned one effective map call, favoring that baseline in call accounting.

\subsection{Fixed-quality DNA steering}
\label{app:fixed-quality}
The reward is a smooth conjunction of four motifs (\texttt{TTTTTC}, \texttt{AAAATT}, \texttt{GAATTC}, \texttt{CACGTG}). Each motif-match score uses temperature 0.1, and the four scores are combined by a smooth minimum, also with temperature 0.1. At each length, 2,048 unguided sequences from a separate seed give the reference mean and SD of the score and the reference diversity. The target is placed $k=3$ or $k=5$ reference SDs above the mean, and the quadratic reward has a width of 0.5 reference SD. Since targets are set relative to each length's own reference, raw reward values are not comparable across lengths.

A setting passes if its three-seed means reach normalized MAE $\leq0.5$, mean pairwise Hamming distance of at least 90\% of the reference, and uniqueness of at least 95\%; every passing setting we report also passes on each seed separately. We sweep the number of posterior samples $N\in\{8,16,32\}$ for dMFM and the number of particles $K\in\{8,16,32\}$ for FK. dMFM uses one student step, 96 base steps, guidance window $[0.46,0.95]$, a unit-normalized direction and a coefficient cap of 300, with the guidance strength chosen from $\{8,16,32,64\}$. FK uses 96 stochastic base steps, checks for resampling every eight steps with an effective-sample-size threshold of 0.5, and chooses its inverse temperature from $\{10,30,50,100\}$. We choose the strength or temperature using a separate 50-sequence pilot for each configuration, then evaluate on three fresh seeds of 100 sequences each. We report the fastest setting that passes; this choice uses the evaluation pass/fail outcome and is limited to the settings tested. These practical settings do not preserve the ideal tilted law.

Each length is run on one H200 with batch size 25 for both methods. Times cover generation, reward evaluation and FK resampling, but not model loading, reference calibration, pilot runs, warmup, file I/O or post-hoc diversity diagnostics. Accuracy and timing come from the same evaluation runs and describe sampling after configuration. Results are listed in Table~\ref{tab:fixed-quality}. At $k=3$, dMFM passes with $N=8$ at every length, taking 16.6, 32.2 and 66.8 ms per sequence at 50, 200 and 400 bp; FK passes with $K=16$ and takes 20.5, 83.6 and 194.5 ms. At $k=5$, dMFM passes with $N=16$ at every length, while FK fails the accuracy threshold for every budget and temperature in our grid.

Complementary posterior and gradient diagnostics appear in Appendix~\ref{app:revision-diagnostics}.

\begin{table}[t]
\centering\small
\caption{\textbf{Fixed-quality DNA steering.} For each length and target, the fastest tested setting that passes all three criteria on all three seeds, with $\pm$ SD over seeds. FK has no passing setting at $k=5$ for $K\in\{8,16,32\}$, so we list its lowest error instead.}
\label{tab:fixed-quality}
\begin{tabular}{rrlrrr}
\toprule
Length (bp) & $k$ & Method & $N$ or $K$ & Normalized MAE & ms/sequence \\
\midrule
50 & 3 & dMFM & 8 & $0.261 \pm 0.016$ & $16.57 \pm 0.01$ \\
50 & 3 & FK & 16 & $0.453 \pm 0.038$ & $20.50 \pm 0.00$ \\
50 & 5 & dMFM & 16 & $0.359 \pm 0.026$ & $20.37 \pm 0.04$ \\
50 & 5 & FK & -- & 1.436 (lowest) & -- \\
\addlinespace
200 & 3 & dMFM & 8 & $0.211 \pm 0.011$ & $32.22 \pm 0.06$ \\
200 & 3 & FK & 16 & $0.328 \pm 0.076$ & $83.61 \pm 0.00$ \\
200 & 5 & dMFM & 16 & $0.260 \pm 0.020$ & $51.67 \pm 0.03$ \\
200 & 5 & FK & -- & 1.116 (lowest) & -- \\
\addlinespace
400 & 3 & dMFM & 8 & $0.294 \pm 0.020$ & $66.83 \pm 0.02$ \\
400 & 3 & FK & 16 & $0.241 \pm 0.023$ & $194.55 \pm 0.83$ \\
400 & 5 & dMFM & 16 & $0.412 \pm 0.024$ & $112.31 \pm 0.01$ \\
400 & 5 & FK & -- & 0.954 (lowest) & -- \\
\bottomrule
\end{tabular}
\end{table}

\subsection{Compute accounting and wall-clock measurements}
\label{app:revision-cost}
We distinguish generator forward calls, generator backward work, reward evaluations, and elapsed time. A forward-equivalent counter with backward multiplier two is a proxy for generator work, not a hardware-independent FLOP total. In particular, the DNA counter of backward traversals counts a batch containing all posterior draws; adding one constant per traversal does not count its full per-output work. We therefore give the raw components and measured time instead of treating those counters as fully matched compute.
\begin{table}[t]
\centering\small
\caption{DNA cost audit, one H200, length 50, 400 outputs per repeat and three timing repeats. Reward evaluation is included. Each of the 47 pathwise backward traversals covers all 16 posterior draws and rewards. These timings and the accuracy ablations use separate runs.}
\label{tab:dna-cost}
\resizebox{\linewidth}{!}{%
\begin{tabular}{lrrrrr}
\toprule
Configuration & Base fwd & Student fwd & Reward fwd & Backward traversals & ms/output \\
\midrule
dMFM, Eq.~\eqref{MFM-G}, $N=16$ & 96.0 & 752.0 & 753.0 & 47.0 & 11.74 \\
dMFM, Eq.~\eqref{MFM-GF}, $N=16$ & 96.0 & 752.0 & 753.0 & 0.0 & 5.96 \\
GLASS, Eq.~\eqref{MFM-GF}, $N=8$, $S=2$ & 848.0 & 0.0 & 377.0 & 0.0 & 9.17 \\
\bottomrule
\end{tabular}}
\end{table}

On QM9, the shared-generator polarizability comparison uses 128 outer steps. The 470-call multiMFM point aggregates six seeds at guidance strength 2.5 and gives all-output MAE $1.667\pm0.057$ Bohr$^3$ with PB validity $78.5\%$. DPS uses three seeds and gives $2.477\pm0.072$ Bohr$^3$ at 473 calls with PB validity $79.5\%$. Errors here are mean $\pm$ SD across seeds, with 512 outputs per seed. These runs use the same base generator, guide, oracle, and PB protocol and retain invalid outputs in the MAE. Best-of-four gives MAE $3.592\pm0.092$ and PB validity $98.2\%$ at 512 generator calls, illustrating the validity--accuracy tradeoff. In the three-seed strength sweep at the same budget, increasing $\gamma$ from 2.5 to 2.75 changes all-output MAE from 1.644 to 1.746 and PB validity from 78.5\% to 73.6\%. These counts omit reward work. The six multiMFM accuracy runs also logged 3.57--3.67 seconds per batch of 512 outputs on an A100 40GB (median 7.06 ms/output for the guided trajectory, before final selection and evaluation). The corresponding 473-call DPS runs recorded errors and call counts only. Separately, an A100 timing audit (batch 128, three repeats after warmup, float32) measures 39.5 ms/output for a multiMFM operating point with 358 generator forwards, 230 generator backwards, and 115 reward forwards and backwards. DPS at another operating point takes 15.0 ms/output with 185 generator forwards, 57 generator backwards, and 57 reward forwards and backwards. FK takes 6.3 ms/output with 1,144 generator forwards and 120 reward forwards. These are not the same operating points as the 470/473 comparison and do not establish a matched-accuracy speed ranking. Loading and evaluation-only oracle scoring are excluded. SS conversion, PB filtering, and candidate selection are not included in the multiMFM GPU timing.

The posterior map is trained once per base generator. For the older diagonal QM9 student used in the compute controls, identified jobs took 73 minutes on one H200 and a further 26 minutes on one A100 for refinement. These durations include job overhead and may include updates beyond the chosen checkpoints; earlier checkpoint ancestry is incomplete. They are documented training stages, not a complete cumulative distillation total. That student has 363,465 parameters and the base checkpoint 338,121 state-dictionary elements. For the student in Table~\ref{tab:full_property_comparison}, the two training logs record 40,000 diagonal updates in 19.5 minutes and 100,000 additional consistency updates in 130.6 minutes. Both stages used batch size 64 on one H100 80GB GPU. Their total of 150.1 minutes includes in-run evaluations and excludes base-model pretraining and hyperparameter search.

\subsection{Molecular evaluation populations and published context}
\label{app:revision-molecules}
Table~\ref{tab:qm9-confirmation-populations} reports all-output and PB-subset MAEs for the three seeds (7, 99, 2024) in Table~\ref{tab:full_property_comparison}. Each seed generates 1,024 molecules per property. For comparison, we reran TFG-Flow with seeds 42, 43, and 44, generating 4,096 molecules per seed. The rerun gives endpoint PB validity of $80.4$--$87.3\%$ across the six properties. Its MAEs and validity rates are evaluated together, while Table~\ref{tab:full_property_comparison} quotes the published TFG-Flow MAEs. Table~\ref{tab:qm9-evaluation-populations} separately reports the earlier 1,000-output evaluation with the same student and steering settings. Its repeat counts and uncertainty convention follow below. Plain and SS entries are respectively the final endpoint and selected output of each identical trajectory. All-output MAEs retain invalid outputs; PB-subset MAEs condition on the returned molecule passing PB. There are 1, 3, 3, 4, 3, and 3 runs for $C_v$, $\mu$, $\alpha$, gap, HOMO, and LUMO. Reported uncertainty is sample SD divided by the square root of the number of runs. Several repeats use seed 99, whereas the polarizability and LUMO runs use seeds 99, 7, and 23; these error bars must not be interpreted as independent-seed confidence intervals. Every run has 1,000 requested targets. We convert energy errors from Hartree to meV using $27,211.386$ meV/Hartree. Per-molecule paired significance is not inferred from these summaries.

The common configuration-selection rule minimizes oracle error within an endpoint PB-validity band of $[0.90,0.93]$; this is not a fully untouched-oracle evaluation. The sampling guide alone scores candidates during SS. These runs harvest one base-model endpoint prediction per eligible outer step, rather than the individual posterior samples used to estimate guidance. SS therefore changes the output-selection distribution and incurs additional inference and CPU work. Its higher PB rate does not describe the validity of integrated endpoints.

\begin{table}[t]
\centering\small
\caption{QM9 confirmation at the settings of Table~\ref{tab:qm9-paired-settings}. Per property, each of three seeds produces 1,024 multiMFM trajectories or 4,096 TFG-Flow outputs. The rerun MAEs and PB rates come from the same outputs. We score all returned outputs, then the subset passing PB. Endpoints and SS outputs use the same trajectories. Values are mean $\pm$ sample SD over seeds. Energy errors are in meV.}
\label{tab:qm9-confirmation-populations}
\resizebox{\linewidth}{!}{%
\begin{tabular}{lrrrrrr}
\toprule
Method / population & $C_v$ & $\mu$ & $\alpha$ & $\Delta\varepsilon$ & $\varepsilon_{\rm HOMO}$ & $\varepsilon_{\rm LUMO}$ \\
\midrule
TFG-Flow rerun, all outputs & $1.772 \pm 0.051$ & $0.824 \pm 0.025$ & $2.319 \pm 0.085$ & $804 \pm 6$ & $294 \pm 3$ & $953 \pm 14$ \\
TFG-Flow rerun, PB-valid outputs & $1.786 \pm 0.051$ & $0.787 \pm 0.038$ & $2.028 \pm 0.012$ & $744 \pm 16$ & $264 \pm 5$ & $936 \pm 18$ \\
TFG-Flow rerun, PB validity (\%) & $83.0 \pm 0.3$ & $83.8 \pm 0.5$ & $80.4 \pm 0.6$ & $80.9 \pm 0.7$ & $84.2 \pm 0.9$ & $87.3 \pm 0.4$ \\
multiMFM, all outputs & $0.445 \pm 0.010$ & $0.592 \pm 0.011$ & $1.103 \pm 0.091$ & $494 \pm 11$ & $246 \pm 2$ & $322 \pm 15$ \\
multiMFM, PB-valid outputs & $0.421 \pm 0.010$ & $0.568 \pm 0.010$ & $1.084 \pm 0.076$ & $472 \pm 12$ & $233 \pm 1$ & $310 \pm 23$ \\
multiMFM, PB validity (\%) & $91.1 \pm 0.4$ & $91.3 \pm 0.9$ & $92.4 \pm 0.3$ & $90.9 \pm 0.5$ & $90.0 \pm 0.5$ & $91.4 \pm 0.3$ \\
multiMFM-SS, all outputs & $0.431 \pm 0.010$ & $0.575 \pm 0.015$ & $1.020 \pm 0.054$ & $470 \pm 7$ & $243 \pm 7$ & $278 \pm 14$ \\
multiMFM-SS, PB-valid outputs & $0.428 \pm 0.010$ & $0.562 \pm 0.008$ & $1.018 \pm 0.054$ & $470 \pm 6$ & $238 \pm 4$ & $275 \pm 15$ \\
multiMFM-SS, PB validity (\%) & $98.5 \pm 0.1$ & $95.6 \pm 0.6$ & $98.3 \pm 0.3$ & $98.6 \pm 0.2$ & $98.0 \pm 0.1$ & $97.5 \pm 0.4$ \\
\bottomrule
\end{tabular}}
\end{table}
\begin{table}[t]
\centering\small
\caption{QM9 property MAE ($\downarrow$), with energy errors in meV. Mean $\pm$ SEM over available runs of 1,000 outputs; $C_v$ has one run and no error bar. Some repeats share the RNG seed, so these are run-level spreads, not independent-seed confidence intervals. Plain and SS rows use the same trajectories and guidance settings. PB-subset rows condition on validity. Published references use different generators and protocols (Appendix~\ref{app:revision-molecules}).}
\label{tab:qm9-evaluation-populations}
\resizebox{\linewidth}{!}{%
\begin{tabular}{lrrrrrr}
\toprule
Method / population & $C_v$ & $\mu$ & $\alpha$ & $\Delta\varepsilon$ & $\varepsilon_{\rm HOMO}$ & $\varepsilon_{\rm LUMO}$ \\
\midrule
EEGSDE (published) & 0.941 & 0.777 & 2.50 & 487 & 302 & 447 \\
UniGEM (published) & 0.873 & 0.805 & 2.22 & 511 & 233 & 592 \\
TFG-Flow (published) & 1.75 & 0.817 & 2.32 & 804 & 364 & 941 \\
multiMFM, all endpoints & $0.453$ & $0.598 \pm 0.013$ & $1.073 \pm 0.011$ & $492 \pm 7$ & $257 \pm 3$ & $315 \pm 5$ \\
multiMFM, PB-valid subset & $0.436$ & $0.559 \pm 0.012$ & $1.055 \pm 0.008$ & $465 \pm 5$ & $238 \pm 1$ & $306 \pm 6$ \\
multiMFM-SS, all returned outputs & $0.430$ & $0.574 \pm 0.014$ & $1.001 \pm 0.008$ & $453 \pm 6$ & $244 \pm 4$ & $276 \pm 5$ \\
multiMFM-SS, PB-valid subset & $0.426$ & $0.562 \pm 0.015$ & $0.994 \pm 0.008$ & $450 \pm 6$ & $238 \pm 1$ & $274 \pm 4$ \\
multiMFM PB validity (\%) & $90.5$ & $91.3 \pm 0.2$ & $92.5 \pm 0.4$ & $91.8 \pm 0.3$ & $90.2 \pm 0.6$ & $90.6 \pm 0.2$ \\
multiMFM-SS PB validity (\%) & $98.4$ & $96.2 \pm 0.1$ & $98.5 \pm 0.2$ & $98.4 \pm 0.3$ & $98.1 \pm 0.4$ & $97.2 \pm 0.2$ \\
Replicates & 1 & 3 & 3 & 4 & 3 & 3 \\
\bottomrule
\end{tabular}}
\end{table}

\subsection{Independent polarizability checks}
\label{app:polarizability}
\label{app:revision-chemistry}
The property errors in Section~\ref{sec:molecular_experiments} come from a learned oracle. To check polarizability without one, we take a separate multiMFM run of 300 polarizability-steered molecules, of which 297 convert to valid structures. Looking these up in QM9 by stereo-stripped canonical SMILES, we find 117 matches; 180 have no match under this lookup.

For the 117 matches we use the existing QM9 DFT labels. These refer to the QM9 optimized geometry rather than to the exact generated conformer. They give a target MAE of 1.468~Bohr$^3$, compared with 8.972 when the targets are shuffled among the same molecules. For the other 180 molecules, we add hydrogens, relax the structure, and estimate the static polarizability from the D4 dispersion model in GFN2-xTB \citep{bannwarth2019gfn2}. The xTB values are calibrated with an affine fit on 400 QM9 molecules (zero failures, correlation 0.942, residual MAE 1.931~Bohr$^3$ on the fitting set). On this subset the target MAE is 4.036~Bohr$^3$, compared with 10.77 under shuffling and 1.527 according to the learned oracle. Running xTB on all 297 molecules gives a calibrated MAE of 3.205~Bohr$^3$, or 3.472~Bohr$^3$ without the relaxation step.

Both checks give lower errors for the requested targets than for targets shuffled within each subset. For the unmatched subset, the independent estimate gives a larger error than the learned oracle (Figure~\ref{fig:polarizability-check}). Shuffling tests target association within the same generated structures. This is a single-property, single-seed check, and xTB is semiempirical, so the numbers should not be read as a DFT-level evaluation of the generated conformers.

\subsection{Joint QM9 steering}
\label{app:joint-steering}
\label{app:revision-multiobjective}
For each requested molecule, the two targets are drawn independently from the QM9 distribution of each property, conditioned on the number of heavy atoms. Both methods are scored with the same property oracles. With predictions $\hat y_i$ and targets $c_i$, the joint reward weight is $\exp[-\sum_{i=1}^2 w_i(\hat y_i-c_i)^2]$, with the gap measured in Hartree. Table~\ref{tab:multiobjective} reports gap errors in meV. For $(C_v,\mu)$, $(\Delta\varepsilon,\mu)$ and $(\alpha,\mu)$, multiMFM uses weights $(0.225,0.648)$, $(900,0.648)$ and $(0.045,0.648)$, and TFG-Flow uses $(0.06059,0.427)$, $(442.9,0.427)$ and $(1,1)$.

Settings for both methods were chosen on a 256-molecule pilot. For multiMFM we took the configuration with the smallest sum of the two oracle MAEs, each divided by the QM9 standard deviation of its property, among configurations with at least 90\% endpoint PB validity. For TFG-Flow we used its own threshold of 75\% RDKit validity. For the gap and dipole pair, four TFG-Flow configurations were run at full size and we report the best one. The final runs use seeds 7, 99 and 2024 for multiMFM and 42, 43 and 44 for TFG-Flow. Plain multiMFM and steer-search share the same trajectories; steer-search selects candidates by the joint guide score and PB validity. Each seed contributes one all-output MAE per property and one PB rate. The 90\% validity threshold was applied on the pilot only, so validity in the final runs can be slightly lower.

\subsection{GEOM protocols and fingerprint controls}
\label{app:revision-fingerprint}
The radius-of-gyration sweep uses the same generator for guidance and best-of-four, one seed and 128 outputs at each $k\in\{1,2,3,4,6,8,10,12\}$. Targets use atom-count-conditioned reference means and SDs; multiMFM uses one inner step and two posterior samples. Error bars are SEM across molecules, not generation seeds. The metric is directly computed from heavy-atom coordinates.

At $k=12$, multiMFM has all-output MAE $0.659\pm0.018$ \AA\ and PB validity $89.8\%$, versus $0.810\pm0.019$ \AA\ and $84.4\%$ for best-of-four. Generator forward-equivalent counts are 376 and 400. Figure~\ref{fig:revision-controls}c shows the full sweep: search is competitive at mild targets, while guidance helps at the strongest shifts.

For fingerprint guidance, the generator supports up to 71 heavy atoms. We train a fingerprint predictor using the TFG-Flow architecture and fingerprint definition \citep{lin2025tfg}; a released TFG-Flow predictor checkpoint is not used. The log-reward is a scaled soft-Tanimoto score ($\lambda=20$) from the predictor, while evaluation counts FP2 fingerprints directly from each converted output. Guidance strength is $\gamma=2$, with two inner map steps, eight posterior draws, 100 outer steps, and guidance at every step in $t\in[0.1,0.9]$. Settings were chosen in earlier pilot sweeps; the confirmation runs use fresh generation seeds 101--112. Their records do not enforce exclusion of a held-out target pool. The 30-atom target condition uses four draws and guidance every second step. EMA student weights are used in both conditions. Generated molecules average about 25 heavy atoms in each condition; the caps refer to the target pool, not a claim that typical outputs contain 71 atoms.

Each condition comprises 12 independently seeded shards of 1,024 molecules, pooled into three 4,096-molecule replicates. Guided and unguided arms share targets and initial noise within each shard. All outputs convert successfully. The mean replicate-relative gain in counted Tanimoto is $20.65\%\pm0.36\%$ at the 71-atom cap and $10.12\%\pm0.15\%$ at 30 atoms (SEM across replicates). Published TFG-Flow values use a different generator; matching the atom cap does not make this a controlled algorithm comparison. Unrelated real-molecule pairs can already have substantial FP2 overlap, so moderate absolute Tanimoto does not imply target reconstruction.

Figure~\ref{fig:geom-fingerprint} shows the full distributions. Median similarity rises from 0.217 to 0.260 with the 71-atom target cap and from 0.213 to 0.234 with the 30-atom cap.

Additional same-generator fingerprint sweeps found best-of-$N$ competitive with or stronger than guidance: with 128 outputs and seed 401, best-of-40 gives Tanimoto 0.3787 at 4,000 generator calls, while guided best-of-23 gives 0.3737 at 3,956. Selection uses the guide, not the counted fingerprint metric. These single-seed comparisons do not establish an uncertainty-controlled ranking, but rule out a blanket advantage over search.

\subsection{Posterior and gradient diagnostics}
\label{app:revision-diagnostics}
Figure~\ref{fig:dna-scaling} reports the corrected finite-$N$ dMFM estimates.
Posterior pairwise Hamming distances remain close to the GLASS reference from 50 to 400 bp (Appendix~\ref{app:posterior-diversity}). To examine gradient estimates, we use a quadratic GC-content target, a smooth occurrence score for \texttt{TTTTTC}, and a smooth conjunction of \texttt{TTTTTC} and \texttt{AAAATT}.

At $N=8$, relative errors range from $1.09$ to $2.18$ and cosine similarities from $0.18$ to $0.38$. Larger posterior budgets improve agreement, without systematic deterioration across these lengths. This finite-range diagnostic concerns pathwise guidance and does not establish fixed-cost accuracy for arbitrary sequence lengths. Full metrics and protocol are in Appendices~\ref{app:scale-free-protocol}--\ref{app:scale-free-full}; the separate hard-token fixed-quality study measures design accuracy and runtime directly.

\subsection{Additional DNA endpoint-guidance and conjunction controls}
\label{app:rebuttal-dna-controls}

Table~\ref{tab:rebuttal-dna-endpoints} compares stochastic posterior guidance, deterministic endpoint guidance, and search. The deterministic FMAP control guides through a four-step teacher ODE continuation to the endpoint. It tests the deterministic endpoint steering rule associated with Riemannian MeanFlow; it is not an independently trained reproduction of that method. Its full teacher continuation is assigned one effective map call. The historical counter adds $1.1$ units per backward traversal to the billed generator forwards: $559+1.1\times271=857.1$ for FMAP and student-DPS. It omits reward cost and does not measure FLOPs or wall time. The outer integration lengths and tuned guidance settings differ across methods, so this is an operating-point comparison, separate from the controlled posterior-distillation ablation.

\begin{table}[htbp]
\centering\small
\caption{DNA endpoint-guidance and search controls at cyclizability target $0.30$. Oracle MAE is mean $\pm$ SEM across independent seeds, with 300 outputs per seed. The historical billed counter is defined in the text; it is not measured FLOPs or elapsed time.}
\label{tab:rebuttal-dna-endpoints}
\begin{tabular}{lrrrr}
\toprule
Method & Outer steps & Seeds & Billed counter & Oracle MAE \\
\midrule
dMFM, Eq.~\eqref{MFM-GF} & 96 & 8 & 848 & $0.1281\pm0.0015$ \\
Deterministic FMAP & 288 & 3 & 857.1 & $0.1425\pm0.0034$ \\
DPS on the student & 288 & 5 & 857.1 & $0.1407\pm0.0040$ \\
FK, 9 particles & 96 & 5 & 864 & $0.1351\pm0.0017$ \\
Best-of-9 & 96 & 5 & 864 & $0.1825\pm0.0024$ \\
\bottomrule
\end{tabular}
\end{table}

Table~\ref{tab:rebuttal-four-motif} gives a complementary four-motif comparison across all four trained sequence lengths. The motifs are \texttt{TTTTTC}, \texttt{AAAATT}, \texttt{GAATTC}, and \texttt{CACGTG}, combined with a smooth minimum. Each target is five unguided reference SDs above its length-specific mean; errors are in raw score units, so their magnitudes are not directly comparable across lengths. dMFM uses one inner step and 16 posterior samples, 96 outer steps, and guidance window $[0.46,0.95]$. Strength and coefficient cap are selected separately at each length using a 100-output pilot with a separate seed, followed by three evaluation seeds. This experiment measures target accuracy; the fixed-quality experiment additionally imposes diversity criteria.

\begin{table}[htbp]
\centering\small
\caption{Four-motif conjunction target MAE, mean $\pm$ SEM across three independent seeds. Each seed has 300 outputs except FK-16 at 400 bp, which has 100. Generator forward calls per output are 96 (unguided), 848 (dMFM), 1,536 (FK-16), and 3,072 (best-of-32); reward-call counts differ.}
\label{tab:rebuttal-four-motif}
\begin{tabular}{lrrrr}
\toprule
Length & Unguided & dMFM & FK-16 & Best-of-32 \\
\midrule
50 & $0.17430\pm0.00145$ & $0.01145\pm0.00003$ & $0.07215\pm0.00075$ & $0.10458\pm0.00113$ \\
100 & $0.12852\pm0.00119$ & $0.00689\pm0.00015$ & $0.04785\pm0.00040$ & $0.07439\pm0.00085$ \\
200 & $0.09697\pm0.00065$ & $0.00541\pm0.00011$ & $0.03477\pm0.00072$ & $0.05416\pm0.00023$ \\
400 & $0.06965\pm0.00099$ & $0.00595\pm0.00009$ & $0.02367\pm0.00063$ & $0.03800\pm0.00021$ \\
\bottomrule
\end{tabular}
\end{table}

High uniqueness does not establish preservation of sequence statistics. In the separate diagnostic in Table~\ref{tab:rebuttal-dna-drift}, stronger guidance reduces four-motif target error while increasing 3-mer divergence from the training distribution. Around $0.015$ bits of divergence, FK-9 has lower error than the displayed low-strength dMFM setting ($0.0910$ versus $0.1002$); the stronger dMFM setting reaches $0.0110$ error at $0.08266$ bits. The training--validation reference divergence is $0.000826$ bits. This single-seed comparison illustrates the accuracy--drift tradeoff and does not establish an across-seed ranking or biological functionality.

\begin{table}[htbp]
\centering\small
\caption{Four-motif accuracy and sequence-statistic drift at 50 bp. Selected strengths and search allocations from a single-seed, 300-output diagnostic; no across-seed uncertainty is inferred. JS is the 3-mer Jensen--Shannon divergence to the training distribution (bits); Hamming is mean pairwise Hamming distance divided by sequence length. All shown output sets are unique.}
\label{tab:rebuttal-dna-drift}
\begin{tabular}{lrrrr}
\toprule
Method & Generator calls & Target MAE & 3-mer JS & Hamming \\
\midrule
dMFM, strength 8 & 848 & 0.1002 & 0.01444 & 0.7254 \\
dMFM, strength 16 & 848 & 0.0498 & 0.04150 & 0.7119 \\
dMFM, strength 32 & 848 & 0.0196 & 0.07060 & 0.6990 \\
dMFM, strength 64 & 848 & 0.0110 & 0.08266 & 0.6914 \\
Best-of-9 & 864 & 0.1251 & 0.00759 & 0.7314 \\
FK-9 & 864 & 0.0910 & 0.01496 & 0.7313 \\
FK-16 & 1,536 & 0.0730 & 0.02138 & 0.7262 \\
\bottomrule
\end{tabular}
\end{table}

\subsection{Earlier-student QM9 evaluation over independent seeds}
\label{app:rebuttal-qm9-seeds}

Table~\ref{tab:rebuttal-qm9-sd} reports the earlier independent-seed single-property evaluation. It uses the earlier diagonal student, four inner integration steps and 32 posterior samples per guided outer step, with 128 outer steps. Generation seeds are 1, 2, and 3 and target seeds are 2027, 2028, and 2029. The plain and SS arms use their separately selected guidance settings. Here SS selects the best guide-scored PB-valid candidate from the harvested posterior look-aheads and final endpoint, falling back to the endpoint if none passes. It is therefore a different candidate-selection protocol from the updated main-table experiment. The displayed SDs belong only to these earlier runs; they are not transferred to the newer checkpoint or interpreted as paired plain--SS uncertainty.

\begin{table}[htbp]
\centering\small
\caption{Independent-seed QM9 evaluation of the earlier diagonal student. Entries are mean $\pm$ sample SD over seeds 1, 2, and 3, each with 1,000 outputs per property. SS uses the earlier candidate-selection protocol described in the text. This experiment is separate from the updated main-table student.}
\label{tab:rebuttal-qm9-sd}
\begin{tabular}{lrrrr}
\toprule
Property & Plain, all & Plain, PB & SS, all & PB \% (plain/SS) \\
\midrule
$C_v$ (cal/mol/K) & $0.444\pm0.006$ & $0.415\pm0.012$ & $0.414\pm0.015$ & 90.3 / 100.0 \\
$\mu$ (D) & $0.818\pm0.057$ & $0.740\pm0.053$ & $0.528\pm0.027$ & 90.6 / 100.0 \\
$\alpha$ (Bohr$^3$) & $1.166\pm0.030$ & $1.113\pm0.018$ & $1.009\pm0.041$ & 90.5 / 100.0 \\
Gap (meV) & $592\pm12$ & $562\pm6$ & $413\pm6$ & 90.8 / 100.0 \\
HOMO (meV) & $270\pm7$ & $259\pm13$ & $243\pm9$ & 91.5 / 100.0 \\
LUMO (meV) & $395\pm16$ & $372\pm11$ & $265\pm12$ & 90.9 / 100.0 \\
\bottomrule
\end{tabular}
\end{table}

\subsection{Additional QM9 particle controls}
\label{app:rebuttal-qm9-fk}

Table~\ref{tab:rebuttal-qm9-fk} compares two FK-8 settings on the same generator and polarizability objective. The zero-strength particle control gives lower error than the $\lambda=0.01$ setting at the same generator count. The zero-strength setting disables reward-driven intermediate resampling while retaining terminal reward-based candidate selection. Both use 128 outer steps and eight particles, with three seeds of 512 outputs. These are accuracy and validity controls at the stated budgets, not a matched-wall-time comparison.

\begin{table}[htbp]
\centering\small
\caption{Shared-generator QM9 polarizability controls, all-output MAE in Bohr$^3$ (mean $\pm$ SD over three seeds of 512 outputs). Both rows include all outputs. Generator counts omit reward work.}
\label{tab:rebuttal-qm9-fk}
\begin{tabular}{lrrr}
\toprule
Control & Generator calls & All-output MAE & PB \% \\
\midrule
FK-8, $\lambda=0.01$ & 1,144 & $6.972\pm0.441$ & 98.4 \\
8 particles, $\lambda=0$ control & 1,144 & $2.271\pm0.065$ & 98.2 \\
\bottomrule
\end{tabular}
\end{table}
\newpage

\end{document}